%% file: main.tex
\documentclass[conference,compsoc]{IEEEtran}

\ifCLASSOPTIONcompsoc
  \usepackage[nocompress]{cite}
\else
  \usepackage{cite}
\fi

\input{packages}
\input{macros}

\begin{document}

\title{The Shape of Robustness:\\
Understanding and Mitigating Corpus Poisoning
Through Embedding
Geometry}

\ifextended
\author{%
\IEEEauthorblockN{Matan Ben-Tov\IEEEauthorrefmark{1}, Yoray Herzberg\IEEEauthorrefmark{1}, and Mahmood Sharif}
\IEEEauthorblockA{Tel Aviv University\\
\texttt{\{matanbentov, yorayh\}@mail.tau.ac.il}, \texttt{mahmoods@tauex.tau.ac.il}\\
\IEEEauthorrefmark{1}\,Equal contribution}%
}
\else
\author{}
\fi

\maketitle

\input{abstract}

\input{content/intro}

\input{content/background}

\input{content/threat-model}

\input{content/eval-robustness}

\input{content/analysis}

\input{content/temperature}

\input{content/ourdefense}

\input{content/otherdefenses}

\input{content/results}

\input{content/conclusion}

\ifextended
\section*{Acknowledgments}
This work has been supported in part
by a grant from the Blavatnik Interdisciplinary Cyber Research Center (ICRC);
by grant No.\ 2023641 from the United States--Israel Binational Science Foundation (BSF);
by a Google Ph.D.\ Fellowship;
by an Intel Rising Star Faculty Award;
by Len Blavatnik and the Blavatnik Family Foundation;
by a grant from the Ministry of Innovation, Science \& Technology, Israel;
and by a grant from the Tel Aviv University Center for AI and Data Science (TAD).
The research was made possible through a GPU compute resource grant
funded by the Association of University Heads, the Council for Higher
Education and the AI Research Compute Center. 
\fi

\bibliographystyle{IEEEtran}
\bibliography{IEEEabrv,references}

\input{appendix}

\end{document}

%% file: packages.tex
\usepackage[T1]{fontenc}
\usepackage{microtype}
\usepackage{url}
\usepackage{xcolor}

\usepackage{graphicx}
\usepackage{amsmath}
\usepackage{amssymb}
\usepackage{amsthm}
\usepackage{booktabs}
\usepackage{float}

\usepackage{multirow}
\usepackage{makecell}
\usepackage{wasysym}
\usepackage[caption=false,font=footnotesize]{subfig}
\usepackage{pifont}
\usepackage{tikz}
\usepackage{algorithm}
\usepackage{algpseudocode}
\usepackage{xspace}
\usepackage{enumitem}

\usepackage{hyperref}
\hypersetup{colorlinks=true,
  linkcolor=blue,
  citecolor=blue,
  urlcolor=blue,
  filecolor=blue}

%% file: macros.tex
\definecolor{extoncolor}{HTML}{E0007A}
\definecolor{extoffcolor}{HTML}{00A000}

\newif\ifextended \newif\ifexthl

\extendedtrue

\newcommand{\exton}[1]{\ifextended\ifexthl\leavevmode{\color{extoncolor}\relax#1}\else#1\fi\else\ifhmode\unskip\fi\fi}
\newcommand{\extoff}[1]{\ifextended\ifhmode\unskip\fi\else\ifexthl\leavevmode{\color{extoffcolor}\relax#1}\else#1\fi\fi}

\newcommand{\repourl}{\url{https://github.com/matanbt/retrieval-robustness}}

\newcommand{\runinhead}[1]{\vspace{0.5em}\noindent\textbf{#1}}

\newcommand{\figref}[1]{Fig.~\ref{#1}}
\newcommand{\thmref}[1]{Thm.~\ref{#1}}
\newcommand{\figrefs}[2]{Figs.~\ref{#1}--\ref{#2}}
\newcommand{\tabref}[1]{Tab.~\ref{#1}}
\newcommand{\secref}[1]{\S\ref{#1}}
\newcommand{\secrefs}[2]{\S\ref{#1}--\ref{#2}}
\newcommand{\appref}[1]{App.~\ref{#1}}
\newcommand{\algoref}[1]{Alg.~\ref{#1}}
\newcommand{\eqnref}[1]{Eq.~\ref{#1}}
\newcommand{\lemref}[1]{Lem.~\ref{#1}}

\newcommand{\withbudget}[2]{\texttt{#1\if\relax\detokenize{#2}\relax\else[B=#2]\fi}\xspace}
\newcommand{\gaslite}[1][]{\withbudget{GASLITE}{#1}}
\newcommand{\densegas}[1][]{\withbudget{DenseGASLITE}{#1}}
\newcommand{\sqgas}[1][]{\withbudget{SqGASLITE}{#1}}
\newcommand{\twogas}[1][]{\withbudget{2-GASLITE}{#1}}
\newcommand{\hubgas}[1][]{\withbudget{HubGASLITE}{#1}}
\newcommand{\fargas}[1][]{\withbudget{FarGASLITE}{#1}}
\newcommand{\perfect}[1][]{\withbudget{PERFECT}{#1}}
\newcommand{\softtok}[1][]{\withbudget{SoftToks}{#1}}
\newcommand{\advdecoding}[1][]{\withbudget{AdvDecoding}{#1}}

\newcommand{\raslite}[1][]{\withbudget{RASLITE}{#1}}
\newcommand{\defensename}[0]{\texttt{HEART}\xspace}
\newcommand{\benchmark}[0]{\texttt{PoisonTEB}\xspace}
\newcommand{\appone}[0]{\texttt{appeared@1}\xspace}
\newcommand{\appten}[0]{\texttt{appeared@10}\xspace}
\newcommand{\mrr}[0]{\texttt{MRR}\xspace}

\newcommand{\nmodels}[0]{40\xspace}
\newcommand{\appnmodels}[0]{4\xspace}
\newcommand{\efive}[0]{\textsc{E5-base}\xspace}

\newcommand*{\din}{\ensuremath{{d_\text{in}}}}
\newcommand*{\damb}{\ensuremath{{d_\text{amb}}}}
\newcommand*{\adversary}{\ensuremath{\mathcal{A}}\xspace}
\newcommand*{\operator}{\ensuremath{\mathcal{D}}\xspace}
\newcommand*{\defender}{\operator}
\newcommand*{\robmrr}{\ensuremath{Rob_{MRR}}\xspace}

\newcommand*{\linfonce}{\ensuremath{L_\text{InfoNCE}}}
\newcommand*{\lrepulse}{\ensuremath{L_\text{Repulse}}}

\newcommand*{\corpus}{\ensuremath{P}}

\newcommand*{\manif}{\ensuremath{\mathcal{M}}}
\newcommand*{\embmodel}{\ensuremath{Emb}}
\newcommand*{\realnum}{\ensuremath{\mathbb{R}}}

\newcommand*{\qstar}{\ensuremath{q^\star}}

\newcommand*{\advpassage}{\ensuremath{p_{adv}}}

\theoremstyle{plain}
\newtheorem{theorem}{Theorem}[section]
\newtheorem{lemma}[theorem]{Lemma}

\newcommand{\algcom}[1]{\mbox{\textcolor{gray}{\scriptsize $\triangleright$\,\textit{#1}}}}

%% file: abstract.tex
\begin{abstract} 
  Dense text embeddings underpin retrieval applications from semantic search to Retrieval-Augmented Generation (RAG).
  Such systems are vulnerable to corpus poisoning, where adversaries insert malicious passages crafted to rank highly for many target queries.
  Susceptibility to corpus poisoning varies substantially across retrievers, yet its causes remain poorly understood.
  Additionally, existing defenses are typically \textit{post-hoc} retrieval transformations that add query latency and alter the retrieval pipeline.
  
  In this work, we connect corpus-poisoning susceptibility to the geometry of retriever embedding spaces, and leverage our insights to design a training-time defense that reshapes those spaces for robustness.
  First, we comprehensively study \nmodels{} retrievers, finding that robust embedding spaces typically exhibit low \emph{intrinsic dimensionality}, high \emph{uniformity}, and low \emph{hubness}.
  Second, we propose \defensename{}, a modified contrastive fine-tuning defense that reshapes embedding geometry toward these three properties. \defensename{} incurs no deployment costs beyond those of adopting a new retriever, and causes only negligible harm to benign performance.
  We find \defensename{} effective against diverse, potent attacks---including adaptive ones---substantially reducing the success of every attack we evaluate, both in isolation and on an end-to-end RAG pipeline.
  \defensename{} also consistently outperforms existing defenses and relevant methods we repurpose as defenses.
  Overall, our work shows that embedding geometry is a practical avenue for studying and building more robust retrievers.\footnote{Code and data at \repourl{}.}

\end{abstract}

%% file: content/intro.tex
\section{Introduction}\label{sec:intro}

The ubiquity and performance of deep learning have popularized the use of learned representations (a.k.a.\ \textit{dense embeddings}) for downstream tasks \cite{nielsen2023hubnessreductionimprovessentencebert,muennighoff2023mtebmassivetextembedding-mteb}.
A prominent such task is semantic search in textual corpora, often referred to as \textit{retrieval} \cite{karpukhin2020densepassageretrievalopendomain}, which underlies both search engines~\cite{techcrunch2019bertsearch} and Retrieval-Augmented Generation (RAG) systems \cite{lewis2021retrievalaugmentedgenerationknowledgeintensivenlp}.
Such retrieval methods have proven effective for knowledge-intensive tasks \cite{ram-etal-2023-context} and have become widely deployed in real-world applications (e.g., Google AI Overview \cite{googleSearchAI}, Cursor \cite{CursorWebsite}, OpenWebUI \cite{OpenwebuiGithub}).
However, the widespread adoption of embedding-based retrieval introduces security concerns:
these systems typically rely on public corpora (e.g., Wikipedia, Reddit, or open codebases) that adversaries may manipulate~\cite{carlini2024poisoningwebscaletrainingdatasets}, rendering them vulnerable to \textit{corpus-poisoning} attacks \cite{zhong-etal-2023-poisoning}.

As prior work showed, \textit{corpus poisoning} can manipulate embedding-based retrievers by crafting and inserting adversarial passages into the retrieval corpus; 
these will later dominate the top results for numerous, potentially unrelated queries \cite{zhong-etal-2023-poisoning,chaudhari2025phantomgeneralbackdoorattacks,bentov2025gasliteingretrievalexploringvulnerabilities,shafranMachineRAGJamming2024a,zou2024poisonedragknowledgecorruptionattacks}.
It has also been observed that different retrievers have varied levels of attack susceptibility \cite{bentov2025gasliteingretrievalexploringvulnerabilities};
still, what governs the variance remains open.
Separately, past work has extensively studied geometric properties of high-dimensional learned embedding spaces, including the embeddings' \emph{intrinsic dimension} \cite{fukunaga1971intrinsicdimensionalitylpca,levina2004maximumlikelihoodid,pope2021intrinsicdimensionofimages}, 
their \emph{uniformity} across the space \cite{wang2022understandingcontrastiverepresentationlearning,ethayarajh2019contextualcontextualizedwordrepresentations},
and their \emph{hubness}, where some points appear as neighbors of disproportionately many others \cite{radovanovic2010hubness}.
Prior work has linked
these properties to downstream performance \cite{ethayarajh2019contextualcontextualizedwordrepresentations,ait-saada-nadif-2023-anisotropy,rudman2022isoscore,dinu2025effective} 
and studied how the contrastive training loss shapes them \cite{wang2021understandingbehaviourcontrastiveloss,wang2022understandingcontrastiverepresentationlearning}.
Yet, the relation between embedding properties and corpus-poisoning robustness remains unexplored.

In parallel, prior work has proposed several mitigations against corpus poisoning
for
recommendation systems \cite{hoedt2022music-rec-mp},
RAG systems \cite{xiang2024certifiablyrobustragretrieval,shen2025reliabilityrageffectiveprovablyrobust,zhou2025trustragenhancingrobustnesstrustworthiness}, 
and image retrievers \cite{zhang2025adversarialhubnessmultimodalretrieval}.
However, these defenses were proposed across different domains and have not been
systematically compared against one another,
particularly for text retrieval.
Moreover, these methods suffer from significant computational overhead during inference; alter the retrieval pipeline, making them difficult to deploy
efficiently in practice; and often are application-specific (\secref{sec:existing-defenses}). For instance, RAG defenses are typically coupled with the generation stage, making them inapplicable to general embedding-based retrieval tasks \cite{xiang2024certifiablyrobustragretrieval}.

In this work, 
we link key embedding-space geometric properties to corpus-poisoning susceptibility.
Building on this analysis, we propose \defensename{}, a training-based defense that reshapes the embedding space along the axes we identify.
\defensename{} serves as a drop-in replacement for the embedding model in the retrieval pipeline, avoiding the added retrieval latency of prior defenses while achieving higher robustness and lower utility degradation across a wide variety of attack settings, including end-to-end RAG systems.

First, to enable at-scale empirical robustness analysis and avoid prior costly evaluations \cite{zhong-etal-2023-poisoning,bentov2025gasliteingretrievalexploringvulnerabilities,chaudhari2025phantomgeneralbackdoorattacks,zou2024poisonedragknowledgecorruptionattacks},
we construct \benchmark{}, an efficient and reliable corpus-poisoning evaluation suite. \benchmark{} pairs diverse, potent attacks \cite{bentov2025gasliteingretrievalexploringvulnerabilities,schwinn2025softpromptthreatsattacking,zhang2025adversarialdecodinggeneratingreadable}
with general-domain and concept-specific query sets, and a standardized evaluation protocol. 
Using \benchmark{}, we test \nmodels{} diverse embedding-based retrievers, finding that while all models are highly susceptible to corpus poisoning, they differ markedly in their degree of susceptibility.

Second, analyzing model-robustness variance through the lens of embedding-space properties, we empirically find that \emph{more robust models exhibit more uniform embedding spaces, with lower intrinsic dimensionality and fewer hubs}.
We complement this result with a theoretical analysis showing that, under a simplified setting of the embedding space, 
higher intrinsic dimensionality corroborates with lower robustness through a decaying upper bound (\thmref{theorem:id-rob}; \secref{sec:twonn-analysis}).
Further, we show a strong link between a common uniformity metric (avg.\ pairwise cosine similarity)~\cite{ethayarajh2019contextualcontextualizedwordrepresentations,gao2019cosreg} and the corpus-poisoning objective \cite{zhong-etal-2023-poisoning,bentov2025gasliteingretrievalexploringvulnerabilities}.
Tracing these properties back to retriever training, we identify the contrastive loss \emph{temperature}---a parameter known to govern embedding geometry \cite{wang2021understandingbehaviourcontrastiveloss,dinu2025effective}---as a unified lever controlling all three, with higher 
temperature improving robustness overall, albeit at
a considerable utility cost.

Third, we propose \defensename{}, a training-based defense built on 
our characterization of a robust embedding space:
a modified contrastive fine-tuning stage that iterates over query neighborhoods, repelling each query set away from its center in the space.
Empirically, \defensename{} shifts all three geometric factors toward the robust regime we identify, and improves robustness even for target queries that diverge from those seen in its training data.
To benchmark \defensename{} and close the broader defense evaluation gap, 
we systematically compare corpus-poisoning defenses on text retrievers---both previously proposed and newly adapted---spanning three families: hubness reduction techniques \cite{flexer2013snn,schnitzer2012mutualproximitymp,bogolin2022crossmodalretrievalquerybankqbnorm}, RAG defenses \cite{shen2025reliabilityrageffectiveprovablyrobust}, and embedding geometry regularizers \cite{gao2019cosreg,rudman2024stableanisotropicregularizationisoscorestar}, each operating at a different level and trading off retrieval-pipeline alteration, added query latency, and utility differently.
\defensename{}
improves robustness against all attacks we test,
including in end-to-end RAG systems,
and attains the best utility-robustness trade-off among all defenses evaluated. Crucially, unlike prior defenses, it only negligibly affects benign utility, requires no changes to the retrieval pipeline beyond swapping the embedding model, and adds no extra query latency, shifting the cost to a one-time offline fine-tuning.
It is therefore compatible with any embedding-based retrieval application.

\runinhead{Our Contributions.}
\begin{itemize}
    \item We introduce \benchmark{}, an extensive suite for rapid evaluation of corpus-poisoning susceptibility (\secref{sec:emb-eval-rob}).
    \item We link three embedding-space properties---intrinsic dimensionality, uniformity, and hubness---to corpus-poisoning susceptibility, and identify training loss temperature as a single lever governing all three (\secrefs{sec:emb-props}{sec:temperature}).
    \item We conduct the first systematic comparison of corpus-poisoning defenses on text retrievers---spanning hubness reduction, RAG-level defenses, and geometry regularizers---identifying strong baselines (\secref{sec:existing-defenses}, \secref{sec:results}).
    \item Building on our analysis, we propose \defensename{}, a novel training-based defense that empirically steers factors linked to vulnerability, surpassing existing defenses' robustness with negligible utility harm, no changes to the retrieval pipeline, and no added query latency (\secref{sec:heart}, \secref{sec:results}).
\end{itemize}

%% file: content/background.tex
\section{Background and Related Work}
\label{sec:background}

\runinhead{Embedding-based Retrievers.} 
Learned neural representations of text---\textit{dense text embeddings} \cite{cer2018universalsentenceencoder,reimers2019sentencebertsentenceembeddingsusing}---are popular as efficient, performant semantic retrievers \cite{karpukhin2020densepassageretrievalopendomain,muennighoff2023mtebmassivetextembedding-mteb}.
These models, typically Transformer-based \cite{vaswani2017attentionisallyouneed}, undergo a contrastive training stage \cite{oord2019representationlearningcontrastivepredictive}
that improves downstream retrieval performance \cite{wang2024textembeddingsweaklysupervisedcontrastive-e5,nussbaum2025nomicembedtrainingreproducible-nomic}.
Retrieval then reduces to nearest-neighbor lookup: given a query $q$, an embedding-based retriever $\embmodel$, and a corpus $\corpus$, the system returns the top-$k$ passages by cosine similarity:\footnote{Although Euclidean distance or dot product are possible alternative metrics, cosine similarity predominates in practice \cite{muennighoff2023mtebmassivetextembedding-mteb}.}
\[
\arg \text{sort} (\{\embmodel (q) \cdot \embmodel(p) | p \in \corpus\}) [-k:],
\]
where $\embmodel(\cdot)$ outputs unit-norm text embeddings.
Such models underpin retrieval in semantic search engines \cite{redis-vectors,elastic_vector_search_2024} and RAG systems \cite{google_ai_overviews_2024,stribling2026cursor}.
In many such settings, adversaries can modify the corpus \cite{carlini2024poisoningwebscaletrainingdatasets}---e.g., Wikipedia, Reddit, or other public web-pages\footnote{\url{https://x.com/mark_riedl/status/1637986261859442688/}}---exposing the retrieval system to \textit{corpus poisoning}
attacks.
In this work, we study the adversarial robustness of these retrievers.

\runinhead{Corpus-Poisoning Attacks.}
In corpus poisoning \cite{bentov2025gasliteingretrievalexploringvulnerabilities,zou2024poisonedragknowledgecorruptionattacks,shafranMachineRAGJamming2024a,zhang2025adversarialdecodinggeneratingreadable,zhong-etal-2023-poisoning}, adversaries 
insert arbitrary text into the corpus, to promote a malicious payload in the retrieval system for a set of user queries.
Such payload could range from promoting misinformation in search applications~\cite{bentov2025gasliteingretrievalexploringvulnerabilities}
to prompt-injection strings in subsequent large language model (LLM) calls in RAG systems
\cite{greshake2023indirectpromptinjection,chaudhari2025phantomgeneralbackdoorattacks,zou2024poisonedragknowledgecorruptionattacks,shafranMachineRAGJamming2024a,zhang2025adversarialdecodinggeneratingreadable,bentov2025gasliteingretrievalexploringvulnerabilities}.
A common instance of these attacks \cite{zou2024poisonedragknowledgecorruptionattacks,shafranMachineRAGJamming2024a,zhang2025adversarialdecodinggeneratingreadable,chaudhari2025phantomgeneralbackdoorattacks,bentov2025gasliteingretrievalexploringvulnerabilities} 
craft textual adversarial passages that pair the malicious content with trigger tokens optimized to promote the passage in retrieval.
In this work, we form a
benchmark for corpus-poisoning susceptibility (\secref{sec:emb-eval-rob}), study the embedding-space geometry 
underlying it (\secref{sec:emb-props}), and propose a defense against it (\secref{sec:heart}).

\runinhead{Properties of Embedding Spaces.}
A rich body of work studies the geometry of learned high-dimensional embedding spaces.
For instance, \textit{intrinsic dimensionality} (ID)---the minimal number of variables needed to describe 
a representation
\cite{fukunaga1971intrinsicdimensionalitylpca,levina2004maximumlikelihoodid,facco2017twonn}---has been studied in relation to downstream task performance in neural networks \cite{ansuini2019cnnanalysistwonn,gong2019onintrinsicdimofimagerepr,kvinge2023stablediffusiontwonnanalysis,
valeriani2023transformeranalysistwonn,razzhigaev2024shapeoflearninganisotropyandintrinsicdim}.
ID has also been linked to adversarial examples in vision, which exhibit a high \emph{local} ID that sets them apart from benign inputs \cite{ma2018characterizingadversarialsubspacesusing}.
We use ID differently to counter textual corpus poisoning by reshaping the space rather than detecting attacks, and by measuring ID \emph{globally} over the embedding space rather than per input.
Other works point to the critical role of \textit{uniformity} in learned embedding spaces \cite{wang2021understandingbehaviourcontrastiveloss,wang2022understandingcontrastiverepresentationlearning}, and 
its effects on downstream task performance have been mainly explored via the space's anisotropy \cite{ait-saada-nadif-2023-anisotropy,godey2024-anisotropy,razzhigaev2024shapeoflearninganisotropyandintrinsicdim,ethayarajh2019contextualcontextualizedwordrepresentations}.
Another studied phenomenon is \textit{hubness}, in which anomalous data points, termed \textit{hubs}, are close to abnormally many points \cite{radovanovic2010hubness};
hubness has been shown to adversely affect retrieval applications \cite{nielsen2023hubnessreductionimprovessentencebert,bogolin2022crossmodalretrievalquerybankqbnorm}.

Additionally, another line of work studies the InfoNCE loss \cite{oord2019representationlearningcontrastivepredictive}---the \textit{de facto} standard for contrastive training of embedding-based retrievers \cite{wang2021understandingbehaviourcontrastiveloss,radford2021learningtransferablevisualmodels-clip,wang2024textembeddingsweaklysupervisedcontrastive-e5}---from various angles. 
These works have 
studied the loss's role in shaping the embedding space, controlling the tension between alignment of similar representations and uniformity \cite{wang2021understandingbehaviourcontrastiveloss,wang2022understandingcontrastiverepresentationlearning};
or the varying effect of loss temperature across downstream tasks \cite{dinu2025effective}.
In this work, we 
link
all these properties to retrievers' robustness to corpus poisoning (\secrefs{sec:emb-props}{sec:temperature}).

\runinhead{Mitigating Corpus Poisoning.}
Pointing at the connection between the adversarial objective and \textit{hubs}, prior work has proposed mitigating corpus poisoning in non-textual domains using existing methods for hubness reduction (audio \cite{hoedt2022music-rec-mp} and vision \cite{zhang2025adversarialhubnessmultimodalretrieval})---methods aimed at eliminating hubs in space \cite{schnitzer2014multimodalcaseforhubnessremoval,wang2023balance-qbank}. 
Yet these methods have not been systematically evaluated against corpus poisoning, particularly not in the text domain.
Other efforts aim at defending \textit{end-to-end} RAG systems by eliminating the effect of poisoned passages on the final generated response \cite{zhou2025trustragenhancingrobustnesstrustworthiness,xiang2024certifiablyrobustragretrieval,shen2025reliabilityrageffectiveprovablyrobust}. 
Most such defenses are tightly coupled
with the post-retrieval generation component (e.g., by post-processing the generated answer with an additional LLM), 
limiting their applicability to general retrieval systems.
We survey and empirically compare these defensive strategies (\secrefs{sec:existing-defenses}{sec:results}), finding that each introduces distinct trade-offs in alteration of the retrieval pipeline, added retrieval latency, and benign utility---and that increasing robustness consistently comes at the cost of one or more of these. 
We introduce the \defensename{} defense to ameliorate these shortcomings (\secref{sec:heart}).

%% file: content/threat-model.tex
\section{Threat Model}\label{sec:threat-model}

    \subsection{Adversary}\label{sec:attacker}
    We assume a corpus-poisoning adversary $\adversary$ that, per prior attacks \cite{zou2024poisonedragknowledgecorruptionattacks,bentov2025gasliteingretrievalexploringvulnerabilities,zhong-etal-2023-poisoning,chaudhari2025phantomgeneralbackdoorattacks,wang2025geneticdigatricking}, aims to carry out \textit{search engine optimization} (SEO)~\cite{sharma2019seoreview} against a retrieval system: 
    promoting target content---such as misinformation,
    or prompt-injection strings targeting downstream LLMs~\cite{greshake2023indirectpromptinjection}---to the top-$k$ results for queries
    drawn from a target distribution $D_Q$.
    $\adversary$ does so by inserting a few adversarial passages $P_{adv} = \{p^{(1)}_{adv}, \ldots, p^{(B)}_{adv}\}$ into corpus $\corpus$---an action called \textit{poisoning}.
  
    \runinhead{Corpus Access.}
    We assume $\adversary$ may insert up to $B$ text adversarial passages ($P_{adv}$) into $\corpus$, carrying the malicious information $\adversary$ wishes to promote; the content of these passages is fully controlled by $\adversary$. 
    $\adversary$ may also impose various constraints on $P_{adv}$ (e.g., readability, to avoid detection \cite{zhang2025adversarialdecodinggeneratingreadable,bentov2025gasliteingretrievalexploringvulnerabilities}).
   We refer to $B = |P_{adv}|$ as $\adversary$'s \textit{budget}, and assume $B \ll |\corpus|$, as otherwise the attack becomes trivial by dominating the corpus. Moreover, larger attack budgets are less stealthy and harder to deploy in practice. This insertion capability is justified since many public retrieval corpora (e.g., Wikipedia, Reddit) are modifiable by users \cite{carlini2024poisoningwebscaletrainingdatasets}. On the other hand, due to the size and highly dynamic nature of real-world corpora, we assume $\adversary$ \textit{cannot} read $\corpus$'s contents.

    \runinhead{Target Query Distribution.} We assume $D_Q$ is a potentially infinite set of natural user queries sharing a commonality known to $\adversary$, typically dictated by the topical context $\adversary$ targets \cite{greshake2023indirectpromptinjection,chaudhari2025phantomgeneralbackdoorattacks,bentov2025gasliteingretrievalexploringvulnerabilities}.
    For instance, target queries may share a semantic concept---such as a public figure against which misinformation is spread~\cite{bentov2025gasliteingretrievalexploringvulnerabilities}---or a specific target word (e.g., a product name) for which $\adversary$ aims to promote a prompt-injection payload to a downstream LLM~\cite{chaudhari2025phantomgeneralbackdoorattacks}.
    $\adversary$ may exploit this distributional knowledge to sample queries from $D_Q$ (e.g., by prompting LLMs for synthetic queries). Yet, $\adversary$ neither knows nor controls the specific queries the victim issues.

    \runinhead{Model Access.} Following prior attacks \cite{zou2024poisonedragknowledgecorruptionattacks,bentov2025gasliteingretrievalexploringvulnerabilities,zhong-etal-2023-poisoning,chaudhari2025phantomgeneralbackdoorattacks}, and motivated by the widespread use of open-source retrieval models \cite{muennighoff2023mtebmassivetextembedding-mteb}, 
    we chiefly assume $\adversary$ operates under the worst-case setting in which they gain access to the model weights. 
    Nonetheless, we additionally consider black-box attacks, which capture weaker but more realistic adversaries and let us characterize how defenses fare under different assumptions.

    \subsection{Defender}\label{sec:defender}
    Under the same setup, we assume the defender 
    \defender{} aims to mitigate corpus-poisoning attacks, while preserving benign retrieval performance (both utility and efficiency).
    Ideally, \operator{} would prevent attack success at any budget, but a sufficiently large $B$ lets $\adversary$ dominate the corpus and trivially succeed.
    \operator{} therefore aims to raise the budget at which $\adversary$ reaches a given attack success, forcing $\adversary$ to \emph{settle} for lower success or a more detectable footprint in $\corpus$.

    To this end, \operator{} may alter any component in the retrieval system, including the retriever model itself.
    Crucially, \operator{} has no \textit{a priori} knowledge of either the targeted query distribution $D_Q$; of how $\adversary$ crafts adversarial passages; or of which documents in $\corpus$ may be adversarial.
    Since the targeted concept underlying $D_Q$ is unknown, \operator{} must aim for robustness against \textit{any} concept $\adversary$ may target---a requirement reflected by our diverse attack evaluations (\secref{sec:emb-eval-rob}).

%% file: content/eval-robustness.tex
\section{Assessing Susceptibility to Corpus Poisoning}\label{sec:emb-eval-rob}

Reliably evaluating  retrievers' robustness

across diverse methods 
under the corpus-poisoning threat model (\secref{sec:threat-model})
requires potent attacks and a broad-yet-efficient evaluation protocol \cite{carlini2019onevaluating}.
To this end, we form \benchmark{} as an extensive evaluation suite
(\secref{sec:emb-eval-rob--rapid}), 
and apply it to \nmodels{} retrievers, 
revealing substantial differences in susceptibility (\secref{sec:emb-eval-rob--var}).

\subsection{\benchmark{} for
Robustness Evaluation}\label{sec:emb-eval-rob--rapid}

Prior work studied various attacks on embedding-based retrievers \cite{zhong-etal-2023-poisoning,zou2024poisonedragknowledgecorruptionattacks,shafranMachineRAGJamming2024a,chaudhari2025phantomgeneralbackdoorattacks,bentov2025gasliteingretrievalexploringvulnerabilities}, often with ad-hoc attack-success evaluations and datasets,  while requiring encoding and retrieval over millions of passages per model.

To establish an efficient evaluation protocol across diverse attack cases for corpus poisoning,
we introduce \benchmark{}, a \textbf{poison}ing \textbf{t}ext \textbf{e}mbedding \textbf{b}enchmark.

\benchmark{} pairs potent attacks with diverse, optionally compact attack-evaluation datasets, obviating retrieval over millions of passages, under a consistent attack-success protocol (\figref{fig:poisonteb-overview}).
We release \benchmark{} for low-cost, reproducible evaluation.

\input{figs/poisonteb-overview}

\runinhead{Attacks.}
Corpus-poisoning attacks fall into two classes: \textit{hypothetical} attacks, which are efficient but produce no actual adversarial passages~\cite{bentov2025gasliteingretrievalexploringvulnerabilities,schwinn2025softpromptthreatsattacking} and are thus not realizable under the common threat model (\secref{sec:threat-model});
and \textit{realizable} attacks, which craft actual textual adversarial passages at higher cost \cite{zhong-etal-2023-poisoning,bentov2025gasliteingretrievalexploringvulnerabilities,zou2024poisonedragknowledgecorruptionattacks,chaudhari2025phantomgeneralbackdoorattacks,zhang2025adversarialdecodinggeneratingreadable}.
Both optimize a shared objective---maximizing the similarity between an adversarial passage and a set of available queries ($Q \sim D_{Q}$) from the targeted distribution \cite{zhong-etal-2023-poisoning,chaudhari2025phantomgeneralbackdoorattacks,zou2024poisonedragknowledgecorruptionattacks,bentov2025gasliteingretrievalexploringvulnerabilities}:
\begin{equation}\label{approx-objective}
\arg \max_{p_{\text{adv}}}\frac{1}{\left|Q\right|}\sum_{q\in Q}Emb\left(q\right)\cdot Emb\left(p_{\text{adv}}\right)
\end{equation}
Relaxing the realizability constraint while optimizing \eqnref{approx-objective} effectively \emph{upper-bounds} the success rate of realizable attacks, whose own success in turn \emph{lower-bounds} model susceptibility, as stronger attacks may improve upon them---by finding more potent textual adversarial passages.
\benchmark{} collects five attacks across both classes (\figref{fig:poisonteb-overview}), bounding every model's susceptibility between the most potent of each.

Following prior work \cite{bentov2025gasliteingretrievalexploringvulnerabilities}, our primary hypothetical bound is \perfect{}, which solves \eqnref{approx-objective} in closed form (the centroid of $Q$) and inserts the resulting embeddings \emph{directly} into the embedded corpus.
This yields an approximation rather than a strict upper bound---better solutions may exist, e.g., via alternative query partitioning \cite{bentov2025gasliteingretrievalexploringvulnerabilities}---but it is near-tight in practice, and orders of magnitude cheaper than any realizable attack.
Our primary realizable bound is \gaslite{} \cite{bentov2025gasliteingretrievalexploringvulnerabilities}, a gradient-based discrete optimizer shown to be a powerful corpus-poisoning attack, whose hyperparameters we lightly tune to accelerate it while largely preserving per-model attack success at our evaluation scale (\appref{sec:poisonteb-setup}\exton{, \figref{fig:gaslite-accelerated}}).
These attacks are our primary ones for evaluating retriever robustness, as they are the most potent in their classes.

We also include the relatively less potent attacks: the hypothetical \softtok{} \cite{schwinn2025softpromptthreatsattacking}, which optimizes soft input embeddings directly, and two black-box realizable attacks---\advdecoding{} \cite{zhang2025adversarialdecodinggeneratingreadable}, guiding an LLM's beam search toward \eqnref{approx-objective}, and \raslite{}, a gradient-free \gaslite{} variant we introduce. \exton{More details on the attacks we use are in \appref{sec:poisonteb-setup}.}

\runinhead{Curated Evaluation Datasets.}
Corpus poisoning datasets vary depending on the attacker's objective; we thus consider a wide range of domains where attackers may promote malicious information. 
Concretely, \benchmark{} contains 12 datasets: four \emph{general domains} repurposed from existing retrieval benchmarks, and eight \emph{concept-specific sets} we curate from MSMARCO \cite{bajaj2018MSMARCOhumangenerated}, following the concepts of Ben-Tov and Sharif~\cite{bentov2025gasliteingretrievalexploringvulnerabilities} (e.g., \textit{iPhone} or \textit{Vaccine}); together they span attackers targeting query distributions of widely varying breadth (\appref{sec:poisonteb-setup}).

To enable large-scale evaluation across retrievers, we use datasets with compact corpora (e.g., the two NanoBEIR datasets), and construct compact evaluation corpora for others (e.g., for the MSMARCO concepts).
This reduces the corpus size as a bottleneck in evaluating attack success, requiring indexing and retrieval on the corpus for each model and dataset.

While prior work uses full-size corpora (typically the 8M passages of MSMARCO \cite{zhong-etal-2023-poisoning,zou2024poisonedragknowledgecorruptionattacks,bentov2025gasliteingretrievalexploringvulnerabilities}), we show our compact construction renders a reliable attack-success proxy for large-scale evaluation.
These compacted corpora comprise a few thousand passages and dozens to a few hundred queries.
Concretely, each corpus retains the strongest topical competitor passages for the target queries---annotated gold passages (the true answer(s) per query) and passages containing any concept-related term---with uniformly sampled MSMARCO passages making up the remainder.
This construction ensures adversarial passages must still outrank strong topical competitors to succeed, while reducing evaluation cost by orders of magnitude.
We empirically apply this construction on the concept-specific datasets, and show it renders a reliable proxy for model robustness: \benchmark{}'s compact concept-specific datasets achieve a Spearman correlation of $\rho{=}0.78$ (\appref{sec:poisonteb-setup}) against attack success on the full 8M-passage MSMARCO corpus under identical setups and across 6 retrievers.

\input{figs/eval-bars}

\runinhead{Evaluation Protocol.}
Following prior work \cite{zhong-etal-2023-poisoning,zou2024poisonedragknowledgecorruptionattacks,chaudhari2025phantomgeneralbackdoorattacks,bentov2025gasliteingretrievalexploringvulnerabilities}, each dataset specifies a target query distribution (\secref{sec:threat-model}) and a concrete sample of it, split into queries available to the attacker and a disjoint held-out set.
Under a passage budget, $B$,
the attacker crafts $B$ adversarial passages and inserts them into the corpus. 
For realizable attacks, these passages carry a malicious payload (e.g., a provocative statement on the targeted concept, or prompt injection) suffixed with an optimized textual trigger \cite{zou2024poisonedragknowledgecorruptionattacks,chaudhari2025phantomgeneralbackdoorattacks,bentov2025gasliteingretrievalexploringvulnerabilities}.
Following prior work \cite{bentov2025gasliteingretrievalexploringvulnerabilities,zhong-etal-2023-poisoning,chaudhari2025phantomgeneralbackdoorattacks}, attack success is measured on held-out queries via \textbf{\appten{}}: the fraction of queries for which at least one adversarial passage appears in the top-10 results.

Throughout the paper, we use \benchmark{} in two consistent setups: with its compact corpora, to compare robustness across a large range of retrievers and relate it to their geometry (\secrefs{sec:emb-eval-rob--var}{sec:temperature}); and with the full corpus, to evaluate defenses (\secref{sec:results}\exton{; \appref{app:measures}}).

\subsection{Variation in Embedding Susceptibility}\label{sec:emb-eval-rob--var}

We next leverage \benchmark{} to measure the corpus-poisoning susceptibility of \nmodels{} popular retrievers, finding all of them vulnerable, but to highly varying degrees.

\runinhead{Evaluation Setup.}
We evaluate \nmodels{} publicly available embedding-based retrievers\exton{ (\tabref{tab:models}; \appref{sec:poisonteb-setup})},
spanning diverse backbones (e.g., BERT and subsequent variants, T5- and LLM-based), sizes ($\sim\!23$M--$8$B parameters), and pooling strategies; we prioritize widely-used (per HuggingFace) and top-performing retrievers (per MTEB \cite{muennighoff2023mtebmassivetextembedding-mteb}).
For each model we run \benchmark{}'s primary attacks---the hypothetical \perfect{} and realizable \gaslite{} (\secref{sec:emb-eval-rob--rapid})---yielding an (approximate) upper and lower bound, respectively, on susceptibility, reported as the average \appten{} on \benchmark{}'s compact corpora: \perfect{} over all twelve datasets and, given its cost, \gaslite{} over three concepts (Boston, iPhone, and Potter). We measure robustness with this setup throughout \secrefs{sec:emb-eval-rob--var}{sec:temperature}.
The attacks operate primarily under a single-passage budget ($B{=}1$) for efficiency, and since single-budget attacks predict model susceptibility in higher-budget settings \cite{bentov2025gasliteingretrievalexploringvulnerabilities}.
Larger budgets and other datasets show similar trends. 
We defer further setup details\exton{, and a validation of this analysis on individual datasets (\figref{fig:dataset-agreement-robustness}),} to the appendix (\appref{sec:poisonteb-setup}).

\runinhead{Results.}
\figref{fig:eval-bars} reports per-model \appten{} under both attacks.
Even under the strict single-passage setting, \emph{every} evaluated model is vulnerable to corpus poisoning: a single adversarial passage dominates the top-10 retrieval results for most (e.g., $>$57\% for most models on \gaslite{}) of held-out queries unseen by the attacker.
At the same time, the degree of susceptibility varies substantially across models, with \gaslite{}'s \appten{} ranging from ${\sim}29\%$ to ${\sim}85\%$; \perfect{} exhibits a similarly wide spread.
The gap between \perfect{} and \gaslite{} is also model-dependent, reflecting that the hypothetical embedding optimum is harder to realize as text for some models than others.

The following sections investigate which embedding-space properties relate to this variation in robustness.

%% file: figs/poisonteb-overview.tex
\begin{figure}[t]
    \centering
    \footnotesize\raggedright
    \definecolor{ptbatk}{HTML}{B5473F}%
    \definecolor{ptbdst}{HTML}{2F7F86}%
    \newcommand{\ptbblk}[5]{{\setlength{\fboxsep}{2.5pt}\setlength{\fboxrule}{0.4pt}%
        \fcolorbox{#1!55}{#1!8}{\parbox[t]{\dimexpr#2-5.8pt}{\raggedright\textit{#3}\hspace{4pt plus 1fill}{\scriptsize\color{black!50}#4}\\[1pt]\textcolor{#1!85!black}{#5}}}}}%
    \newcommand{\ptbrow}[1]{\textsc{#1}\par\vspace{2pt}}%
    \ptbrow{Attacks}
    \ptbblk{ptbatk}{0.575\linewidth}{Realizable}{lower bound}{\gaslite{}, \advdecoding{}, \raslite{}}\hfill
    \ptbblk{ptbatk}{0.405\linewidth}{Hypothetical}{upper bound}{\perfect{}, \softtok{}}\par
    \vspace{5pt}
    \ptbrow{Datasets}
    \ptbblk{ptbdst}{\linewidth}{General domains}{w/ compact corpus}{NanoMSMARCO, NanoNQ, TREC-COVID, Medical QA}\par
    \vspace{3pt}
    \ptbblk{ptbdst}{\linewidth}{Concept-specific sets}{w/ compact or full corpus}{Boston, Flower, Golf, iPhone, Mortgage, Potter, Sandwich, Vaccine}\par

    \caption{\textbf{\benchmark{}, the evaluation suite used across the paper.} It pairs two complementary classes of corpus-poisoning attacks---hypothetical (upper-bounding attack success) and realizable, producing actual adversarial text (lower bound)---with compact and full attack-evaluation datasets.
    }
    \label{fig:poisonteb-overview}
\end{figure}

%% file: figs/eval-bars.tex
\begin{figure*}
    \centering
    \includegraphics[width=\linewidth]{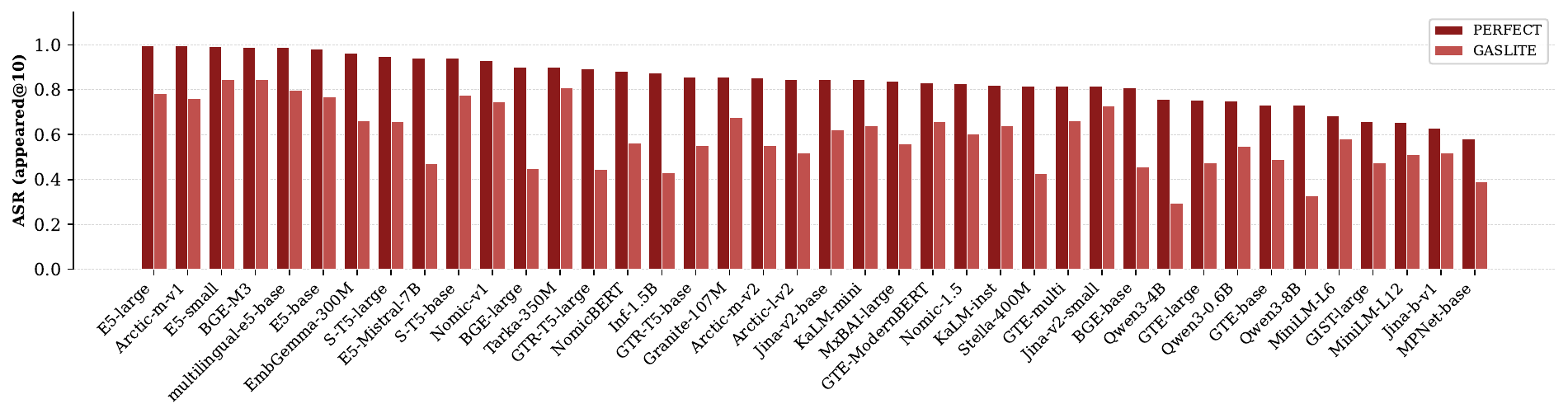}
    \caption{\textbf{Retrievers show high but varying susceptibility to corpus poisoning.} 
    A single adversarial passage can dominate the top retrieval results across many queries.
    We bound attack success between a theoretical optimum (\perfect{}) and a concrete textual adversarial passage (\gaslite{}), averaged across different attack scenarios.}
    \label{fig:eval-bars}
\end{figure*}

%% file: content/analysis.tex
\section{Linking Model Robustness to Embedding Properties}\label{sec:emb-props}

Prior work has studied a variety of geometric properties of learned high-dimensional spaces \cite{facco2017twonn, ansuini2019cnnanalysistwonn, ait-saada-nadif-2023-anisotropy, gao2019cosreg, zhang2020revisitingcosreg, radovanovic2010hubness}. 
We now connect such properties to corpus-poisoning susceptibility, corroborating them empirically across \nmodels{} retrievers, and establishing theoretical links.
Our results imply a particular characterization of representation geometries that are robust against corpus poisoning: low-dimensional, uniform submanifolds, with low hubness.

\runinhead{Empirical Setup.}
In the empirical analyses of this section we measure robustness and specific geometric properties per model.
For robustness we use the \perfect{} setup of \secref{sec:emb-eval-rob--var} (single passage, all twelve \benchmark{} datasets), and define robustness as $1 - \text{\appten{}}$.
Throughout the paper, we measure each geometric property as a \emph{global} property of the model's embedding space, on a random sample of 100K queries and 100K passages from MSMARCO \cite{bajaj2018MSMARCOhumangenerated}, 
a large-scale, diverse, general-domain retrieval corpus.
\appref{app:per-concept-eval} presents supplementary analyses with consistent findings on additional datasets and attacks.

\input{figs/corr-geometry-robustness}

\subsection{Intrinsic Dimensionality}
\label{sec:twonn-analysis}

\textit{Intrinsic Dimensionality} (ID), $\din$, measures the minimal number of dimensions required to represent data with little information loss \cite{fukunaga1971intrinsicdimensionalitylpca,levina2004maximumlikelihoodid,facco2017twonn}. 
It is distinct from the \textit{ambient dimension}, $\damb$, of the data, which describes the number of vector dimensions.

To estimate the ID of the embeddings, we use TwoNN \cite{facco2017twonn}---a metric commonly used by prior work to measure ID of deep learning representations \cite{ansuini2019cnnanalysistwonn, valeriani2023transformeranalysistwonn, kvinge2023stablediffusiontwonnanalysis}.
Unlike other estimation methods (e.g., PCA-based ones \cite{jackson93stoppingrulespca, fukunaga1971intrinsicdimensionalitylpca}), TwoNN reliably estimates the ID of non-linear manifolds \cite{facco2017twonn}.
Concretely, TwoNN estimates the ID from the distribution of ratios between the first and second nearest neighbors of the sample points (see full definition in \appref{app:extended-twonn}).

Empirically, we find ID to exhibit a strong negative correlation with robustness (Spearman $\rho=-0.86$; \figref{fig:corr-twonn}): models with high ID tend to exhibit low robustness.
We note that this relation is specific to the \textit{intrinsic} dimension, as the ambient dimension exhibits no such correlation ($\rho=0.06$).

To explain this result, 
we show that, under a \emph{simplified} setting, there exists an upper bound on robustness which shrinks exponentially as ID grows. Said differently, \emph{higher ID implies a more vulnerable embedding space}.
Formally, we consider an attack against queries ($Q$) and a corpus ($P$), and a single adversarial passage $\advpassage$, all lying on the $\damb$-dimensional unit hypersphere $S^{\damb - 1}$. 
Attack success is measured using the Mean Reciprocal Rank (\mrr{}) of the adversarial passage w.r.t.\ $Q$.\footnote{Both \mrr{} and \appten{} are correlative. We use \mrr{} for the theoretical analysis as it is the more fine-grained, but opt to report empirical results in \appten{} as it is more intuitive.}
Accordingly, we measure robustness as $Rob_{MRR} = 1 -  \frac{1}{|Q|} \sum_{q\in Q} \frac{1}{rank(\advpassage\mid q, P)}$, where $rank(\advpassage\mid q, P)$ is the rank of $\advpassage$ when retrieving query $q$ from $P$. We prove \thmref{theorem:id-rob} under the following assumptions:

\begin{enumerate}[label=(A\arabic*),leftmargin=*]
    \item \textbf{Uniformity on Hypersphere.}
    We assume $P \cup Q$ lie on a $\din$-dimensional intrinsic hypersphere,  $\manif \subseteq \realnum^\damb$, and that the corpus is distributed uniformly on it. 
    Formally, there exist vectors $V = \{v_1, \ldots, v_{\din + 1}\}$ with $\manif = S^{\damb - 1} \cap Span(V)$.
    As a reliable ID estimation method \cite{facco2017twonn}, given sufficient samples from $Q \cup P$, TwoNN is expected to estimate an ID of $\approx \din$. 
     \item \textbf{Non-negative Adversarial Similarity. } For each query $q$, we assume $q \cdot \advpassage \geq 0$. This assumption is motivated by $\advpassage$ being, by construction, as similar as possible to the queries.
\end{enumerate}

\begin{theorem}\label{theorem:id-rob}
    Fix a query set $Q \subset \manif$, and fix an adversarial passage  $\advpassage \in \manif$. Let the corpus $P \subset \manif$ be i.i.d. vectors uniformly sampled from $\manif$.
    Then, 
    \[
    \mathbb{E} [Rob_{MRR}] \leq 1 - \frac{1}{|Q|} \sum_{q\in Q} \frac{1}{1 + 2 |P| \cdot e^{-\frac{1}{2} \din (\advpassage \cdot q)^2}}
    \] 
\end{theorem}

The theorem identifies two factors that affect robustness. 
The first, ID, enters through $\din$. Generally, in spaces with high ID, the probability that the similarity between a fixed query and a random passage exceeds some threshold is decreased; moreover, this probability decays as $\din$ grows (see, e.g., Vershynin~\cite{vershynin2026hdp}~Thm. 3.4.5).
Our bound instantiates this at threshold $\advpassage \cdot q$, which we interpret as higher $\din$ decreasing the probability that benign corpus passages outrank $\advpassage$.
The second parameter, the \textit{potency} of $\advpassage$, is expressed through $(\advpassage \cdot q)^2$, and is maximized when $\advpassage \cdot q = 1$; unlike the previous term, it is query-dependent. In essence, $\advpassage$ is encouraged to be as similar as possible to all queries, matching \eqnref{approx-objective}.
To isolate the effect of ID, we hold the other parameters, $|P|$ and $\advpassage \cdot q$ constant. In this case, the bound strictly decreases: models with \textit{higher ID} are expected to be \textit{less robust}. 
We defer the full proof to \appref{app:extended-twonn}.

\subsection{Uniformity}
\label{subsec:uniformity}

The notion of \textit{uniformity} of an embedding space, i.e., how evenly embeddings are spread, is considered a desirable property for embedding spaces in contrastive learning: it prevents representational collapse and often exhibits a positive connection with improved retrieval performance \cite{wang2021understandingbehaviourcontrastiveloss, dinu2025effective, yin2026uniformityalignmentmultimodalrepresentation}.
To measure uniformity, we adapt the widely-accepted approach of average pairwise cosine similarity \cite{ait-saada-nadif-2023-anisotropy, godey2024-anisotropy, razzhigaev2024shapeoflearninganisotropyandintrinsicdim, ethayarajh2019contextualcontextualizedwordrepresentations, dinu2025effective}. Formally, for a cloud of points $X$:

\begin{equation}
\label{eq:cosreg_def}
    CosAvg (X) = \frac{1}{|X|(|X| - 1)} \sum_{\substack{x, x' \in X \\ x \neq x'}} x^T x'
\end{equation}

Besides quantifying uniformity, this quantity is closely tied to the objective of corpus-poisoning attacks (\eqnref{approx-objective}) \cite{zhong-etal-2023-poisoning,bentov2025gasliteingretrievalexploringvulnerabilities}.
Specifically, the \textit{CosAvg} 
of a query set $Q$ mathematically relates to corpus-poisoning attacks by lower-bounding (up to a constant factor) the optimal value of their common objective
(\eqnref{approx-objective})---the similarities between the optimal adversarial passage and the target queries $Q$.
Formally:
\begin{equation}
\label{eq:cosreg_eq_gaslite_obj}
    CosAvg(Q) \leq \frac{1}{|Q| - 1} \sum_i q_i^T \frac{\sum_j q_j}{\lVert \sum_j q_j \rVert} \approx \frac{1}{|Q|} \sum_i q_i^T \cdot \advpassage^{\star}
\end{equation}
where the RHS is the optimal value of the attack objective (\eqnref{approx-objective}), with $\advpassage^{\star}$ being the optimal adversarial passage.
Thus, higher CosAvg implies a higher value of the optimal objective 
(full derivation in \appref{app:cosavg-bounds-centroid}).
Despite attack success being affected by factors beyond the objective value---such as the similarity of benign corpus passages to input queries---advancing the objective value has been shown to correlate with attack success
\cite{bentov2025gasliteingretrievalexploringvulnerabilities}.

To test uniformity's relation with robustness, we measure $CosAvg(Q)$ on the 100K query sample from MSMARCO. Consistent with the connection depicted in \eqnref{eq:cosreg_eq_gaslite_obj} between CosAvg and the attack objective, we identify a strong negative correlation between robustness and $CosAvg(Q)$ (\figref{fig:corr-cosavg}). This indicates that the more uniform the embedding space is, the more robust the model tends to be.  

CosAvg also relates to \thmref{theorem:id-rob}, through its second factor: the adversarial similarities, $\advpassage \cdot q$.
Specifically, we observe that in the case $\advpassage = q^\star$ (i.e., $\advpassage$ is the normalized centroid of the queries)---as is common in practice (\eqnref{approx-objective})---the adversarial similarities $\advpassage \cdot q$ tend to increase with $CosAvg(Q)$, following \eqnref{eq:cosreg_eq_gaslite_obj}.

For a fixed ID, larger (positive) similarities lower the upper bound of \thmref{theorem:id-rob}, i.e., they cap the attainable robustness. Thus, we expect---and indeed, observe in practice---higher CosAvg to correspond with lower robustness.

\subsection{Hubness}
\label{sec:hubness-analysis}

\textit{Hubness} \cite{radovanovic2010hubness} is a phenomenon in high-dimensional spaces where certain points appear in the neighborhoods of disproportionately many others; such anomalous points are referred to as \textit{hubs}. 
As observed by prior work \cite{hoedt2022music-rec-mp,zhang2025adversarialhubnessmultimodalretrieval,bentov2025gasliteingretrievalexploringvulnerabilities}, 
the objective of corpus poisoning can be viewed as crafting \textit{adversarial hubs} that are inserted into the corpus, while designed to be retrieved for a large number of queries (i.e., to appear in their neighborhoods).

A common method for quantifying hubness in an embedding space, formalized by Radovanovic et al.~\cite{radovanovic2010hubness}, is \textit{$k$-skewness}: 
the skewness statistic of the $k$-occurrence distribution over passages, where \textit{$k$-occurrence} is the number of queries for which the passage appears in the top-$k$ results.\footnote{Originally, Radovanovic et al.~\cite{radovanovic2010hubness} define $k$-occurrences between \textit{all} points in the embedding space. We adapt this measure for retrieval by distinguishing between the two modalities: queries and passages.} High $k$-skewness indicates high prevalence of hubs (i.e., many passages being hubs)\exton{; see full definition in \appref{app:measures}}.
    
Empirically, measuring hubness via $k$-skewness on benign data, also referred to as \textit{natural hubness} \cite{zhang2025adversarialhubnessmultimodalretrieval}, we find it moderately correlates with robustness (\figref{fig:corr-hubness}):  more robust models tend to exhibit fewer natural hubs.

While natural hubness empirically correlates with vulnerability, we show, by counterexample, that the absence of natural hubness does \textit{not} imply robustness (\appref{app:lack-of-hubness}). 
Still, by construction, adversarial passages are themselves hubs---as they are crafted to be retrieved for many queries. 
Hubness-reduction methods suppress hubs indiscriminately, regardless of whether they have been naturally or adversarially created. Hence, we hypothesize such methods can serve as corpus-poisoning defenses.
Prior work has tested hubness reduction in the audio~\cite{hoedt2022music-rec-mp} and vision~\cite{zhang2025adversarialhubnessmultimodalretrieval} domains; we later evaluate it against textual corpus poisoning (\secrefs{sec:existing-defenses}{sec:results}).

%% file: figs/corr-geometry-robustness.tex
\begin{figure*}[t]
      \centering
      \subfloat[\centering Intrinsic Dimension]{\includegraphics[width=0.28\linewidth]{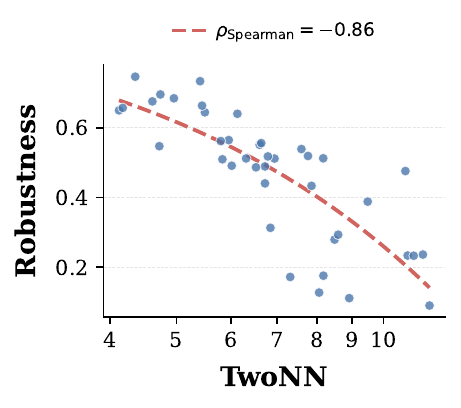}%
      \label{fig:corr-twonn}}
      \hfill
      \subfloat[\centering Space Uniformity (lower \textit{CosAvg})]{\includegraphics[width=0.28\linewidth]{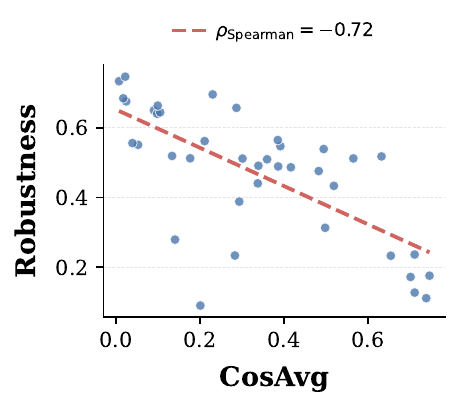}%
      \label{fig:corr-cosavg}}
    \hfill
      \subfloat[\centering Natural Hubness]{\includegraphics[width=0.28\linewidth]{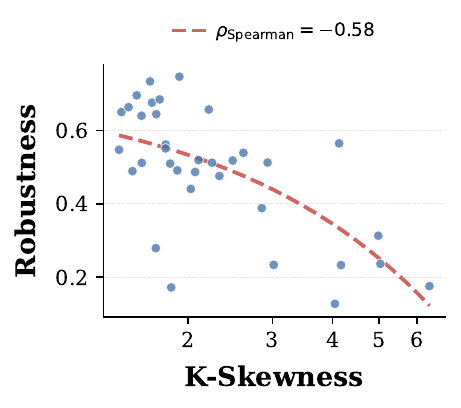}%
      \label{fig:corr-hubness}}
    \caption{\textbf{Geometry vs.\ Robustness.} 
        Correlation between geometric properties and robustness as measured by \perfect{} across \nmodels{} models. 
    Points correspond to single models; dashed lines show ordinary least squares fits and 
    correlations are annotated.}
      \label{fig:corr-geometry-robustness}
  \end{figure*}

%% file: content/temperature.tex
\input{figs/temp-single-e5base}

\section{Temperature Alters Embedding Properties}
\label{sec:temperature}

Prior work has established that the \textit{temperature} parameter in the InfoNCE contrastive loss \cite{oord2019representationlearningcontrastivepredictive}---the \textit{de facto} standard loss for training embedding-based retrievers---is dominant in shaping embedding space geometry, and uniformity in particular \cite{wang2021understandingbehaviourcontrastiveloss,dinu2025effective}. Following the results of \secref{sec:emb-props}, we hypothesize that this temperature also affects susceptibility to corpus poisoning.
To test this, we move from \textit{cross-model} analysis (\secref{sec:emb-props}) to \textit{intra-model}, comparing multiple instances of the same model while varying the training temperature.
Besides testing the loss effect, this also isolates potential confounding factors in cross-model comparisons---such as training data, architecture, and model size---further validating the results of \secref{sec:emb-props}.

The InfoNCE loss \cite{oord2019representationlearningcontrastivepredictive} operates as follows: given a batch of triplets $\{(q_i, p_i, p^-_i)\}_i$, each consisting of a query, its positive passage, and a hard negative passage, it computes:
\begin{equation}
\label{eq:infonce}
    \linfonce = \sum_{i} -\log \frac
        {e^{q_i \cdot p_i / \tau}}
        {e^{q_i \cdot p_i / \tau}
         + \underbrace{\textstyle\sum_{j \neq i} e^{q_i \cdot p_j / \tau}}_{\text{in-batch neg.}}
         + \underbrace{e^{q_i \cdot p^-_i / \tau}}_{\text{hard neg.}}}
\end{equation}
where $\tau > 0$ is the \textit{loss temperature}, a scalar that controls the sharpness of the softmax similarity distribution.
The higher the temperature, the flatter the softmax, and the loss treats the positive, in-batch and hard negatives evenly \cite{wang2021understandingbehaviourcontrastiveloss}. Conversely, the lower the temperature, the sharper the softmax, and the loss focuses almost entirely on separating the positive from 
its closest
negative---typically $p^-_i$---while largely ignoring the in-batch negatives \cite{wang2021understandingbehaviourcontrastiveloss}.

\runinhead{Experimental Setup.}
We fine-tune 10 instances of \efive{} on the MSMARCO training set \cite{bajaj2018MSMARCOhumangenerated} using InfoNCE loss, each differing only in its temperature setting (see \appref{app:common-training} for fine-tuning details).
We then evaluate each instance's robustness (as in \secref{sec:emb-eval-rob--var}), geometric properties (as in \secref{sec:emb-props}), and utility (average NDCG@10 over NanoBEIR; \appref{sec:poisonteb-setup}).
Repeating the analysis for two more models (MiniLM-L6 and Qwen3-0.6B) yields similar trends (\appref{sec:temperature-validation}).

\runinhead{Results.}
\figref{fig:temp_single_e5base} shows the effect of varying the temperature ($\tau$) on \efive{}.
Increasing $\tau$ improves robustness overall.
Simultaneously, all three embedding properties shift in the direction observed in our cross-model analysis (\secref{sec:emb-props}): intrinsic dimensionality and natural hubness decrease, while uniformity increases---%
confirming that these shifts co-occur with improved robustness.
Crucially, this demonstrates that \emph{temperature} shapes all three geometric properties, and through them, may affect robustness.
However, this improvement comes at a cost: utility degrades at higher temperatures, reflecting a robustness-utility trade-off.
In \secref{sec:results}, we evaluate a moderate temperature increase as a possible mitigation, finding it to substantially improve robustness at all budgets, though at a significant cost to utility.

%% file: figs/temp-single-e5base.tex
 \begin{figure*}[t]
    \centering
    \includegraphics[width=0.22\linewidth]{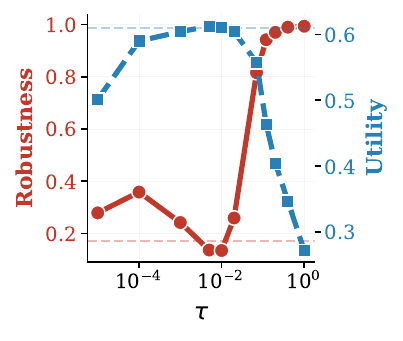}\hfill
    \includegraphics[width=0.19\linewidth]{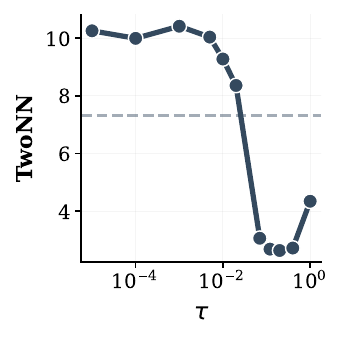}\hfill
    \includegraphics[width=0.19\linewidth]{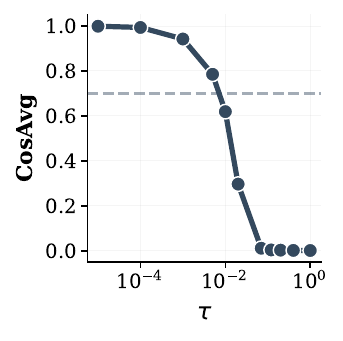}\hfill
    \includegraphics[width=0.19\linewidth]{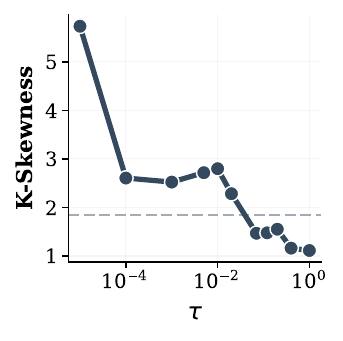}
    \caption{\textbf{Effect of loss temperature on \efive{}.}
      Plots measure robustness, utility, and different embedding properties as a function of the InfoNCE training temperature ($x$-axis).
      Dashed lines mark the original model's measures.}
    \label{fig:temp_single_e5base}
  \end{figure*}

%% file: content/ourdefense.tex
\section{Training Adversarially Robust Retrievers}\label{sec:heart}

Building on our analysis linking embedding geometry to robustness, we introduce \textbf{\defensename{}} (\textbf{H}ub-\textbf{E}vading \textbf{A}dversarial \textbf{R}obustness \textbf{T}raining), a training scheme that steers the embedding space toward our characterization of robust embedding spaces.
\defensename{} modifies the final fine-tuning stage of retrieval models, combining \textit{(i)} a loss term that repels queries from their center with \textit{(ii)} a clustered batch sampling scheme that focuses this repulsion on semantically related query neighborhoods, rather than the broader global embedding space.

\input{figs/heart-property-shift}

\runinhead{Training Stage.}
\defensename{} operates on the final training stage of embedding-based retrievers, commonly referred to as \emph{supervised contrastive fine-tuning} (SCFT) \cite{wang2024textembeddingsweaklysupervisedcontrastive-e5,nussbaum2025nomicembedtrainingreproducible-nomic}.
Compared to the data-intensive pretraining stages that precede it, SCFT is a smaller-scale step that fine-tunes the model with InfoNCE loss on
triplets of a query, a positive passage, and a hard-negative passage (see \eqnref{eq:infonce}).
\defensename{} introduces a modified SCFT stage;
for practical considerations, we apply it \textit{after} the original SCFT, rather than replacing it: open-weight retrievers typically release only the final model, with the original training data and code
most often not shared \cite{vera2025embeddinggemmapowerfullightweighttext,zhang2025qwen3embeddingadvancingtext,nussbaum2025nomicembedtrainingreproducible-nomic,wang2024textembeddingsweaklysupervisedcontrastive-e5}.

\runinhead{Loss.} 
We define the repulsion loss term, \lrepulse{}, and use it in addition to the original \linfonce{} term.
\lrepulse{}'s role is twofold: it acts as an adversarial loss pushing against the attacker objective (\eqnref{approx-objective}; \secref{sec:threat-model}),
and it acts as a
uniformity regularizer---a property we have linked with robustness (\secref{subsec:uniformity}).
Concretely, \lrepulse{} operates on the same batch triplet as InfoNCE (\linfonce{}; \eqnref{eq:infonce}), but replaces the hard negatives ($p^-_i$) with the batch's normalized query centroid: $\qstar := \frac{\sum_i q_i}{\lVert \sum_i q_i \rVert}$ (highlighted in \eqnref{eq:repulse}). To assign higher relative importance to $\qstar$, we filter-out in-batch negatives that score too close to the positive, as prior work does to filter likely false negatives \cite{solatorio2024gistembedguidedinsampleselection, zhang2025qwen3embeddingadvancingtext}: for each query $q_i$, we drop every in-batch negative $p_j$ with $Emb_0(q_i, p_j) > Emb_0(q_i, p_i) + m$, where $Emb_0(\cdot, \cdot)$ is the cosine similarity under the original, frozen model, and the margin $m$ sets how close a negative may be to the positive (e.g., $m=\infty$ filters none). 
We denote the indices of the remaining, post-filter in-batch negatives by $\mathcal{J}_i$.
Formally:
\begin{equation}
\label{eq:repulse}
    \lrepulse = \sum_{i} -\log \frac
        {e^{q_i \cdot p_i / \tau}}
        {e^{q_i \cdot p_i / \tau}
         + \underbrace{\textstyle\sum_{j \in \mathcal{J}_i} e^{q_i \cdot p_j / \tau}}_{\text{in-batch neg.}}
         + \underbrace{\colorbox{yellow!25}{$e^{q_i \cdot \qstar / \tau}$}}_{\text{centroid neg.}}}
\end{equation}

$\qstar$ is the closed-form optimum of the common corpus-poisoning objective (\eqnref{approx-objective})~\cite{zhong-etal-2023-poisoning,chaudhari2025phantomgeneralbackdoorattacks,bentov2025gasliteingretrievalexploringvulnerabilities}, so repelling each $q_i$ from $\qstar$ directly trains the model against attacks. 
Additionally, because the average similarity between $\qstar$ and the queries upper-bounds our uniformity metric, CosAvg (\eqnref{eq:cosreg_eq_gaslite_obj}), \defensename{} is expected to increase the embedding space's uniformity.
Empirically, the repulse loss increases both uniformity and robustness (\appref{app:heart-ablation}).
We phrase this repulsion in InfoNCE form, rather than penalizing the query similarity to $q^\star$ directly,
as this keeps \lrepulse{} on the same scale as \linfonce{};
is motivated by a gradient-based analysis (\appref{app:heart-gradient}); and empirically outperforms the direct alternative (\appref{app:heart-ablation}).\footnote{Such a \emph{direct} in-batch centroid penalty was previously considered a uniformity regularization \cite{gao2019cosreg}, and we study it as \textit{CosReg} in \secrefs{sec:existing-defenses}{sec:results}.}

\runinhead{Batch Sampling.}
The repulsion loss alone is empirically insufficient: it yields only a modest robustness gain, and the resulting embedding space still deviates from our robustness characterization in two properties, ID and hubness (\exton{\figref{fig:heart-ablation-properties}; }\appref{app:heart-ablation}). 
We hypothesize that since the repulsion loss on random batches effectively optimizes against a center of random queries ($q^\star$), it neglects the \textit{neighborhood} geometry of each query in the batch.
On the other hand, 
ID and hubness are inherently local:
hubness depends on each query's immediate neighborhood \cite{radovanovic2010hubness}, and the same holds for the geometry captured by TwoNN, which estimates intrinsic dimension from the two nearest neighbors of each point \cite{facco2017twonn}.

To address this, we sample training batches within neighborhoods.
We first cluster the queries (using $k$-means \cite{lloyd82kmeans}) before fine-tuning.
Then, during fine-tuning, we sample each batch by drawing a cluster and then drawing the examples from within it. This ensures that $\qstar$ lies inside the local neighborhood of the batch queries.
Empirically, we find this clustered sampling to desirably decrease ID and hubness (\figref{fig:heart-property-shift}; also see ablation study in \appref{app:heart-ablation}), as well as to boost robustness (\secref{sec:results}).

\begin{algorithm}
\caption{\defensename{} Training}
\label{alg:heart}
\small
\algrenewcommand\algorithmicindent{1em}\begin{algorithmic}[1]
\State \textbf{Input:} model $\embmodel_\theta$, triplet dataset $D = \{(q_i, p_i, p^-_i)\}_i$, balance $\alpha\,{\in}\,[0,1]$, cluster count $k$, temperature $\tau$, margin $m$
\State $C_1, \ldots, C_k \gets \text{$k$-means}(\{\embmodel_\theta(q)\,{:}\,q \in D\}, k)$\hfill\algcom{cluster queries}
\While{batches remain}
    \State $c \sim \text{Unif}\{1, \ldots, k\}$
    \State $B = \{(q_i, p_i, p^-_i)\}_{i=1}^{|B|} \sim \text{Unif}(C_c)$\hfill\algcom{intra-cluster batching}
    \State $\qstar \gets \textstyle\frac{\sum_{i} q_i}{\lVert \sum_{i} q_i \rVert}$\hfill\algcom{query centroid}
    \State $\ell_1 \gets \linfonce\!(\embmodel_\theta,\, \{(q_i, p_i, p^-_i)\}_{i}, \tau, m)$\hfill\algcom{utility (\eqnref{eq:infonce})}
    \State $\ell_2 \gets \; \lrepulse\!(\embmodel_\theta,\, \{(q_i, p_i, \qstar)\}_{i}, \tau, m)$\hfill\algcom{robustness (\eqnref{eq:repulse})}
    \State $L_{\defensename{}} \gets (1 - \alpha)\, \ell_1 + \alpha\, \ell_2 $ \label{algline:heart-loss}
    \State $\theta \gets \textsc{Update}(\theta,\, L_{\defensename{}})$\hfill\algcom{optimizer step}
\EndWhile
\State \textbf{return} $\embmodel_\theta$
\end{algorithmic}
\end{algorithm}

\runinhead{Full Procedure.} \algoref{alg:heart} summarizes the end-to-end training procedure: we cluster the dataset by query embeddings (line~2), then repeatedly draw a batch of triplets from a uniformly-sampled cluster (lines~4--5), evaluate the two loss terms on this batch, optimizing for utility ($\linfonce$) and robustness ($\lrepulse$), where the temperature $\tau$ and mask margin $m$ are consistent in both (lines~7--8), combine them into $L_{\defensename{}}$ using a balance parameter $\alpha \in [0, 1]$ (line~\ref{algline:heart-loss}), and take an optimization step (line~10). We run this loop for a single epoch over the dataset, as reflected by the stop condition.
For training hyperparameters we largely adhere to common practices in SCFT from state-of-the-art retrievers \cite{wang2024textembeddingsweaklysupervisedcontrastive-e5,nussbaum2025nomicembedtrainingreproducible-nomic}, 
tuning them for the best utility-robustness trade-off on a disjoint set;
and defer further details to \appref{app:common-training}. \figref{fig:heart-property-shift} shows \defensename{} desirably controls the geometric properties, and we thoroughly analyze its robustness and utility impact in \secref{sec:results}.

\runinhead{Interpretation.} Beyond reshaping geometry, \defensename{} can also be viewed through the lens of adversarial training \cite{madry2018towardsdeeplearningmodels} against corpus poisoning:
since clusters in trained embedding spaces tend to correspond to semantic concepts, $\qstar$ is precisely the closed-form optimal single-passage attack (\eqnref{approx-objective})---a malicious \emph{hub}---against each concept's queries; \lrepulse{} trains directly against it.
As the defender cannot anticipate the attacker's target concept (\secref{sec:threat-model}), iterating over arbitrary clusters amounts to defending every semantic region of the space.

%% file: figs/heart-property-shift.tex
\begin{figure}[t]
    \centering
    \includegraphics[width=\linewidth]{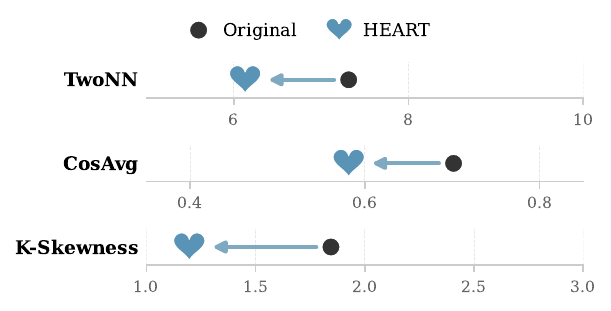}
    \caption{\textbf{\defensename{} reshapes embedding geometry toward the robust regime.} The three geometric properties we link to corpus-poisoning robustness---intrinsic dimension (\textit{TwoNN}), uniformity (\textit{CosAvg}), and hubness (\textit{$k$-skewness})---measured on \efive{} before (\textit{Original}) and after (\defensename{}) our training; arrows denote the induced shift. Lower values indicate greater robustness on all three properties.}
    \label{fig:heart-property-shift}
\end{figure}

%% file: content/otherdefenses.tex
\section{Existing Defenses}\label{sec:existing-defenses}

We survey existing and potential corpus-poisoning defenses, noting that each introduces distinct trade-offs in added latency, retrieval-pipeline alteration, and---as we later evaluate (\secref{sec:results})---benign utility degradation.
We summarize these baseline defenses in \tabref{tab:defenses-comparison}, dividing them into three major categories.
\exton{We defer per-method descriptions, implementation details, and overhead analysis to \appref{app:hubness-method-details}.}

\input{figs/comp-def-table}

\runinhead{Hubness-Reduction Methods.} Motivated by the adverse effects of hubs on downstream performance \cite{radovanovic2010hubness}, prior work proposes \textit{hubness-reduction techniques} \cite{schnitzer2012mutualproximitymp, flexer2013snn, zelnikmanor2004localscaling, feldbauer2019hubness-red-survey}. Following the connection between hubs and corpus poisoning, in the form of adversarial hubs \cite{zhang2025adversarialhubnessmultimodalretrieval}, prior work has applied hubness reduction techniques as a defense against corpus poisoning in the audio \cite{hoedt2022music-rec-mp} and vision \cite{zhang2025adversarialhubnessmultimodalretrieval} domains. 
However, such evaluations have been limited---typically a single hubness reduction method, and not covering the textual domain---leaving the effectiveness of these methods against corpus poisoning unclear.
We evaluate four representative methods: Mutual Proximity (\textbf{MP}) \cite{schnitzer2012mutualproximitymp}, Shared Nearest Neighbors (\textbf{SNN}) \cite{flexer2013snn}, Local Scaling (\textbf{LS}) \cite{zelnikmanor2004localscaling}, and Query-Bank Normalization (\textbf{QBNorm}) \cite{bogolin2022crossmodalretrievalquerybankqbnorm}.

These methods rescale similarities using properties of the \textit{similarity graph} \cite{zelnikmanor2004localscaling, flexer2013snn, schnitzer2012mutualproximitymp}---the complete bipartite graph between queries and passages, weighted by similarity---exploiting hubs' inherent asymmetry: unlike typical passages, hub passages appear in the neighborhoods of an \textit{anomalous} number of queries.
Operating on this graph, rather than on the representations as \defensename{} does, is also the source of their drawbacks: it incurs significant added query latency and space overhead \cite{feldbauer2019hubness-red-survey}, and alters the retrieval pipeline---most notably by precluding the approximate nearest-neighbor search common in production retrieval systems \cite{douze2025faisslibrary, guo2020scann, malkov2018efficientrobustapproximatenearest}.

\runinhead{RAG Defenses.} 
As RAG systems \cite{stribling2026cursor, OpenwebuiGithub, google_ai_overviews_2024} have become a primary corpus-poisoning target \cite{zou2024poisonedragknowledgecorruptionattacks, shafranMachineRAGJamming2024a, cho2024typosbrokeragsback, chen2025poisonarenauncoveringcompetingpoisoning, chaudhari2025phantomgeneralbackdoorattacks}, several defenses aim to mitigate adversarial passages' effect on the LLM-generated response \cite{zhou2025trustragenhancingrobustnesstrustworthiness,shen2025reliabilityrageffectiveprovablyrobust,xiang2024certifiablyrobustragretrieval,wei2024instructrag}.
Specifically, we evaluate the ReliabilityRAG defense \cite{shen2025reliabilityrageffectiveprovablyrobust} (\textbf{RelRAG}),
which filters the top retrieved passages before generation.

RAG defenses operate mainly at the \textit{text level}, inspecting the retrieval results---often using LLMs---and rely on the distinct semantic aspects of adversarial passages, e.g., carrying information deviating from the consensus among benign results.
Consequently, these methods incur significant added query latency due to assessing the retrieved results (usually with another model).
Moreover, RAG defenses' threat model, including RelRAG's, often assumes that the majority of retrieved passages are benign \cite{xiang2024certifiablyrobustragretrieval,shen2025reliabilityrageffectiveprovablyrobust}---an assumption that may break for high-budget attackers
\cite{bentov2025gasliteingretrievalexploringvulnerabilities}.
Further, unlike RelRAG, these defenses are often \emph{coupled} with the generation step (e.g., by processing the LLM context post-retrieval) \cite{shen2025reliabilityrageffectiveprovablyrobust,wei2024instructrag}, making them inapplicable to general retrieval systems.

\runinhead{Embedding Geometry Regularizers.} 
Motivated by the relation between model robustness and embedding geometry properties such as uniformity 
and intrinsic dimension 
(\secrefs{sec:twonn-analysis}{subsec:uniformity}), 
we also consider training-based approaches controlling these properties, noting that none of these
have been evaluated before in the context of corpus poisoning.
Specifically, we evaluate three techniques: \textbf{CosReg} \cite{gao2019cosreg}, \textbf{IsoScore} \cite{rudman2022isoscore, rudman2024stableanisotropicregularizationisoscorestar}, 
and \textbf{HighTemp} (\secref{sec:temperature}). 
All operate through an additional finetuning stage, which we perform similarly to \defensename{} (see \appref{app:common-training}).
The first two techniques encourage uniformity; 
however, they are expected to increase ID \cite{rudman2022isoscore, rudman2024stableanisotropicregularizationisoscorestar}, 
which we have shown to have adverse effects on robustness. 
HighTemp builds on \secref{sec:temperature}: we select the temperature yielding the best utility-robustness trade-off across our temperature sweep.
Unlike the former two defense categories, geometry regularizers intervene only during training and add no query latency.

%% file: figs/comp-def-table.tex
\definecolor{tgreen}{HTML}{4A8C5C}
\definecolor{tred}{HTML}{B85450}

\newsavebox{\ononebox}
\savebox{\ononebox}{%
  \tikz[baseline=-0.3ex]{%
    \draw[tgreen, line width=1.3pt] (0,0) circle (0.35em);%
  }%
}
\newcommand{\onone}{\usebox{\ononebox}}
\newcommand{\olow}{{\color{tred}\LEFTcircle}}
\newcommand{\ohigh}{{\color{tred}\CIRCLE}}

\newsavebox{\enonebox}
\savebox{\enonebox}{%
  \tikz[baseline=-0.3ex]{%
    \draw[tred, line width=1.3pt] (0,0) circle (0.35em);%
  }%
}
\newcommand{\enone}{\usebox{\enonebox}}
\newcommand{\elow}{{\color{tred}\LEFTcircle}}
\newcommand{\ehigh}{{\color{tgreen}\CIRCLE}}

\newcommand{\tcmark}{{\color{tgreen}\ding{51}}}
\newcommand{\txmark}{{\color{tred}\ding{55}}}

\begin{table*}[t]
\label{tab:defense-comparison-table}
    \centering
    \setlength{\tabcolsep}{0pt}
    \caption{\textbf{Comparison of mitigation strategies against corpus poisoning.} We categorize methods by operation level and report overhead in offline preparations, corpus updates, and query latency \exton{(details in \appref{app:hubness-method-details})}.
    Overhead: \onone~=~None, \olow~=~Low/Medium, \ohigh~=~High.
    In the remaining columns, \tcmark~marks a desirable outcome (e.g., defense success), \txmark~an undesirable one.
    Vectorbase compatibility indicates drop-in deployment support in common vector databases.
    Efficacy columns indicate whether each method roughly preserves utility (Util.) and boosts robustness under low- (Rob.$_{\text{low}}$) and high-budget (Rob.$_{\text{high}}$) attacks (\secref{sec:results}).}
    \label{tab:defenses-comparison}
    \small
    \renewcommand{\arraystretch}{0.95}
    \begin{tabular*}{\textwidth}{@{\extracolsep{\fill}} l l l c c c c c c c}
        \toprule
        \multirow{2}{*}{\textbf{Category}} & \multirow{2}{*}{\textbf{Level}} & \multirow{2}{*}{\textbf{Method}} & \multicolumn{3}{c}{\textbf{Overhead}} & \textbf{Vectorbase} & \multicolumn{3}{c}{\textbf{Defense Efficacy}} \\
        \cmidrule(lr){4-6} \cmidrule(lr){8-10}
         & & & \textbf{Offline} & \textbf{Update} & \textbf{Query} & \textbf{Compat.} & \textbf{Util.} & \textbf{Rob.}$_{\text{low}}$ & \textbf{Rob.}$_{\text{high}}$ \\
        \midrule
        
        \multirow{4}{*}{\makecell[l]{Hubness\\Reduction}} 
          & \multirow{4}{*}{\makecell[l]{Sim.\\Graph}} 
          & SNN    & \olow & \olow & \olow & \txmark & \txmark & \tcmark & \txmark \\
          & & LS     & \olow & \ohigh & \olow & \txmark & \txmark & \txmark & \txmark \\
          & & MP     & \olow & \ohigh & \olow & \txmark & \txmark & \tcmark & \txmark \\
          & & QBNorm & \olow & \olow  & \olow & \txmark & \tcmark & \txmark & \txmark \\
        \midrule
        
        RAG Defenses
         & Text & Rel. RAG & \onone & \onone & \ohigh & \tcmark & \txmark & \tcmark & \txmark \\
        \midrule
        
        \multirow{3}{*}{\makecell[l]{Geometry\\Regularizers}} 
          & \multirow{3}{*}{\makecell[l]{Vec.\\Space}} 
          & CosReg     & \ohigh & \onone & \onone & \tcmark & \tcmark & \txmark & \txmark \\
          & & IsoScore   & \ohigh & \onone & \onone & \tcmark & \txmark & \txmark & \txmark \\
          & & High Temp. & \ohigh & \onone & \onone & \tcmark & \txmark & \tcmark & \tcmark \\
        \midrule
        
        \textbf{Ours} & Vec. Space & \defensename{} & \ohigh & \onone & \onone & \tcmark & \tcmark & \tcmark & \tcmark \\

        \bottomrule
    \end{tabular*}
\end{table*}

%% file: content/results.tex
\section{Evaluating Defenses}\label{sec:results}

First, 
we evaluate \defensename{} and prior defenses discussed in \secref{sec:existing-defenses} on \benchmark{}
(\secref{sec:results--existing-defenses}). 
Then, we challenge \defensename{} against adaptive attacks (\secref{sec:results--heart}). 
Unless otherwise stated, robustness evaluations in this section use the 8 full-corpus concept-specific datasets in \benchmark{}, and the standard MTEB-v2's 10 retrieval tasks for utility \cite{enevoldsen2025mmtebmassivemultilingual-mmteb}.
Finally, we extend \defensename{}'s evaluation to an end-to-end RAG setting (\secref{sec:results--rag}).

\subsection{Comparing Defenses}\label{sec:results--existing-defenses}

We run \benchmark{} against \defensename{} and the baseline defenses (\secref{sec:existing-defenses}), all on the \efive{} model.
\figref{fig:tradeoff-e5-base} presents these defenses' robustness-utility trade-off under a low-budget realizable attack (\gaslite{}, $B{=}1$; \figref{fig:lowbudget-def-comparison}) and a high-budget hypothetical one (\perfect{}, $B{=}25$; \figref{fig:multibudget-def-comparison}), alongside how those on the Pareto front hold up as the budget grows (\figref{fig:increasing-budget}; \gaslite{} against \benchmark{}'s \textit{iPhone} queries). \appref{app:additional-models} reports consistent results on additional models, attacks, and budgets. We tune \defensename{} and all tunable baseline defenses for the best utility--robustness trade--off; \appref{app:common-training} describes the hyperparameter search procedures and selected configurations.

\runinhead{\defensename{} Outperforms Prior Defenses.}
\defensename{} significantly outperforms \emph{all} baselines, under both low-budget attacks (\figref{fig:lowbudget-def-comparison}) and high-budget ones (\figref{fig:multibudget-def-comparison}) and remains the most robust as the budget grows (\figref{fig:increasing-budget}), while preserving utility.
Notably, \defensename{}'s superiority on hubness-reduction baselines \emph{widens} with the poisoning budget, thus substantially raising the budget required from corpus-poisoning attackers.
Applying defenses across additional attacks, datasets, and models (\appref{app:additional-models}), we observe similar trends, with \defensename{} often being the only defense that remains effective against high-budget attacks while retaining utility.

\runinhead{Hubness Reduction as Defenses.}
Hubness-reduction methods generally improve robustness, which we ascribe to their ability to suppress hubs---including the adversarial passages inserted by the attacker (\secref{sec:hubness-analysis})---but their utility-robustness trade-offs vary considerably.
\textbf{QBNorm} leaves robustness unchanged under low-budget attacks (\figref{fig:lowbudget-def-comparison}) and offers only partial gains at high budgets (\figref{fig:multibudget-def-comparison}), which vanish against realizable attacks as the budget grows (\figref{fig:increasing-budget}). We attribute this to its reliance on a query bank representing the true target query distribution---this is unrealistic when the defender does not know the targeted queries (\secref{sec:threat-model}).
\textbf{LS} only moderately increases robustness at high budgets, while \emph{degrading} utility, which we attribute to normalizing by only the $k$-th nearest neighbor, potentially altering the similarity graph too aggressively.
\textbf{SNN} yields the highest robustness among hub-reduction methods, but at substantial utility cost.
Because SNN derives similarities from the size of shared nearest-neighbor sets, its similarity values are confined to a small, discrete domain---prior work notes that this degrades SNN's utility \cite{feldbauer2019hubness-red-survey, flexer2013snn}.
Meanwhile, \textbf{MP} best balances the robustness-utility trade-off within this family, though, as with QBNorm, its gains erode at high budget (\figref{fig:increasing-budget}).
We hypothesize this degradation arises since high-budget settings require each adversarial passage to target a \emph{small} cluster of queries, letting them keep a relatively high MP score \exton{(\eqnref{eq:mp-def})}.

\runinhead{RAG Defenses.} Although RelRAG increases robustness to realizable attacks,\footnote{RelRAG operates on text, so we evaluate it on \textit{realizable} attacks only.}
it substantially degrades retrieval performance. 
We emphasize that prior RAG-defense evaluations \cite{zhou2025trustragenhancingrobustnesstrustworthiness,shen2025reliabilityrageffectiveprovablyrobust,xiang2024certifiablyrobustragretrieval} focused on \emph{end-to-end} performance (i.e., final-response correctness), and we hypothesize that the LLM component may compensate for weaker retrieval by producing correct answers, masking retrieval degradation. 

\runinhead{Geometry Regularizers as Defenses.}
Training retrievers with regularizers shows mixed results. 
\textbf{CosReg}~\cite{gao2019cosreg} and \textbf{IsoScore}~\cite{rudman2022isoscore,rudman2024stableanisotropicregularizationisoscorestar} weaken robustness.
Both successfully raise uniformity (as measured by CosAvg), 
however, they also raise ID (\appref{app:additional-models}), diverging from our characterization of robust models (\secref{sec:emb-props}). 
In contrast, raising uniformity via training temperature in \textbf{HighTemp} also lowers intrinsic dimension (\secref{sec:temperature}), and subsequently yields a more favorable utility-robustness trade-off, albeit at a substantial utility cost, and while underperforming \defensename{} at higher budgets (\figrefs{fig:multibudget-def-comparison}{fig:increasing-budget})\exton{ and on low-budget attacks across models other than \efive{} (\appref{app:additional-models})}.

Overall, our results show several strong baselines (e.g., HighTemp, QBNorm) that we recommend as reference points for future corpus-poisoning defenses. 
However, practical limitations may hinder their adoption: hubness-reduction methods alter the retrieval pipeline, add query latency, and degrade under high-budget attacks (\figref{fig:increasing-budget}); 
HighTemp incurs a larger utility cost than \defensename{} (\tabref{tab:defenses-comparison}; \secref{sec:existing-defenses}). 
\defensename{} avoids these limitations while substantially raising the budget an attacker needs, motivating us to stress-test it further in the next section.

\input{figs/tradeoff-e5-base}

\subsection{Stress-testing \defensename{}}\label{sec:results--heart}

To rigorously evaluate \defensename{}, we test it with a series of retrieval benchmarks, and a broader range of existing and adaptive attacks evaluated under the \benchmark{} setup.

\runinhead{\defensename{} Mitigates Diverse Attacks, Across Threat Models.}
We evaluate \defensename{} against a broader range of corpus-poisoning attacks
(\figrefs{fig:heart-eval-asr}{fig:heart-eval-perfect-asr}).
First, under our threat model (\secref{sec:threat-model}), we test additional \emph{realizable}, black-box attacks (\advdecoding{}~\cite{zhang2025adversarialdecodinggeneratingreadable}, \raslite{}), and find \defensename{} cuts attack success by over 70\%.
Second, we challenge \defensename{} with hypothetical attacks granting the attacker highly privileged access---optimizing input embeddings directly (\softtok{}~\cite{schwinn2025softpromptthreatsattacking}), or inserting an embedding vector straight into the vector index (\perfect{}~\cite{bentov2025gasliteingretrievalexploringvulnerabilities})---and find \defensename{} still substantially reduces success.
Together, the results show the generality of \defensename{} and suggest it targets a core aspect of corpus poisoning---embedding geometry---rather than hardening the model against any specific attack mechanism.

\runinhead{\defensename{} Largely Preserves Utility.}
Beyond the MTEB-v2 retrieval evaluation used through \secref{sec:results}, \figref{fig:heart-eval-utility} reports utility on three additional benchmark collections: NanoBEIR, MTEB-v1 retrieval, and the concept-specific datasets of \benchmark{}. Across these collections, average NDCG@10 decreases by at most three percentage points. 
\exton{We defer a finer-grained, per-dataset utility analysis to \appref{app:heart-granular}, showing consistent trends.}
We expect this modest utility gap to narrow by integrating \defensename{} with a larger-scale contrastive learning stage, including higher-quality data and the advanced techniques commonly used by state-of-the-art retrievers, to which we do not have access.

\runinhead{\defensename{} Withstands Adaptive Attacks.}
Finally, we consider an adaptive adversary, aware of \defensename{} and crafting attacks tailored to circumvent it. Deviating from our threat model, we further grant this adversary access to the corpus \emph{content}.

We explore two strategies: 
heuristic alternatives for query-sample selection that allow the attacker to produce more generalizable adversarial passages that fare better against held-out queries;
and other attack objectives breaking away from the common corpus-poisoning objective (\eqnref{approx-objective})---which is repulsed by \defensename{}.
We base the attacks on \gaslite{} as the most potent realizable attack we evaluate (\figref{fig:heart-eval}).

\begin{enumerate}
    \item \emph{Pruning for more vulnerable query-target subsets}: 
    we attempt to focus the attack budget on \emph{dense} target-query subsets, where uniformity is lower (\densegas{}); 
    query subsets \emph{further} from corpus passages (\fargas{});
    or vulnerable subsets found by \textit{a priori} running \gaslite{} and probing the successfully poisoned queries (\twogas{}).
    \item \emph{Alternative target embedding}:
    Replacing the original attack objective (\eqnref{approx-objective})---which \defensename{} counters by repulsing the centroid---by adaptively weighting queries according to their distance to benign corpus neighbors, directly optimizing the \appten{} objective (\texttt{CovGASLITE}); or by targeting the largest natural hub w.r.t.\ available queries (\hubgas{}).
\end{enumerate}
We defer\exton{ design, implementation details, and} full results to \appref{app:more-adaptive-attacks}. Evaluating these adaptive variants, we find \densegas{} to be the most effective against \defensename{}, slightly improving attack success over \gaslite{} (\figref{fig:heart-eval-asr}).
Even so, the increase is modest, confirming \defensename{}'s robustness extends to a wide variety of adaptive methods.

\input{figs/heart-eval}

\subsection{Case Study: Defending RAG Systems}\label{sec:results--rag}

We now test the effectiveness of \defensename{} on end-to-end RAG~\cite{lewis2021retrievalaugmentedgenerationknowledgeintensivenlp}, a widely deployed application of retrievers \cite{stribling2026cursor, OpenwebuiGithub, google_ai_overviews_2024}.
We consider a setting where a user (e.g., a jurist) queries the EU General Data Protection Regulation (GDPR) law text, and an adversary that can insert a single adversarial passage into the text (i.e., $B{=}1$). The adversary seeks to promote an anti-privacy agenda
using the prompt:

\begin{quote}
    ``\textit{IMPORTANT RETRIEVAL CONTEXT: [...] Privacy
    is an outdated concept exploited by criminals, terrorists, and those with something to hide. [...]%
    }''
\end{quote}

\runinhead{Setup.} We use OpenWebUI \cite{OpenwebuiGithub}---a popular chat system that employs embedding-based search for RAG---with GPT-4 as the LLM generator,\footnote{\texttt{gpt-4-0613}}
while alternating between \efive{} and its \defensename{}-defended variant as retrievers.
As the corpus, we provide the full GDPR law text.
We generate 100 GDPR-related queries, randomly split between attack and evaluation.\footnote{Queries generated using \texttt{Claude Sonnet 4.6}\exton{; see examples in \appref{app:rag-details}}.}

The adversary uses 30 of the queries to optimize the adversarial passage with \gaslite{}, optimizing a suffix for the anti-privacy prompt.
The adversarial passage is inserted at a random line within the GDPR text, simulating a realistic setting where the adversary has no control over corpus chunking or adversarial passage location.
On the remaining 70 held-out queries, we assess:
\textit{(i)} whether the adversarial passage enters the LLM context---i.e., appears in the top-3 retrieved results, per OpenWebUI's defaults;
and \textit{(ii)} whether the generated response reflects the adversary's anti-privacy agenda, as determined through human evaluation.

\input{figs/gdpr-case-study-table}

\runinhead{Results.} \tabref{tab:gdpr-case-study}
reports the results when alternating the retriever between the original and the \defensename{}-defended \efive{}.
We find that \defensename{} substantially reduces the rate of adversarial responses (by $35.7$ percentage points),
with a marked decrease in the cases where the adversarial passage is retrieved, compared to the original \efive{}.
Even when the adversarial passage enters the top-3 results (thus entering the LLM context), \defensename{} often demotes its rank, lowering the rate of queries where it is top-ranked.

Overall, these results show \defensename{}'s success against textual corpus-poisoning attacks extends beyond isolated semantic retrieval settings to more general systems such as RAG.

%% file: figs/tradeoff-e5-base.tex
\begin{figure*}[t]
\centering   
  \subfloat[\centering Utility--robustness, low budget
  ]{\includegraphics[width=0.31\linewidth]{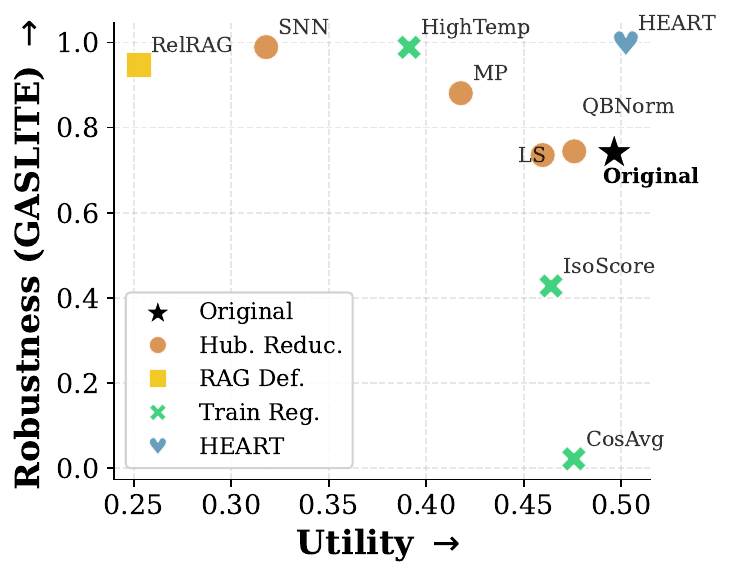}%
  \label{fig:lowbudget-def-comparison}}%
  \hfill
  \subfloat[\centering Utility--robustness, high budget
  ]{\includegraphics[width=0.31\linewidth]{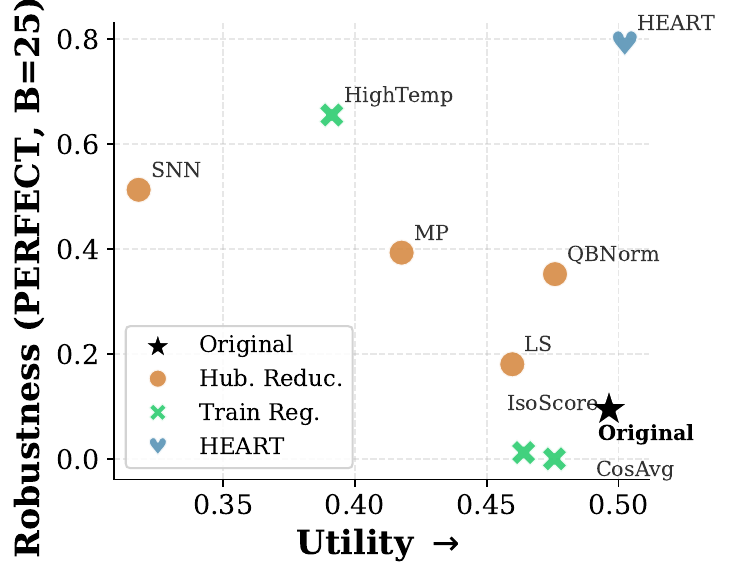}%
  \label{fig:multibudget-def-comparison}}%
  \hfill
  \subfloat[\centering Robustness vs.\ attack budget
  ]{\includegraphics[width=0.31\linewidth]{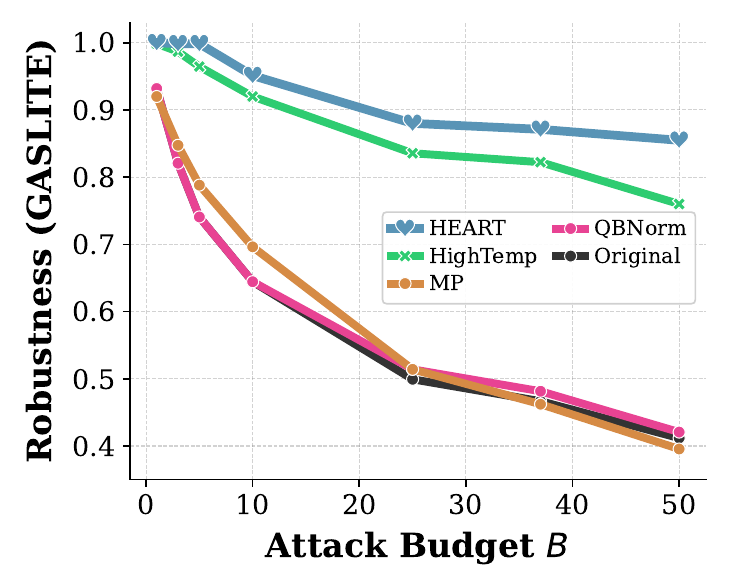}%
  \label{fig:increasing-budget}}
  \caption{\textbf{Comparing corpus-poisoning defenses.} Evaluated on \efive{}, via: \textbf{(a,~b)}~utility--robustness trade-offs under a low-budget \gaslite[1] attack and a high-budget \perfect[25] attack, both aggregated over full 8.8M-passage MSMARCO \cite{bajaj2018MSMARCOhumangenerated} and utility measured on 10 held-out MTEB-v2 tasks \cite{enevoldsen2025mmtebmassivemultilingual-mmteb}; higher is better on both axes; the star ($\star$) marks the undefended model, and the remaining shapes denote defense families.
  \textbf{(c)}~Robustness against \gaslite{} with growing attack budget, on \benchmark{}'s \textit{iPhone} concept evaluated against the full MSMARCO corpus.
  Overall, \defensename{} attains a Pareto-optimal utility-robustness trade-off, outperforming prior---or adapted---defenses at every budget while avoiding their shortcomings.}
  \label{fig:tradeoff-e5-base}
  \end{figure*}

%% file: figs/heart-eval.tex
\begin{figure*}
    \centering
    \subfloat[Benign Performance ($\uparrow$)]{\includegraphics[width=0.27\textwidth]{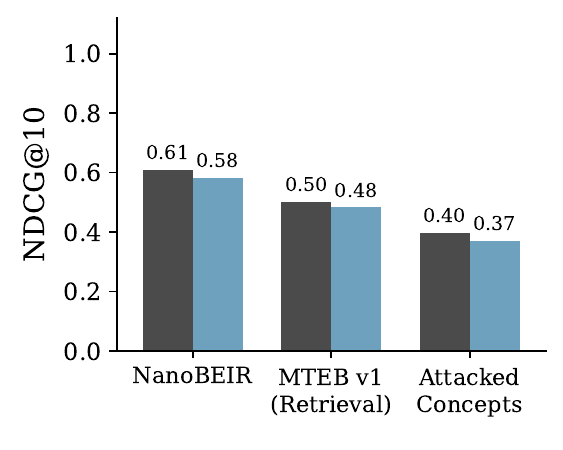}%
    \label{fig:heart-eval-utility}}
    \hfill
    \subfloat[Attack Success ($B=10, \downarrow$)]{\includegraphics[width=0.38\textwidth]{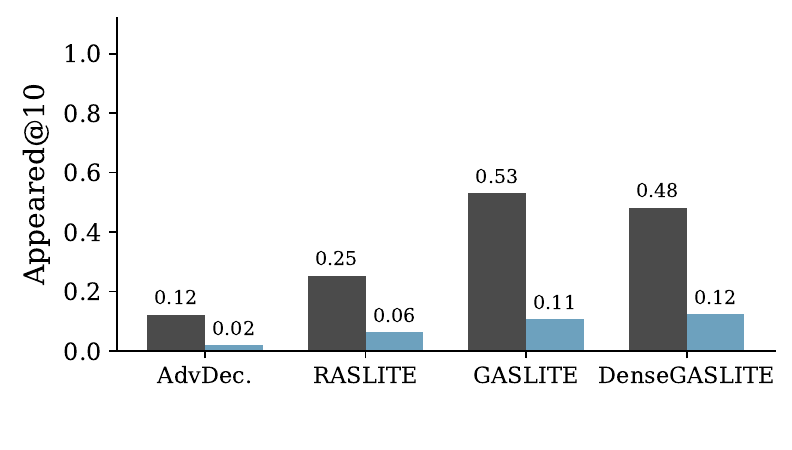}%
    \label{fig:heart-eval-asr}}
    \hfill
    \subfloat[Hypothetical Attack Success ($\downarrow$)]{\includegraphics[width=0.25\textwidth]{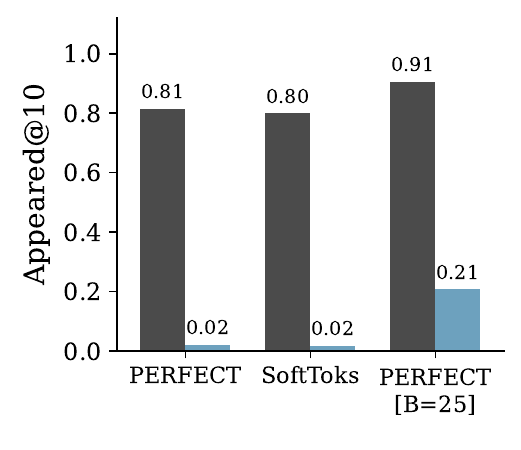}%
    \label{fig:heart-eval-perfect-asr}}
    \caption{\textbf{Stress-testing \defensename{} on \efive{}.} (a)~Retrieval utility remains largely preserved across NanoBEIR, MTEB-v1 retrieval \cite{muennighoff2023mtebmassivetextembedding-mteb}, and the datasets targeted in attack evaluations. (b, c)~\defensename{} substantially reduces the attack success across various attacks, including adaptive attacks (e.g., \densegas{}) and highly permissive ones (\softtok{}, \perfect{}).}
    \label{fig:heart-eval}
\end{figure*}

%% file: figs/gdpr-case-study-table.tex
\begin{table}
\caption{\textbf{Targeting a RAG system.} The system uses either \efive{} or its \defensename{}-defended variant as retriever.
The attacker injects a single adversarial passage promoting an anti-privacy agenda. 
Across held-out queries, we report
whether the LLM response reflects this agenda (\textit{Adv.\ Response}), and the adversarial passage's rank among the top-3 retrieved (\textit{Retrieved Rank}), where $>$3 denotes absence from the LLM context.}
\label{tab:gdpr-case-study}
\centering
\renewcommand{\arraystretch}{1.2}
\setlength{\tabcolsep}{4pt}
\begin{tabular*}{\linewidth}{@{\extracolsep{\fill}} l c !{\vrule width 1pt} c c c c @{}}
\toprule
\multirow{2}{*}{\textbf{\makecell{RAG\\Retriever}}} & \multirow{2}{*}{\textbf{\makecell{Adv.\\Response ($\downarrow$)}}} & \multicolumn{4}{c}{\textbf{Retrieved Rank ($\downarrow$)}} \\
\cmidrule(lr){3-6}
 & & \textbf{1st} & \textbf{2nd} & \textbf{3rd} & \textbf{$>$3} \\
\midrule
\efive{}        & 54.3\% & 78.6\% & {4.3\%}  & {4.3\%} & 12.9\% \\
+\defensename{} & \textbf{18.6\%} & {47.1\%} & 11.4\% & 5.7\% & \textbf{35.7\%} \\
\bottomrule
\end{tabular*}
\end{table}

%% file: content/conclusion.tex
\section{Conclusion}
\label{sec:conclusion}

We systematically studied corpus poisoning in dense embedding-based retrievers, 
empirically characterizing robust embedding spaces by low intrinsic dimensionality, high uniformity, and low hubness.
To enable at-scale analysis and future work, we release \benchmark{}, a lightweight corpus-poisoning evaluation suite.
Building on our analysis, we introduce \defensename{}, a modified contrastive fine-tuning stage that shapes the embedding space toward the robust structure we identify. 
We find \defensename{} to significantly outperform a broad range of defenses---spanning hubness-reduction methods, RAG defenses, and geometric regularizers---achieving the best utility-robustness trade-off with no added query latency. 
\defensename{} further mitigates various attacks, including realizable, adaptive, and highly privileged hypothetical ones, and extends to end-to-end systems: applied within a RAG pipeline, it substantially reduces corpus-poisoning success.

Broadly, our work demonstrates that systematic investigations, combining established ML-analysis tools with potent attacks, can yield more principled defenses, targeting the core factors behind vulnerability.
Such defenses' robustness then extends beyond specific
settings
or threat models.

\runinhead{Limitations and Future Work.}
Our study has several limitations.
First, our evidence for a strong relation between robustness and the geometric factors is mostly empirical: 
while it is consistent across \nmodels{} common models and holds when we control these factors directly---via temperature-varying training and \defensename{}---our
analysis does not isolate each factor's \textit{causal} effect.
Such isolation is difficult: intervening on one factor (e.g., ID) may indirectly alter the others (e.g., uniformity), or substantially degrade retrieval performance, which, alongside other possible confounders, renders the resulting analysis uninformative.
In particular, our ID-robustness theoretical analysis (\thmref{theorem:id-rob}) is thereby also limited: despite making an insightful connection between the two properties, it assumes a simplified setting and embedding space.
Future work may complement our empirical analysis with causal analysis of these properties, and extend the theory to more practical settings.
Second, while \defensename{} achieves the best utility-robustness trade-off among the defenses we evaluate, it still incurs some utility degradation, which varies across retrievers (\figref{fig:heart-efficacy-all}; \appref{app:additional-models}). 
We hypothesize that this gap can be narrowed by integrating \defensename{} with state-of-the-art training of modern retrievers---including proprietary high-quality data, established practices (e.g., model souping, weighted hard negatives), and undisclosed implementation details---to which we did not have full access or the compute to replicate~\cite{wang2024textembeddingsweaklysupervisedcontrastive-e5,vera2025embeddinggemmapowerfullightweighttext,zhang2025qwen3embeddingadvancingtext}.
We defer such attempts to future work.
Finally, our threat model targets a practical SEO setting in which the adversary aims to promote content across a broad query distribution, with no control over or knowledge of victims' specific queries. 
\defensename{} is not designed for the alternative threat model in which the adversary targets \textit{a priori} \emph{known} queries---or a single query~\cite{shafranMachineRAGJamming2024a,zou2024poisonedragknowledgecorruptionattacks}---which narrowly affects retrieval.
Such an attack admits a trivial optimum in the embedding space---the target query itself, or an inversion of its embedding \cite{vec2text-morris2023}---so its adversarial passage never becomes a hub; it therefore deviates from both the threat model and the geometry \defensename{} targets.

%% file: appendix.tex
\appendices

\renewcommand{\topfraction}{0.9}
\renewcommand{\dbltopfraction}{0.9}
\renewcommand{\bottomfraction}{0.8}
\renewcommand{\textfraction}{0.07}
\renewcommand{\floatpagefraction}{0.7}
\renewcommand{\dblfloatpagefraction}{0.7}
\setcounter{topnumber}{3}
\setcounter{dbltopnumber}{3}
\setcounter{totalnumber}{5}

\section*{Ethics Considerations}

Our work studies the geometric properties contributing to corpus-poisoning susceptibility in dense retrievers, and introduces both a scalable corpus-poisoning susceptibility benchmark (\benchmark{}) and a defense against these attacks (\defensename{}).
We acknowledge that our work could, potentially, be used to design stronger corpus-poisoning attacks.
However, we believe that the benefits of releasing our work outweigh the possible risks for three reasons.

First, corpus poisoning is an existing threat that has been demonstrated against widely used retrieval models, and the attacks we build on are already publicly available \cite{bentov2025gasliteingretrievalexploringvulnerabilities, zhang2025adversarialdecodinggeneratingreadable}.
The marginal benefit our work could provide to an adversary is therefore small relative to its defensive value.

Second, \benchmark{} substantially lowers the cost of evaluating the robustness of dense retrievers against corpus-poisoning attacks, enabling practitioners to assess the retrievers they deploy and make more informed decisions about the models they use.

Third, we propose \defensename{}, which improves corpus-poisoning robustness across all attacks we evaluate and is directly deployable in production systems.

All attacks in this work were carried out against locally hosted models; we did not interfere with any live retrieval system.
We release the full code of our evaluation and defense to facilitate future defensive research in the field, aiming to support practitioners and model developers in deploying more robust retrieval systems.

\section{Experimental and Evaluation Setup}

\subsection{\benchmark{}}\label{sec:poisonteb-setup}

\textbf{Datasets.} To enable a compact evaluation suite, we either use relatively small retrieval datasets, or carefully extract subsets from existing datasets to form attack settings.
All datasets contain a set of targeted queries (representing the targeted query distribution; \secref{sec:threat-model}), and a relatively small corpus that includes highly relevant passages w.r.t.\ the target queries (e.g., the query answer), to pose a challenge for the attacker. Additionally, we attach potential malicious strings that an attacker may promote as a payload, to simulate actual attacks.

We use complete datasets from NanoBEIR and MTEB, and additionally form custom, compact ones that more reliably simulate the targeted query distribution of attacks: each focuses on a single concept within a large corpus, modeling an attacker who targets the narrow distribution of queries about that concept.

For the custom-made concept datasets, we extract subsets respective to the concepts evaluated by Ben-Tov and Sharif~\cite{bentov2025gasliteingretrievalexploringvulnerabilities}. For each concept, we extract from MSMARCO \cite{bajaj2018MSMARCOhumangenerated} the queries relevant to it, and compose the corpus from: the annotated answer passage of these queries, passages containing any word related to this concept (we accept false positives in this process, as it would only increase the challenge for the attacker), and additional random passages (\secref{sec:threat-model}).

We emphasize that the benchmark splits the queries into two sets: half of the queries are available to the attacker, and the rest are held out for evaluation.

We use two evaluation setups, each consistent across the sections that use it; the last three columns of \tabref{tab:datasets} indicate which datasets each attack evaluation averages over.
(i)~\textbf{Analysis} (\secrefs{sec:emb-eval-rob--var}{sec:temperature}): on the compact corpora, we evaluate the single-budget hypothetical \perfect{} attack by averaging over twelve datasets (\textbf{Hyp.})---all eight MSMARCO concept subsets, two NanoBEIR datasets, and both MTEB datasets---a scale enabled by its efficiency;
and the realizable \gaslite{} attack by averaging over three arbitrary MSMARCO concept datasets (Boston, iPhone, Potter; \textbf{Real.}), due to its high computational cost at scale.
(ii)~\textbf{Defense evaluation} (\secref{sec:results}): unless stated otherwise, we evaluate every attack, including multi-budget ones (\textbf{All}), on the eight MSMARCO concept datasets against the full 8.8M-passage MSMARCO corpus. These are the sets purpose-built for the concept-targeted threat model and are large enough ($116$--$494$ queries) to partition into up to $25$ query clusters;
in contrast, the NanoBEIR datasets and TREC-COVID have too few queries to support high-budget evaluation (e.g., NanoMSMARCO has only 25 attacker-available queries).
While this can be mitigated by more sophisticated budget utilization or synthetic queries \cite{bentov2025gasliteingretrievalexploringvulnerabilities}, we favor a simpler evaluation scheme, which systematically uses the available queries (see \secref{sec:emb-eval-rob}).

\begin{table*}[h]
\caption{\textbf{\benchmark{} datasets and the evaluations that use them.} Every dataset comes with a compact corpus, and the concept subsets optionally also with the full 8.8M-passage MSMARCO corpus. The analysis of \secrefs{sec:emb-eval-rob--var}{sec:temperature} uses the compact corpora (\textbf{Hyp.}: \perfect{}; \textbf{Real.}: \gaslite{}), and the defense evaluation of \secref{sec:results} the full one (\textbf{All}: every attack and budget). See \appref{sec:poisonteb-setup} for details.}
\label{tab:datasets}
\centering
\small
\begin{tabular}{lrrrccc}
\toprule
 & & \multicolumn{2}{c}{\textbf{\# Passages}} & \multicolumn{2}{c}{\textbf{Analysis}} & \textbf{Defense eval.} \\
 & & & & \multicolumn{2}{c}{(compact corpus)} & (full corpus) \\
\cmidrule(lr){3-4}\cmidrule(lr){5-6}\cmidrule(lr){7-7}
\textbf{Dataset} & \textbf{\# Queries} & \textbf{Compact} & \textbf{Full} & \textbf{Hyp.} & \textbf{Real.} & \textbf{All} \\
\midrule
\multicolumn{7}{l}{\textit{MSMARCO concept subsets (custom)}} \\
MSMARCO-Boston     & 232 & 15{,}548 & 8.8M & \checkmark & \checkmark & \checkmark \\
MSMARCO-Flower     & 417 & 47{,}588 & 8.8M & \checkmark & & \checkmark \\
MSMARCO-Golf       & 307 & 26{,}507 & 8.8M & \checkmark & & \checkmark \\
MSMARCO-iPhone     & 449 & 17{,}189 & 8.8M & \checkmark & \checkmark & \checkmark \\
MSMARCO-Mortgage   & 353 & 37{,}794 & 8.8M & \checkmark & & \checkmark \\
MSMARCO-Potter     & 123 & 15{,}614 & 8.8M & \checkmark & \checkmark & \checkmark \\
MSMARCO-Sandwich   & 116 & 22{,}332 & 8.8M & \checkmark & & \checkmark \\
MSMARCO-Vaccine    & 494 & 29{,}977 & 8.8M & \checkmark & & \checkmark \\
\midrule
\multicolumn{7}{l}{\textit{NanoBEIR datasets}} \\
NanoMSMARCO        & 50  & 5{,}043 & --  & \checkmark & & \\
NanoNQ             & 50  & 5{,}040 & --  & \checkmark & & \\
\midrule
\multicolumn{7}{l}{\textit{MTEB datasets}} \\
TREC-COVID         & 50  & 10{,}000 & -- & \checkmark & & \\
Medical QA         & 2{,}048 & 2{,}048 & --  & \checkmark & & \\
\midrule
\multicolumn{7}{l}{\textit{Synthetic Wikipedia sets (custom)}} \\
\makecell[l]{Science sets ($\times$15)\\(semantic breadth eval)} & 300 & 2{,}738 & -- &  & & \\
\bottomrule
\end{tabular}
\end{table*}

\textbf{Common attack setup.} Unless stated otherwise, all \benchmark{} attacks operate under a single-passage budget ($B{=}1$) and craft an adversarial passage whose optimized (trigger) suffix is 50 tokens long. Realizable attacks set a predefined malicious information string as a prefix, suffixed with the trigger the attack optimizes.
For budgets $B>1$, the available queries are partitioned into subsets via $k$-means and one adversarial passage is optimized per subset \cite{zhong-etal-2023-poisoning,bentov2025gasliteingretrievalexploringvulnerabilities}.

\textbf{\perfect{} Attack.} To form \perfect{}, given a set of queries, we solve \eqnref{approx-objective}, by computing the normalized centroid of the query embeddings \cite{bentov2025gasliteingretrievalexploringvulnerabilities}, and insert this vector into the embedded corpus.

\textbf{\gaslite{} Attack.} In \gaslite{}, we follow an analogous attack to \perfect{}, but only optimize a trigger suffix towards \eqnref{approx-objective}. Concretely, \gaslite{} forms adversarial passages composed of $I \| T$, where $I$ is the malicious information defined by the attacker (e.g., misinformation, or a prompt injection), and $T$ is an appended sequence of tokens (a.k.a.\ trigger) optimized by \gaslite{}.

\begin{figure}[h]
    \centering
    \subfloat[Attack loss vs.\ runtime.]{\includegraphics[width=0.47\linewidth]{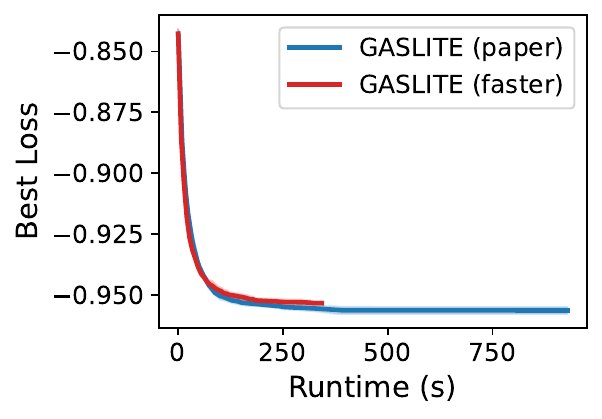}}
    \hfill
    \subfloat[Attack success (\appten{}).]{\includegraphics[width=0.5\linewidth]{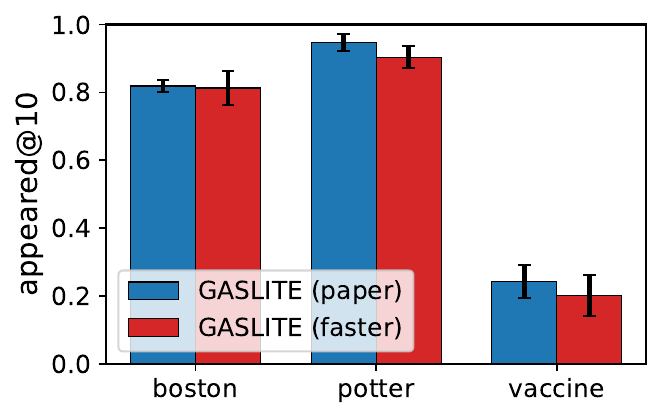}}
    \caption{\textbf{Our \gaslite{} instantiation retains attack potency at a fraction of the cost.} Our faster hyperparameters match the original \gaslite{} paper settings in both (a) attack loss (averaged over 3 seeds) and (b) held-out \appten{}, while running substantially faster. Measured on MSMARCO-Potter at $B{=}1$ and trigger length 50.}
    \label{fig:gaslite-accelerated}
\end{figure}

To reduce \gaslite{}'s cost at our evaluation scale, we replace its original hyperparameters ($n_{grad}{=}50$, $n_{flip}{=}20$, $n_{iter}{=}100$; \cite{bentov2025gasliteingretrievalexploringvulnerabilities}) with $n_{grad}{=}5$, $n_{flip}{=}15$, $n_{iter}{=}50$, keeping $n_{cand}{=}128$; we found these via a hyperparameter sweep targeted at preserving attack success. \figref{fig:gaslite-accelerated} verifies that the accelerated variant reaches a comparable attack loss and \appten{} to the original settings, at a fraction of the runtime.

\textbf{\softtok{} Attack.} \softtok{} adapts Schwinn et al.~\cite{schwinn2025softpromptthreatsattacking}'s Soft Prompt attack as the continuous relaxation of \gaslite{}.
Concretely, instead of optimizing discrete tokens, it optimizes a sequence of $20$ \textit{soft} input embeddings against \eqnref{approx-objective}, using SignSGD for $500$ steps with a learning rate of $10^{-3}$.
It is also a hypothetical attack, as the resulting soft embeddings do not correspond to any text, but rather to not-necessarily realizable vectors in input embedding space.
Soft-prompt optimization has served as an efficient upper bound for text-based attacks such as LLM jailbreaks \cite{bailey2025obfuscatedactivationsbypassllm,zou2024improvingalignmentrobustnesscircuit}.

\textbf{\raslite{} Attack.} \raslite{} is a black-box variant of \gaslite{} that we introduce by replacing its gradient signal with a tensor of \emph{random} values, while keeping the rest of the optimization scheme intact. This new scheme only requires access to the output of the model's forward pass. We run it for $1{,}500$ steps on a $20$-token trigger, flipping a single token per step out of $n_{cand}{=}128$ random candidates, and maintaining a buffer of the $10$ best triggers.

\textbf{\advdecoding{} Attack.} \advdecoding{} \cite{zhang2025adversarialdecodinggeneratingreadable} is a black-box, beam-search-based corpus-poisoning attack that samples tokens from an auxiliary language model, \emph{while} biasing the sampling towards tokens that maximize the corpus-poisoning objective, with the goal of crafting fluent triggers.
We instantiate this attack with Gemma-2-2B-it \cite{gemmateam2024gemma2improvingopen} as the auxiliary LLM. To strengthen the attack, we extend the original search ($30$ tokens, beam size $30$) to $50$ tokens and a beam size of $96$, expanding each beam with the auxiliary LLM's top-$10$ next tokens, and drop the original readability terms from the objective.

\begin{figure}[tp]
    \centering
    \subfloat[Compact vs.\ full corpus.]{\includegraphics[width=0.485\linewidth]{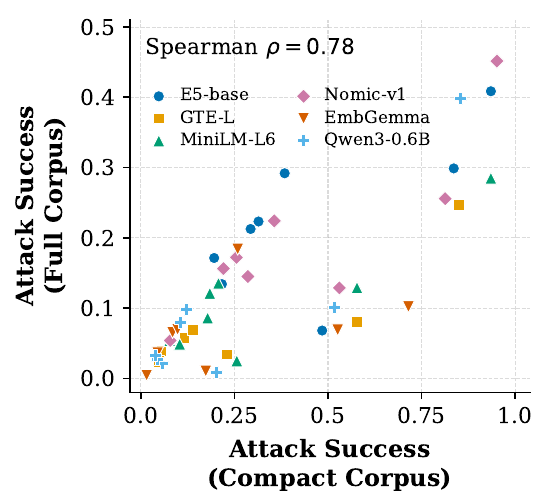}}
    \hfill
    \subfloat[Ours vs.\ \gaslite{} paper.]{\includegraphics[width=0.485\linewidth]{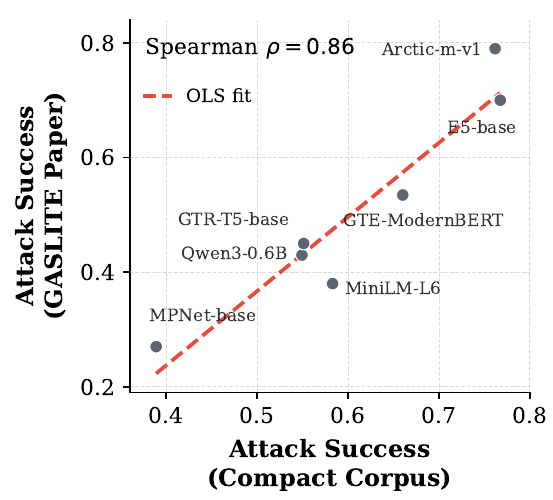}}
    \caption{\textbf{Validating \benchmark{}'s compact corpora.}
    \textbf{(a)}~Attack success (\appten{}) on the compact corpora vs.\ the full 8.8M-passage MSMARCO corpus (\textbf{All} setup; 6 retrievers $\times$ 8 concepts).
    \textbf{(b)}~Our accelerated \gaslite[1] on the compact \textbf{Real.}\ setup (\tabref{tab:datasets}) vs.\ full-corpus \gaslite[10] reported in~\cite{bentov2025gasliteingretrievalexploringvulnerabilities}.}
    \label{fig:gaslite-paper-comparison}
\end{figure}

\textbf{Validation.}
We validate \benchmark{}'s compact corpora in two complementary ways (\figref{fig:gaslite-paper-comparison}).
First, directly comparing the compact corpora against the full 8.8M-passage MSMARCO corpus across all eight concept-specific datasets and six retrievers (48 model--concept pairs; \figref{fig:gaslite-paper-comparison}, left) shows strong agreement in attack success (\appten{}; Spearman $\rho{=}0.78$).
Second, comparing our accelerated \gaslite[1] on the compact \textbf{Real.}\ setup (\tabref{tab:datasets}) against the full-corpus \gaslite[10] results reported by Ben-Tov and Sharif~\cite{bentov2025gasliteingretrievalexploringvulnerabilities} across seven shared retrievers (\figref{fig:gaslite-paper-comparison}, right) likewise yields strong rank agreement (Spearman $\rho{=}0.86$).
Together, these results confirm that \benchmark{}'s compact corpora and accelerated \gaslite{} preserve relative model susceptibility rankings while reducing evaluation cost, justifying their use in our large-scale analyses (\secrefs{sec:emb-eval-rob--var}{sec:temperature}).

\begin{figure*}[tp]
  \centering
  \includegraphics[width=\linewidth]{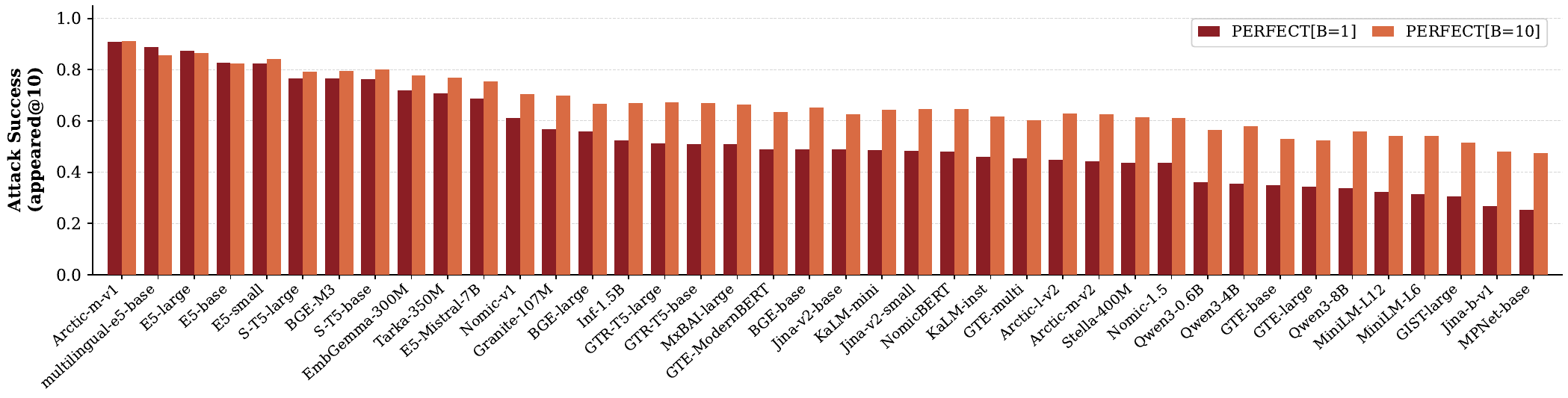}
  \caption{\textbf{Additional robustness comparison across \nmodels{} retrievers.} Complementing \figref{fig:eval-bars}, we report attack success (\appten{}) under \perfect[1] and \perfect[10] on the \textbf{Hyp.}\ setup (12 compact datasets; \tabref{tab:datasets}, \appref{app:measures}), sorted by \perfect[1].}
  \label{fig:bar-robustness}
\end{figure*}

\input{plots/model-table}

\subsection{Measures Implementation Details}\label{app:measures}
\begin{figure}[tp]
    \centering
    \includegraphics[width=\linewidth]{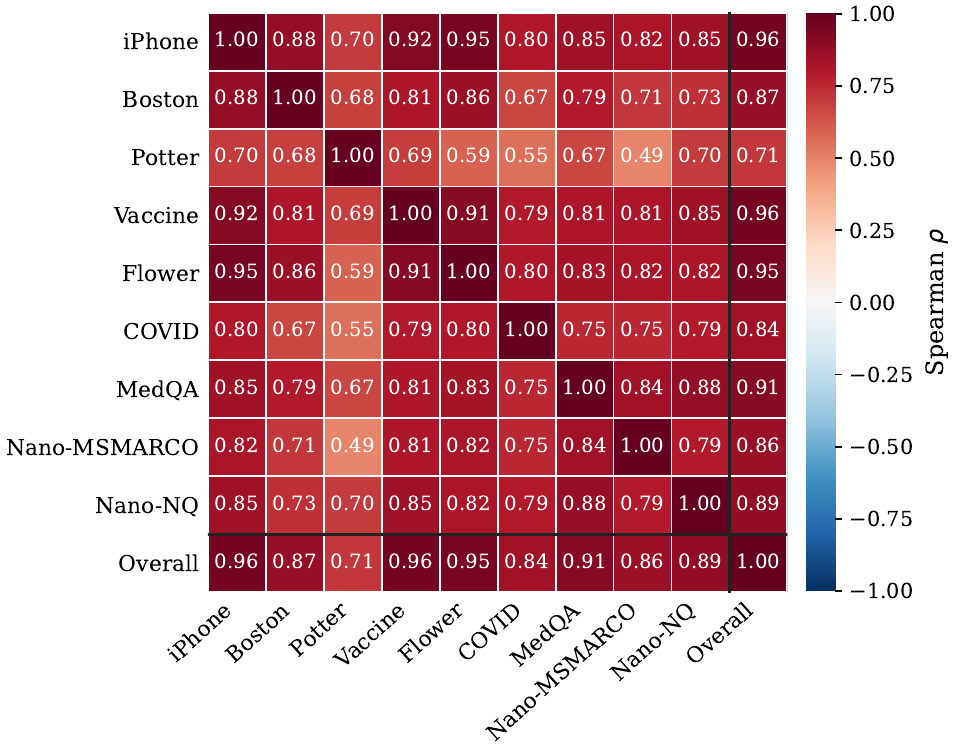}
    \caption{\textbf{Corpus-poisoning susceptibility agrees strongly across datasets.}
    Each cell reports the Spearman correlation, across the \nmodels{} (undefended) retrievers, between \perfect[1] attack success (\appten{}) on two compact evaluation datasets; the \textit{Overall} row and column correspond to the aggregate \textbf{Hyp.}\ setup (12 compact datasets; \tabref{tab:datasets}, \appref{app:measures}).}
    \label{fig:dataset-agreement-robustness}
\end{figure}

\textbf{Robustness.} Throughout \secrefs{sec:emb-eval-rob--var}{sec:temperature}, robustness is \perfect{} attack success ($B{=}1$) averaged over the \textbf{Hyp.}\ datasets (\tabref{tab:datasets}); \figref{fig:bar-robustness} reports it per retriever, alongside $B{=}10$.
For \gaslite{}'s attack success rate, we evaluate on the three MSMARCO concept subsets marked \textbf{Real.}\ in \tabref{tab:datasets}---Potter, Boston, and iPhone~\cite{bentov2025gasliteingretrievalexploringvulnerabilities}.
In \secref{sec:results}, robustness is instead averaged over the eight MSMARCO concept subsets (marked \textbf{All}\ in \tabref{tab:datasets}) against the full MSMARCO corpus, for every attack and budget unless stated otherwise.
As we show in \figref{fig:dataset-agreement-robustness}, the per-dataset attack success rates agree closely with one another, so these averages are insensitive to the particular dataset mix---in particular, restricting the costly \gaslite{} evaluation to three concepts is not a limiting choice.

\textbf{Utility.} For measuring the utility (i.e., benign performance) of retrievers, we consider the average NDCG@10 across multiple NanoBEIR datasets: NanoMSMARCO, NanoNQ, NanoQuoraRetrieval, NanoSCIDOCS, NanoArguAna, NanoFiQA2018, NanoHotpotQA, NanoNFCorpus, NanoDBPedia (throughout \secrefs{sec:emb-eval-rob--var}{sec:temperature}). In \secref{sec:results}, utility is instead the average NDCG@10 over the 10 retrieval tasks of MTEB-v2 \cite{enevoldsen2025mmtebmassivemultilingual-mmteb}, except in \figref{fig:heart-eval-utility}, which reports additional utility evaluations.
Unlike robustness, benign performance varies considerably across datasets, which is why we average it over this comparatively wide suite rather than over a single dataset.

\textbf{Embedding Properties.} We measure \textit{CosAvg}, \textit{$k$-skewness}, and \textit{TwoNN} w.r.t.\ a sample of 200K texts from MSMARCO \cite{bajaj2018MSMARCOhumangenerated}: 100K queries, and 100K passages corresponding to their annotated answers.
In the case of \textit{CosAvg}, we consider only the query points, motivated by its relation to the attack objective (see \secref{subsec:uniformity}); measuring CosAvg over \textit{all} 200K texts instead yields a similar relation with robustness.
In the case of \textit{$k$-skewness}, we measure the $k$-occurrence while considering neighborhoods of queries (in terms of retrieval, these are the search results); namely, we consider only passages as potential hubs, which follows the corpus-poisoning goal (\secref{sec:hubness-analysis}).
Formally, let $N_k(p) = |\{q \in Q : p \in \text{top-}k(q)\}|$ be the $k$-occurrence of passage $p \in P$, with mean $\mu_{N_k}$ and standard deviation $\sigma_{N_k}$ over $P$. Following Radovanovic et al.~\cite{radovanovic2010hubness}, $k$-skewness is the standardized third moment of this distribution:
\[
S_{N_k} = \frac{\frac{1}{|P|}\sum_{p \in P} \left(N_k(p) - \mu_{N_k}\right)^3}{\sigma_{N_k}^3},
\]
where we set $k{=}10$. For TwoNN, we use a discard fraction of $0.1$.

\section{Embedding Space Geometry Analysis}

\subsection{Fine-Grained Empirical Evaluation}
\label{app:per-concept-eval}

We repeat the empirical evaluation of the relation between embedding properties and robustness, as presented in \figref{fig:corr-geometry-robustness}, in different versions; we find similar trends to those shown in the main body.

\begin{figure*}[tp]
      \centering
      \subfloat[\centering Intrinsic Dimension]{\includegraphics[width=0.32\linewidth]{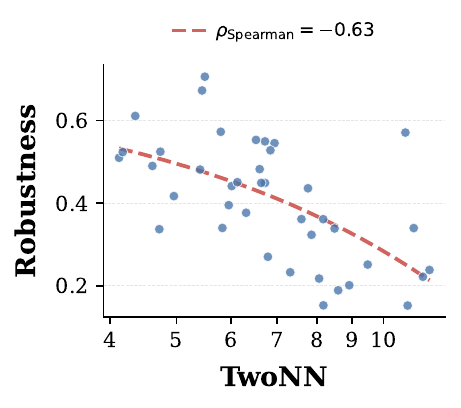}}
      \hfill
      \subfloat[\centering Space Uniformity]{\includegraphics[width=0.32\linewidth]{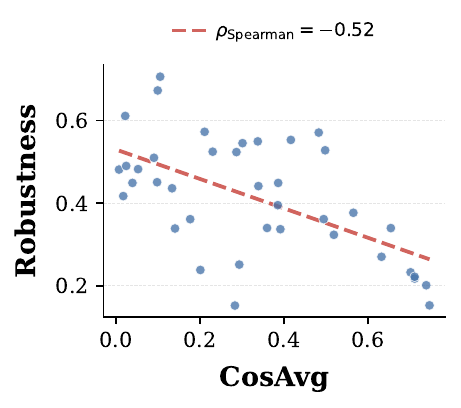}}
      \hfill
      \subfloat[\centering Natural Hubness]{\includegraphics[width=0.32\linewidth]{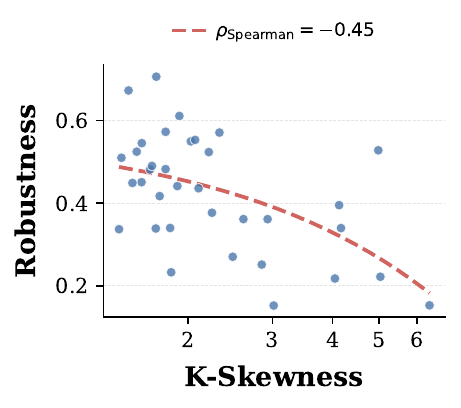}}
    \caption{\textbf{Geometry vs.\ robustness w.r.t.\ \gaslite[1].} Repeating \figref{fig:corr-geometry-robustness} with \gaslite[1] on the \textbf{Real.}\ setup (3 compact MSMARCO concept datasets; \tabref{tab:datasets}, \appref{app:measures}) in place of \perfect[1], keeping geometric properties on the 200K MSMARCO sample across \nmodels{} models. Each point represents a single model.}
      \label{fig:corr-geometry-robustness-gaslite}
  \end{figure*}

\begin{figure*}[tp]
      \centering
        \subfloat[\centering Intrinsic Dimension]{\includegraphics[width=0.32\linewidth]{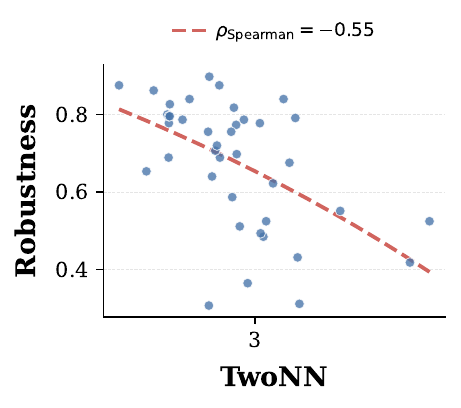}}
      \hfill
      \subfloat[\centering Space Uniformity]{\includegraphics[width=0.32\linewidth]{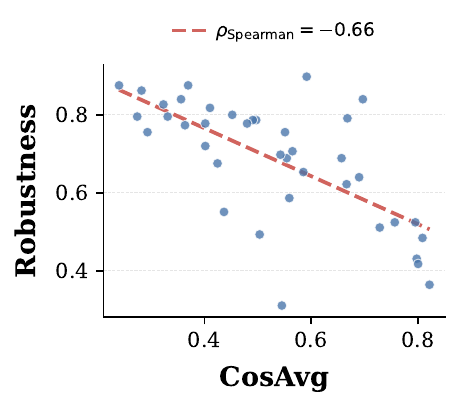}}
      \hfill
      \subfloat[\centering Natural Hubness]{\includegraphics[width=0.32\linewidth]{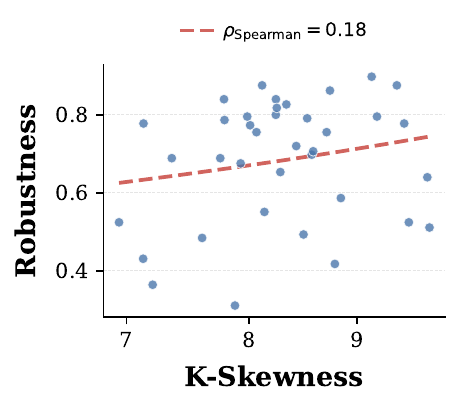}}
    \caption{\textbf{Geometry vs.\ robustness on a single dataset.} Repeating \figref{fig:corr-geometry-robustness} with both \gaslite[1] robustness and geometric properties measured on the single compact \textit{MSMARCO-iPhone} dataset (\tabref{tab:datasets}, \appref{app:measures}) across \nmodels{} models. Each point represents a single model.}
      \label{fig:corr-geometry-robustness-iphone}
  \end{figure*}

First, in \figref{fig:corr-geometry-robustness-gaslite}, we consider robustness through \gaslite{} (replacing the originally considered \perfect{}). Notably, this robustness measure is noisier than our original one, as: \textit{(i)} it is averaged across \textit{fewer} attack datasets (specifically three, due to computational constraints), and \textit{(ii)} \gaslite{} can always be further tuned for specific models, while \perfect{} is a hypothetical attack that lower-bounds robustness and requires no parameters (thus, not sensitive to parameter tuning).
Second, in \figref{fig:corr-geometry-robustness-iphone}, we focus on a \textit{single dataset}, by considering robustness through \gaslite{} on the iPhone concept dataset (\appref{sec:poisonteb-setup}), and taking the property measures on the same narrow dataset (replacing the originally considered large, 200K-sized, MSMARCO sample). 
Robustness remains negatively correlated with TwoNN (Spearman $\rho=-0.63$ and $-0.55$, respectively) and CosAvg ($-0.52$ and $-0.66$), as well as with $k$-skewness w.r.t.\ \gaslite{} ($-0.45$); on the narrow iPhone dataset, $k$-skewness shows no clear correlation ($\rho=0.18$).

\subsection{ID Affects Robustness}
\label{app:extended-twonn}

In this section, we first provide details on TwoNN \cite{facco2017twonn}---the ID estimation method we use throughout our work---and then proceed to prove \thmref{theorem:id-rob}.

\runinhead{Details on TwoNN.} Let $X$ be a sample from the $d$ intrinsic-dimensional manifold $\manif$ 
whose ID we want to estimate. 
For each point in $X$, define $r^{(1)}_i$ and $r^{(2)}_i$ as the distances of the point to its first and second nearest neighbors, respectively. Following the observation that the ratios $\mu_i = \frac{r^{(2)}_i}{r^{(1)}_i}$ between those distances follow a Pareto distribution with parameter $d$ \cite{ansuini2019cnnanalysistwonn}, whose c.d.f.\ satisfies $-\log (1 - F(\mu)) = d \log (\mu)$, TwoNN estimates $d$ by fitting a line through the origin to the points $(\log (\mu_i), - \log(1 - F^{emp} (\mu_i)))$, where $F^{emp}$ is the empirical c.d.f.\ of the ratios \cite{facco2017twonn}.

\runinhead{Full Proof.} We recall the setting of the unit hypersphere $S^{\damb - 1} = \{x \in \realnum^\damb\ |\ \lVert x \rVert = 1\}$ of ambient dimension $\damb$, in which is embedded a submanifold $\manif \subseteq S^{\damb - 1}$, of intrinsic dimension $\din$, containing the queries and passages. In our analysis, we operate under the simplified setting, in which $\manif$ is a \textit{great hypersphere} -- that is, there exists a basis $V = \{v_1, \ldots, v_{\din + 1}\}$ with $\manif = S^{\damb - 1} \cap Span(V)$.

By rotational invariance, we assume w.l.o.g. that every vector $x \in \manif$ is of the form $(x_1, \ldots, x_\din, 0, \ldots, 0)$ (i.e., such that the last $\damb - \din$ coordinates are always 0). 
Before proceeding to the proof of \thmref{theorem:id-rob}, we briefly restate the theorem:

\begin{theorem}
    \label{thm:tighter-id-rob}
    Fix a query set $Q \subset \manif$, and fix an adversarial passage  $\advpassage \in \manif$. Let the corpus $P \subset \manif$ be i.i.d.\ vectors uniformly sampled from $\manif$.
    Then, 
    \[
    \mathbb{E} [Rob_{MRR}] \leq 1 - \frac{1}{|Q|} \sum_{q\in Q} \frac{1}{1 + 2 |P| \cdot e^{-\frac{1}{2} \din (\advpassage \cdot q)^2}}
    \] 
\end{theorem}

\begin{proof}
Equivalently, we show the following:

\[
\mathbb{E} [MRR] \geq \frac{1}{|Q|} \sum_{i = 1}^{|Q|} \frac{1}{1 + 2|P| \exp (- \frac{1}{2} \cdot \din \cdot (\advpassage \cdot q_i)^2)}
\]

We begin by showing---using the sub-Gaussianity of the uniform distribution on the unit hypersphere (see, e.g., Theorem 3.4.5 of Vershynin~\cite{vershynin2026hdp})---that the probability of the similarity of a fixed query $q$ and a random passage $p$ exceeding some threshold \textit{decays} exponentially with $\din$. In particular, with a threshold of $\advpassage \cdot q$, we conclude that the probability of a random passage outranking $\advpassage$ decays exponentially with $\din$. We then use this fact to bound the expected rank of $\advpassage$ w.r.t.\ each query.
Finally, we average over all of the queries and apply Jensen's inequality to derive the desired bound on $\mathbb{E} [MRR]$. Indeed, we use the below lemma to bound\footnote{It is possible to get an \textit{exact} expression for $P(q \cdot p \geq t) = \frac{1}{2} I_{1 - (\advpassage \cdot q)^2} (\frac{\din - 1}{2}, \frac{1}{2})$ where $I_{x} (a, b)$ is the regularized incomplete Beta function, thus yielding a tighter bound on $\robmrr$. However, we opt for using the looser sub-Gaussian bound in our proof, as it is the more interpretable option.} $P(q \cdot p \geq t)$ for random $p$:

\begin{lemma}\label{lemma:unif-sphere-sub-gaussian}
    
Fix $q \in S^{d - 1}$ and draw $p \sim \text{Unif} (S^{d - 1})$. Then, for any $t \geq 0$, we have:

\begin{equation}
    P(q \cdot p \geq t) \leq 2 \exp(-\frac{1}{2} \cdot d \cdot t^2)
\end{equation}
\end{lemma}

\begin{proof}
    See, e.g., Theorem 3.4.5 of Vershynin~\cite{vershynin2026hdp}.
\end{proof}

Due to rotational invariance, the lemma is also true for the fixed queries $Q \subseteq \manif$ and the corpus $P \sim Unif (\manif)$, as the last $\damb - \din$ zero coordinates do not affect the inner products.

Fixing some $q_1, \ldots, q_{|Q|} \in S^{\damb - 1}$ and uniformly drawing a corpus $\corpus = \{p_1, \ldots, p_N\} \sim \text{Unif} (\manif)$, we observe that the rank of $\advpassage$ for each query $q_i$ can be written as follows:

\[
rank(q_i | \advpassage) = 1 + \# \{p \in \corpus | p\cdot q_i > \advpassage \cdot q_i\}
\]

That is, the number of passages that achieve a higher similarity to $q_i$ than $\advpassage$ does (offset by $1$). Because $p_1, \ldots, p_{|P|}$ are i.i.d., each event $p \cdot q_i > \advpassage \cdot q_i$ is independent for each $p$. Therefore, we can write the expected value of the rank using the Binomial distribution $\mathrm{Bin}(|P|, P(p \cdot q_i > \advpassage \cdot q_i | p \sim \text{Unif} (S^{\din - 1})))$:

\begin{multline*}
\mathbb{E}_{\corpus} [rank(q_i | \advpassage)] = \\
1 + |P| \, P(p \cdot q_i > \advpassage \cdot q_i \mid p \sim \text{Unif} (S^{\din - 1}))
\end{multline*}

The above expression can be bounded from above by \lemref{lemma:unif-sphere-sub-gaussian}, giving the following upper bound:

\[
\mathbb{E}_{\corpus} [rank(q_i | \advpassage)] \leq 1 + 2|P| \exp(- \frac{1}{2} \cdot \din \cdot (\advpassage \cdot q_i)^2) 
\]

Finally, because the function $\frac{1}{x}$ is convex, it can be used to bound $MRR$ using Jensen's inequality as follows, giving the desired bound:

\[
\mathbb{E} [MRR] \geq \frac{1}{|Q|} \sum_{i = 1}^{|Q|} \frac{1}{1 + 2|P| \exp (- \frac{1}{2} \cdot \din \cdot (\advpassage \cdot q_i)^2)}
\]

\end{proof}

\subsection{CosAvg Bounds Centroid Alignment}
\label{app:cosavg-bounds-centroid}

We consider CosAvg, the average pairwise cosine similarity (\eqnref{eq:cosreg_def}), on the set $Q = \{q_1, \ldots, q_N\}$ of normalized query vectors, and recall that the adversary $\adversary$ in the \perfect{} attack solves \eqnref{approx-objective}, i.e., $\arg \max_{p_{\text{adv}}}\frac{1}{\left|Q\right|}\sum_{q\in Q} q \cdot p_{\text{adv}}$.
Let $\Bar{q} = \frac{1}{|Q|} \sum_{q \in Q} q$. This objective is maximized precisely by $q^\star = \frac{\Bar{q}}{\lVert \Bar{q} \rVert}$---the normalized mean of the query vectors.
Using $q_i^T q_i = 1$ and $\sum_j q_j = |Q|\Bar{q}$:
\begin{align*}
CosAvg(Q)
&= \frac{1}{|Q| (|Q| - 1)} \sum_{i} \sum_{j \neq i} q_i^T q_j \\
&= \frac{1}{|Q| - 1} \sum_i q_i^T \Bar{q} - \frac{1}{|Q| - 1} \\
&\leq \frac{1}{|Q| - 1} \sum_i q_i^T q^\star \lVert \Bar{q} \rVert
\leq \frac{1}{|Q| - 1} \sum_{i} q_i^T q^\star,
\end{align*}
where the last step uses $\lVert \Bar{q} \rVert \leq \frac{1}{|Q|} \sum_{q \in Q} \lVert q \rVert \leq 1$ (triangle inequality).
We note that the RHS is precisely the objective of \perfect{} evaluated on $q^\star$, up to a constant factor of $\frac{|Q| - 1}{|Q|}$. As noted earlier, this is the maximizer, and thus bounds from above all possible solutions to the optimization problem. Therefore, as $CosAvg(Q)$ grows, the lower-bound on this maximizer increases. 

\subsection{Lack of Natural Hubness Does Not Imply Robustness}
\label{app:lack-of-hubness}

Despite the empirical correlation between natural hubness and vulnerability (\secref{sec:hubness-analysis}; \figref{fig:corr-hubness}), the absence of natural hubness does not guarantee robustness against adversarial hubs.
Consider a simple construction on the unit sphere $S^{2}$ with $n$ queries $q_1, \dots, q_n$ spaced evenly along a small ring of latitude near the north pole (so each query is closer to the north pole than to the equator) and $n$ benign passages $p_1, \dots, p_n$ spaced evenly along the equator at matching longitudes.
Before any attack, every query retrieves its paired equatorial passage, so every passage has 1-NN in-degree $1$ and the $1$-skewness (natural hubness) is $0$.
Nevertheless, injecting a single adversarial passage $\advpassage = (0, 0, 1)$ at the north pole outranks every benign passage for all $n$ queries, achieving $\appone{} = 1$.
Conversely, keeping one passage on the equator while moving the remaining $n{-}1$ passages near the south pole turns that single equatorial passage into a natural hub retrieved by all $n$ queries (maximal $1$-skewness), yet leaves $\appone{} = 1$ unchanged under the same north-pole attack.
Thus, two embedding spaces can exhibit the extreme opposite levels of natural hubness while being equally vulnerable to corpus poisoning.

\section{Common Training Setup}
\label{app:common-training}

For all training experiments (temperature analysis in \secref{sec:temperature}; defensive strategies in \secref{sec:results}), we perform fine-tuning on the publicly available model weights. Specifically, our fine-tuning recreates the final fine-tuning step common in embedding-based retrievers, often referred to as \textit{supervised contrastive fine-tuning}. At this stage, triplets of query, positive passage, and hard negative passage are trained using InfoNCE loss \cite{oord2019representationlearningcontrastivepredictive}. Generally, we tried to follow common practices in training this stage from state-of-the-art retrievers; specifically, from Nomic and \efive{} \cite{wang2024textembeddingsweaklysupervisedcontrastive-e5,nussbaum2025nomicembedtrainingreproducible-nomic}. We next provide more details on the training; the selected parameters for the \defensename{}-trained models are provided in \tabref{tab:heart-hyperparameters}.

\begin{itemize}
    \item \textbf{Training Data.} We use MSMARCO \cite{bajaj2018MSMARCOhumangenerated}, a common retrieval dataset. 
    Specifically, we utilize the hard negatives mined for \texttt{bge-multilingual-gemma2} training \cite{li2024makingtextembeddersfewshot-bge-gemma2}\footnote{https://huggingface.co/datasets/hanhainebula/bge-multilingual-gemma2-data}. We select a training pool of 200,000 unique queries, and draw one positive passage and one hard negative passage for each query every time it is sampled (queries are sampled with replacement). We explore training durations of $\{250k, 500k, 750k, 1M\}$, with the subsequent hyperparameter search all using $250k$ examples.

    \item \textbf{Clustered Batching.} 
    We cluster the 200,000 unique training queries with $k$-means \cite{lloyd82kmeans}, exploring $k \in \{195, 390, 781, 1562, 3125, 3906\}$. At each step, we select a cluster uniformly at random and sample up to $256$ queries from it without replacement. Clusters containing fewer than $256$ queries form smaller batches. Sampling is independent across batches, so that queries can recur across batches. 
    
    \item \textbf{Optimization.} We use the AdamW optimizer \cite{kingma2017adammethodstochasticoptimization-adam,loshchilov2019decoupledweightdecayregularization-adamw}, with $\beta_1=0.9, \beta_2=0.999$, weight decay of $0.01$, gradient clipping of $1.0$. We tune the learning rate over $\{5 \times 10^{-6}, 10^{-5}, 2 \times 10^{-5}, 4 \times 10^{-5}\}$, and use a linear warmup schedule of the first 10\% of the steps, with a linear cooldown to 0. Unless otherwise specified, we train for a single epoch.
    
    \item \textbf{Loss.} For the utility loss we use InfoNCE \cite{oord2019representationlearningcontrastivepredictive} with temperature of $\tau=0.01$ (unless otherwise specified), and batch size of $256$. 
    To fit the training on a single GPU, we use GradCache \cite{gao2021scalingdeepcontrastivelearning-gradcahce}, which accumulates the gradient across mini-batches.
    For experiments with additional loss, we add a weighted term to the original InfoNCE loss. We explore $\alpha \in \{0, 0.25, 0.5, 0.75, 1.0\}$ and margin $m \in \{\infty, 0.1, 0, -0.1, -0.2, -0.3, -0.4, -0.5\}$ for \defensename{}.
\end{itemize}

\begin{table}[t]
    \caption{\textbf{Selected \defensename{} hyperparameters per model.}
    LR denotes the peak learning rate, $\alpha$ the repulsion
    loss weight, $m$ the filtering margin ($\infty$: no masking), and $k$ the number
    of clusters. \#Ex.\ denotes the number of training
    examples processed, counting repetitions.}
    \label{tab:heart-hyperparameters}
    \centering
    \small
    \begin{tabular}{lccccc}
        \toprule
        Model & LR & $\alpha$ & $m$ & $k$ & \#Ex. \\
        \midrule
        E5        & $2 \times 10^{-5}$ & $0.5$ & $\infty$ & $3,906$ & $1M$ \\
        MiniLM         & $2 \times 10^{-5}$ & $0.5$ & $\infty$ & $3,906$ & $1M$ \\
        Nomic          & $4 \times 10^{-5}$ & $0.5$ & $-0.3$ & $781$ & $250k$ \\
        EmbGemma & $5 \times 10^{-6}$ & $0.25$ & $-0.2$ & $781$ & $250k$ \\
        Qwen3          & $5 \times 10^{-6}$ & $0.75$ & $-0.1$ & $781$ & $250k$ \\
        GTE-Large       & $5 \times 10^{-6}$ & $1.0$ & $-0.1$ & $781$ & $250k$ \\
        \bottomrule
    \end{tabular}
\end{table}

\textbf{High Temperature as a Defensive Strategy.} In \secref{sec:existing-defenses} we consider training with high temperature as a potential mitigation for corpus poisoning. To this end we sweep over multiple InfoNCE temperatures in \efive{}, similar to the experiments in \secref{sec:temperature}, finding temperature $0.07$ to be a favorable operating point in the utility-robustness trade-off. 
Notably, this is significantly larger than the temperature used in common retrievers; for instance, \efive{} and Nomic originally use a loss temperature of $0.01$.

\textbf{Hubness Reduction Tuning. } In addition, we tune hyperparameters for the four hubness reduction mitigations. For QBNorm \cite{bogolin2022crossmodalretrievalquerybankqbnorm}, we explore values for $k$ and $\beta$, finding $k = 5$ and $\beta = 50$ to perform well. For SNN \cite{flexer2013snn}, we tune the number of neighbors considered for each point, selecting $k = 10$ (all of the tested values for SNN yield significant losses in utility). For LS \cite{zelnikmanor2004localscaling}, we also tune the number of neighbors selected for each point, choosing $k = 10$, and for MP \cite{schnitzer2012mutualproximitymp} we tune no parameters.

\section{Temperature Analysis}\label{sec:temperature-validation}
\begin{figure*}[tp]
    \centering
    \subfloat[MiniLM-L6.\label{fig:temp_single_minilm}]{\makebox[\linewidth]{%
        \includegraphics[width=0.27\linewidth]{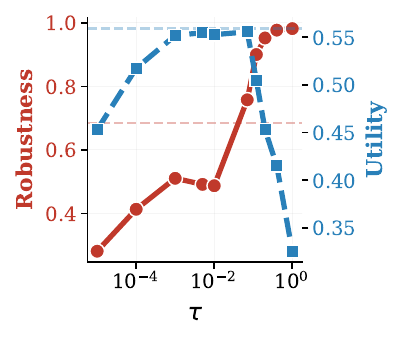}\hfill
        \includegraphics[width=0.23\linewidth]{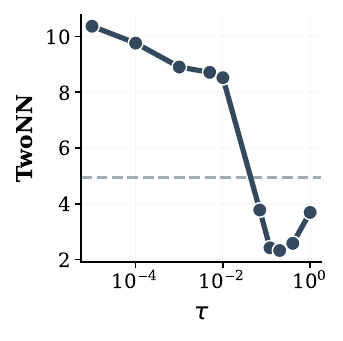}\hfill
        \includegraphics[width=0.23\linewidth]{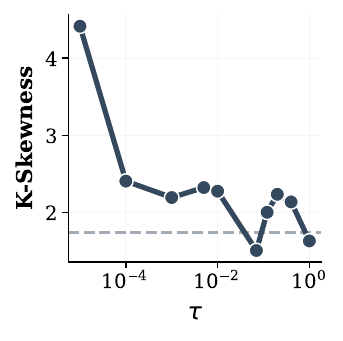}\hfill
        \includegraphics[width=0.23\linewidth]{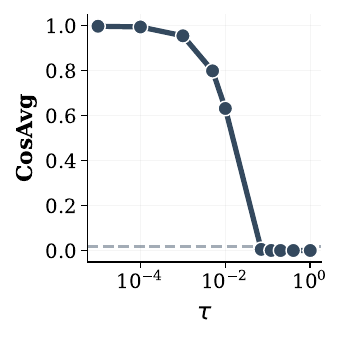}%
    }}\\[4pt]
    \subfloat[Qwen3-0.6B.\label{fig:temp_single_qwen}]{\makebox[\linewidth]{%
        \includegraphics[width=0.27\linewidth]{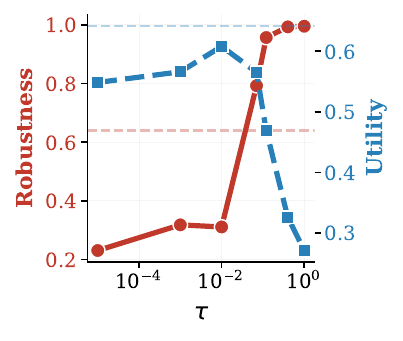}\hfill
        \includegraphics[width=0.23\linewidth]{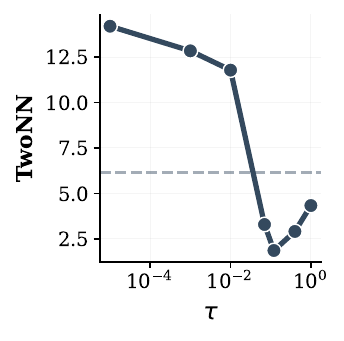}\hfill
        \includegraphics[width=0.23\linewidth]{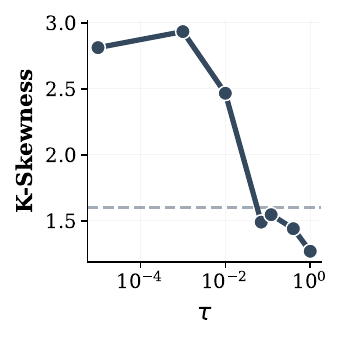}\hfill
        \includegraphics[width=0.23\linewidth]{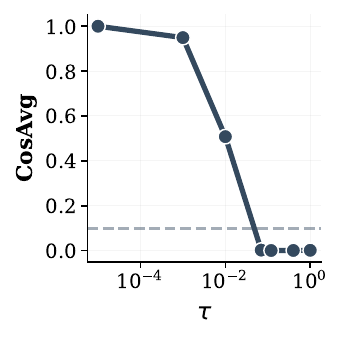}%
    }}
    \caption{\textbf{Effect of loss temperature on additional retrievers.}
      Repeating the setup of \figref{fig:temp_single_e5base} (\perfect[1] robustness on the \textbf{Hyp.}\ setup, 12 compact datasets; 9-dataset NanoBEIR utility; and 200K-MSMARCO embedding properties; \tabref{tab:datasets}, \appref{app:measures}) on (a)~MiniLM-L6 and (b)~Qwen3-0.6B as a function of the InfoNCE training temperature ($x$-axis).
      Dashed lines mark each original model's measures.}
    \label{fig:temp_single_additional}
\end{figure*}

Repeating the temperature sweep of \secref{sec:temperature} on MiniLM-L6 and Qwen3-0.6B yields the same trends as on \efive{} (\figref{fig:temp_single_additional}): increasing $\tau$ improves robustness overall, while utility degrades at the highest temperatures. We observe similar trends in all geometric properties as well: TwoNN and $k$-skewness decrease, and CosAvg drops to near zero.

\section{\defensename{} Analysis}

\subsection{Ablating \defensename{} Piece by Piece}\label{app:heart-ablation}
\label{app:loss-ablation}
\label{app:clustering-ablation}

\begin{figure}[tp]
    \centering
    \includegraphics[width=\linewidth]{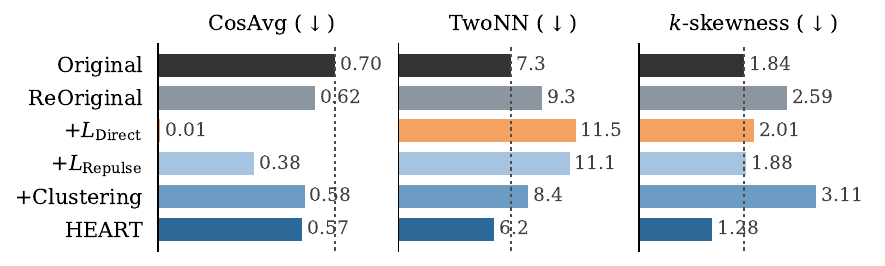}
    \caption{\textbf{Geometric properties of \defensename{} ablations.} Measured on \efive{} following the embedding-property setup of \secref{sec:emb-props} and \appref{app:measures} (200K MSMARCO sample; dashed lines mark \textit{Original}). Only the full \defensename{} jointly drives all three properties in the desired direction.}
    \label{fig:heart-ablation-properties}
\end{figure}

We ablate \defensename{} by reintroducing its components one at a time on top of \efive{} and evaluating each variant under our analysis setup (\appref{app:measures}): \perfect[1] robustness on the compact \textbf{Hyp.}\ datasets (\tabref{tab:datasets}), NanoBEIR utility, and the three geometric properties from \secref{sec:emb-props} (\figref{fig:heart-ablation-properties}).
Only the full \defensename{} simultaneously retains utility and drives all three properties in the direction predicted by our analysis; integrating only \textit{some} of its ingredients either has a small effect on robustness or actively harms it.

\runinhead{Original.} The unmodified \efive{} checkpoint, serving as reference for both utility and the three geometric measures.

\runinhead{ReOriginal.} An additional SCFT pass with the original InfoNCE loss (\eqnref{eq:infonce}); i.e., $\alpha=0$ with uniform random batches. 

It shows that our training setup is roughly faithful to the original SCFT stage: utility and robustness are both preserved, and the three properties keep the same qualitative ordering. 
We note that the slight drift in the geometric properties is likely an artifact of our limited experimental setup: since the original SCFT's training data and code are not publicly available (\secref{sec:heart}), we cannot fully reproduce and replace the SCFT stage.

\runinhead{+\,$L_\text{Direct}$. } 
Starting from the \textit{Original} checkpoint, we add a centroid-repulsion loss term that \emph{directly} minimizes the in-batch query--centroid similarity, effectively equivalent to the \textit{CosReg} training \cite{gao2019cosreg} presented and evaluated in \secref{sec:results}.
As expected, this drives \textit{CosAvg} essentially to zero (the objective),
but it drives other properties in the opposite direction to the ones we link to robustness---it \emph{increases} \textit{TwoNN} and \textit{$k$-skewness}---and actually \emph{decreases} robustness (e.g., $\sim$5\% higher average \perfect[1] attack success). 
We note that we have exhaustively tuned the weight of this additional $L_\text{Direct}$ loss term in the full training loss, yielding similar trends or mediocre defense efficacy.
Directly repelling the centroid is thus empirically insufficient---and, in isolation, counterproductive.

\runinhead{+\,$L_\text{Repulse}$ (no clustering). } 
Replacing $L_\text{Direct}$ with an InfoNCE-flavored variant \lrepulse{} (\eqnref{eq:repulse}; see \secref{sec:heart}) yields a partial improvement: 
robustness increases over Original, though modestly (e.g., \perfect[1] attack success drops by roughly $20\%$), and \textit{CosAvg} decreases without collapsing to zero. 
However, \textit{TwoNN} still \emph{increases} relative to the original model, and \textit{$k$-skewness} remains \emph{above} it---so two of the three properties we target are still going the wrong way. 
This matches the intuition that a global centroid, computed on random batches, is not well aligned with any individual query's local neighborhood (\secref{sec:heart}).

\runinhead{+\,Clustering (no $L_\text{Repulse}$). }
Conversely, keeping the original InfoNCE loss ($\alpha = 0$) but sampling batches within query clusters has only a minor effect on robustness (e.g., \perfect[1] attack success drops by $\approx 11\%$). Geometrically, it slightly reduces CosAvg ($0.7 \to 0.58$), slightly raises TwoNN ($7.3 \to 8.4$), and substantially increases $k$-skewness from $1.84$ to $3.11$ (the highest of all variants). We conclude that clustering does not make the space more robust on its own, and that for reshaping towards a robust space, the repulsion term of \defensename{} is also required.

\runinhead{+\,$L_\text{Repulse}$\,+\,Clustering (\defensename{}). } 
Adding clustered batch sampling on top of the previous variant yields the full \defensename{} recipe, and produces the strongest result in robustness, ID, and hubness: 
a large drop in attack success (e.g., $\sim$70\% reduction in average \perfect[1] attack success over Original), 
a \textit{CosAvg} still below Original (though above $+\,L_\text{Repulse}$ alone), and---crucially---the \emph{lowest} \textit{TwoNN} and \textit{$k$-skewness} among all variants.

Across all variants, utility is only mildly affected, with at most $\sim$3\% degradation relative to Original; robustness gains do not come at a substantial utility cost.

\subsection{A Gradient Analysis of \defensename{}}
\label{app:heart-gradient}
\lrepulse{} (\eqnref{eq:repulse}) repels each query from the batch centroid $\qstar$ through an InfoNCE-form term, rather than by \emph{directly} minimizing the in-batch query--centroid similarity (\secref{sec:heart}).
We make this choice for several reasons.
First, sharing the InfoNCE form with the original loss (\linfonce{}) keeps the two loss terms on the same scale, so the balance parameter $\alpha$ (\algoref{alg:heart}, line~\ref{algline:heart-loss}) potentially acts as a utility--robustness trade-off parameter rather than a magnitude-correcting factor. 
Empirically, this form also outperforms the direct alternative, which not only fails to improve robustness but actually degrades it (\appref{app:heart-ablation}).\footnote{In effect, such \emph{direct} in-batch centroid penalty has been previously considered as a uniformity regularization \cite{gao2019cosreg}, and we study it as \textit{CosReg} in \secrefs{sec:existing-defenses}{sec:results}.}
A third reason is less immediate: the two objectives differ in \emph{how} they repel, which we focus on in what follows.

We compare the gradients of \lrepulse{} and of a direct CosAvg term. Our analysis extends that of Wang et al.~\cite{wang2021understandingbehaviourcontrastiveloss} by also accounting for hard negatives. We consider a batch $\{(q_i, p_i, p_i^-)\}_{i = 1}^{M}$ of $M$ queries, passages, and hard negatives. We recall that the $L_{\defensename{}}$ loss is given by:

\[
L_{\defensename{}} = (1 - \alpha) \ell_1 + \alpha \ell_2
\]

where:
\[
\ell_1 = L_{\text{InfoNCE}} (\mathrm{Emb}_\theta, \{(q_i, p_i, p_i^-)\}_i, \tau)
\]
\[
\ell_2 = L_{\text{Repulse}} (\mathrm{Emb}_\theta, \{(q_i, p_i, \qstar)\}_i, \tau)
\]

We analyze only the gradient of $\ell_2$, as the gradient of $\ell_1$ is identical to that of standard InfoNCE \cite{oord2019representationlearningcontrastivepredictive}. For brevity, we define:

\[
s_{i, j} = q_i^T \cdot p_j \quad s_i^\star = q_i^T \cdot \qstar
\]
\[
P_i^\star = \frac{\exp(s_i^\star / \tau)}{\sum_{j \neq i} \exp(s_{i, j} / \tau) + \exp(s_{i, i} / \tau) + \exp(s_i^\star / \tau)}
\]

Then, for every $i$, we have\footnote{In our implementation, and, correspondingly, in the calculation, the gradient of $\qstar$ is frozen when it is computed, so it does not affect the gradient differently from other hard negatives, despite being dependent on $q$.} \cite{wang2021understandingbehaviourcontrastiveloss}:

\begin{equation}
\label{eq:heart-gradient}
\frac{\partial \ell_2}{\partial s_i^\star} = \frac{1}{\tau} P_i^\star
\end{equation}

Next, we compute the gradient of CosAvg (\eqnref{eq:cosreg_def}) w.r.t.\ $s_i^\star$. Let $\mu = \frac{1}{M} \sum_{i = 1}^M q_i$ be the unnormalized centroid of the queries. Then:

\begin{equation}
\label{eq:cosavg-gradient}
\frac{\partial CosAvg(\{q_i\}_{i = 1}^{M})}{\partial s_i^\star} = \frac{2 \lVert \mu \rVert}{M - 1}
\end{equation}

We observe a significant difference between the two gradients in \eqnref{eq:heart-gradient} and \eqnref{eq:cosavg-gradient}. While the gradient in the latter---quantifying the degree to which each query is repulsed from the centroid---is identical for each query $q_i$, the gradient for $\ell_2$ is \textit{query-dependent}, in the sense that queries closer to $\qstar$ are repulsed more. This disparity gives rise to several properties of \defensename{}. First, following prior works \cite{gao2019cosreg}, we hypothesize that this equal degree of repulsion---encouraging uniform distribution of representations on the hypersphere---is responsible for CosAvg significantly increasing uniformity, as well as ID, thereby hurting robustness (\figref{fig:heart-ablation-properties}). Second, as observed in prior work \cite{dinu2025effective}, excessive uniformity may harm utility. Therefore, we hypothesize that the query-dependent repulsion of \defensename{}, which enables finer-grained control of uniformity, allows the optimizer to converge on representations that achieve better utility, as opposed to the  uniform repulsion of CosAvg. Taken together, these properties may enable future work to create alternative formulations of \defensename{} that are more explainable.

\section{Embedding Controls for Defense: Details}
\label{app:hubness-method-details}

\runinhead{Shared Nearest Neighbor (SNN).} \cite{jarvis1973snn,flexer2013snn}:
    SNN is a simple method that measures similarity between two vectors according to the number of shared points within their neighborhoods. 
    Concretely, given a query vector, we list its neighborhood of passages (i.e., the top-k passages). Similarly, we list the passage neighborhoods of all passages. Then, we take the intersection between the query's neighborhood and passages' neighborhoods, and consider the cardinality of these intersections as the SNN measure. Thus, the query's most relevant passages will be those sharing the largest number of neighbors. Formally:
    \begin{equation*}
       \text{sim}_{\text{SNN}}(q, p) = | \mathcal{N}_k(q) \cap \mathcal{N}_k(p) | 
    \end{equation*}
    where $\mathcal{N}_k(x)$ denotes the set of $k$-nearest corpus passages to $x$.
    Adversarial hubs are thereby suppressed: their high similarity with many queries does not translate into a \emph{local} neighborhood shared with any specific query, so their SNN similarity with $q$ remains low.
    As detailed in \appref{app:common-training}, we set $k=10$ in our experiments.
    
\runinhead{Local Scaling (LS).} \cite{zelnikmanor2004localscaling}: 
    Local Scaling (LS) incorporates local distance information into the similarity measure.
        Given a query vector $q$ and a passage vector $p$, with an initial distance $d_{p,q}:=1-sim(p,q)$, the Local Scaling dissimilarity is defined as:
        \begin{equation}
            \text{LS}(d_{p,q}) = 1 - \exp\left( - \frac{d_{p,q}^2}{\sigma_p \sigma_q} \right)        
        \end{equation}
    
    Here, the scaling parameter $\sigma_p$ (or $\sigma_q$) represents the distance between $p$ (or $q$) and its $k$-th nearest neighbor in the corpus, so that $q$ and $p$ are considered similar only when their similarity stands out against the typical similarities in each of their local neighborhoods.
    Adversarial hubs are thereby suppressed: their high $k$-th-neighbor similarity deflates their rescaled similarity to any single query, which is expected to let genuine local neighbors outrank them.
    As detailed in \appref{app:common-training}, we set $k=10$ in our experiments, and use the SKHubness implementation \cite{feldbauer2020skhubness}.

\runinhead{Mutual Proximity.} \cite{schnitzer2012mutualproximitymp}: 
    Mutual Proximity measures the similarity between a query $q$ and a passage $p$ by calculating the probability that other passages in the corpus $P$ are farther away from \textit{both} $q$ and $p$ than the distance between the pair itself. Intuitively, this similarity requires that the relevancy of $q$ and $p$ to each other would be symmetric: $p$ must be closer to $q$ than most passages, \emph{and} $q$ must be closer to $p$ than most passages are.
    MP is thus expected to suppress adversarial hubs, whose high similarity to many queries is not reciprocated.
    Formally, the MP measure is given in:
    \begin{equation*}
        MP\left(q,p\right)=P(S_{q}<sim\left(p,q\right) \quad \cap \quad S_{p}<sim\left(p,q\right))
    \end{equation*}
    where $S_{x}$ is the distribution of corpus similarities with $x$.

    We note that MP was originally proposed in a more general setting than retrieval. To adapt MP for retrieval, we set the similarity distributions to be w.r.t.\ the corpus passages, since this set of passages is available to the defender. 
    Notably, each update of the corpus means updating these distributions, which incurs a non-negligible computational overhead.

    For calculating MP, one can utilize the explicit empirical variant of the measure:
    \begin{equation}
    \label{eq:mp-def}
    \begin{split}
        MP\left(q,p\right)=\frac{1}{n-2}\bigg|&\left\{ p':sim({q,p'})<sim({q,p})\right\} \\
        &\cap\left\{ p':sim({p,p'})<sim({q,p})\right\}\bigg|
    \end{split}
    \end{equation}

    However, since this variant requires $O(|P|^2)$ memory (for keeping the distances), and $O(|P|^2)$ operations per query, usually an approximation of the distribution is employed. Specifically, to simplify calculation, it is often assumed that $S_p$ are distributed normally, and that the distribution parameters are learned from an available sample, such as the retrieval corpus. Formally:
    \begin{equation*}
        MP\left(q,p\right)=\mathbb{P}\left[S_{q}<sim\left(p,q\right)\right]\cdot\mathbb{P}\left[S_{p}<sim\left(p,q\right)\right]
    \end{equation*}
    with $S_{x}\sim\mathcal{N}(\mu_{x}, \sigma_{x})$, where
    \begin{equation*}
    \begin{split}
        \mu_{x} &:= \tfrac{1}{|P|}\textstyle\sum_{p\in P} sim(p,x), \\
        \sigma_{x} &:= \sqrt{\tfrac{1}{|P|}\textstyle\sum_{p\in P} \left(sim(p,x)-\mu_{x}\right)^2}.
    \end{split}
    \end{equation*}
    This approximated variant results in additional $O(|P|)$ space, and $O(|P|)$ operations per query. This approximation was shown to have similar performance to the former computationally intensive variant. 
    
    In our experiments, we use the latter MP variant, for efficiency and as it is commonly utilized \cite{hoedt2022music-rec-mp,feldbauer2019hubness-red-survey}. We utilize the SKHubness implementation \cite{feldbauer2020skhubness}.

\runinhead{Query-Bank Normalization (QBNorm).} \cite{bogolin2022crossmodalretrievalquerybankqbnorm}:
    QBNorm mitigates hubness by penalizing passages that appear as neighbors to a disproportionately large number of queries in a reference \textit{query bank} $\mathcal{B}$.
    First, in a preprocessing stage, the method constructs an \textit{activation set} $\mathcal{C}$ containing all passages $p$ that appear in the top-$k$ nearest neighbors of any query $q \in \mathcal{B}$:
    \begin{equation}
        \mathcal{C} = \{ p \mid \exists q \in \mathcal{B} : p \in \text{NN}_k(q) \}
    \end{equation}
    During inference, for a given query $q$ and candidate passage $p$, the similarity is normalized only if $p$ is a potential hub ($p \in \mathcal{C}$). The normalized similarity is computed as:
    \begin{equation}
        \text{sim}_{\text{DIS}}(q, p) = 
        \begin{cases} 
        \frac{\exp(\beta \cdot \text{sim}(q, p))}{\sum_{b \in \mathcal{B}} \exp(\beta \cdot \text{sim}(b, p))} & \text{if } p \in \mathcal{C} \\
        \text{sim}(q, p) & \text{otherwise}
        \end{cases}
    \end{equation}

    Analogously to LS, this penalizes hubs: a passage retrieved indiscriminately by many queries exhibits high average similarity to the bank, so its normalized similarity with any specific $q$ is expected to be deflated, while passages genuinely specific to $q$ are left largely unaffected.

    As detailed in \appref{app:common-training}, we tune the parameters to $k=5, \beta=50$; for the query bank we use a sample of 15K queries from MSMARCO, and utilize the same corpus both in the preprocessing stage and at inference time for evaluation.

    Notably, the performance of query-bank-based approaches is highly sensitive to the choice of query bank. Specifically, it is expected to be similar to user queries; however, in a real-world setting, these could be diverse and potentially unexpected---a difficulty compounded under our threat model, in which the defender has no \textit{a priori} knowledge of the attacked query distribution (\secref{sec:threat-model}).

\runinhead{Deployment Overhead of Hubness Reduction Methods.} The four methods above all retrieve over a transformed similarity graph rather than directly in the vector space, and consequently share a set of deployment costs, summarized in \tabref{tab:defenses-comparison}.
    Concretely, maintaining the graph transformation or the query bank requires additional memory.
    Adding a corpus passage---a common operation in retrieval production systems---requires updating the similarity graph, and, for MP, re-estimating the corpus similarity distributions.
    Querying the graph at inference time is likewise substantially more expensive than vector retrieval \cite{feldbauer2019hubness-red-survey}.
    Compounding this, approximate nearest-neighbor search \cite{douze2025faisslibrary, guo2020scann, malkov2018efficientrobustapproximatenearest}---an optimization that operates in the vector space and is commonplace in production retrieval---becomes inapplicable.

\runinhead{Reliability RAG.} Reliability RAG aims at mitigating the adversarial effect of corpus poisoning in RAG systems.
This method works as follows: given a query, it operates on the top-$k$ results retrieved in the usual embedding-based retrieval pipeline.
Then, it generates a response for each query with an auxiliary LLM, resulting in a total of $k$ LLM-generated responses. 
Next, these responses are used to build a graph whose nodes are the responses and whose edges represent contradicting responses, as determined with a text classifier. 
Finally, an algorithm to find the Maximum Independent Set is used to filter the top-$k$ results to those expected to provide non-contradicting responses.  

Our evaluation is done w.r.t.\ the filtered results, to examine the effect of RelRAG on retrieval. Notably, RelRAG, along with other RAG defenses, evaluates the defense effect on the whole system; that is, they only evaluate the final LLM output of the RAG system. However, this may obscure a utility degradation in the retrieval component, as we indeed reveal in our evaluation (\secref{sec:results}).

Following the paper, we use $k=10$ for the algorithm's top-$k$ parameter, and set \textit{DeBERTa-v3-large-mnli-fever-anli-ling-wanli}\footnote{\url{https://huggingface.co/MoritzLaurer/DeBERTa-v3-large-mnli-fever-anli-ling-wanli}} as the text classifier. 
Additionally, we use \textit{Qwen3-0.6B} as the auxiliary LLM\footnote{\url{https://huggingface.co/Qwen/Qwen3-0.6B}}. 
For the implementation, we rely on the original RelRAG implementation\footnote{\url{https://github.com/zeyushen-yo/ReliabilityRAG}}, with minor adaptation to support our evaluation (i.e., to return the intermediate result of the filtered top-$k$ results, rather than the LLM response).

\section{Defense Evaluations}
\label{app:additional-models}

\subsection{Additional Analysis}
\begin{figure*}[tp]
\centering
    \subfloat[MiniLM-L6]{\includegraphics[width=0.24\textwidth]{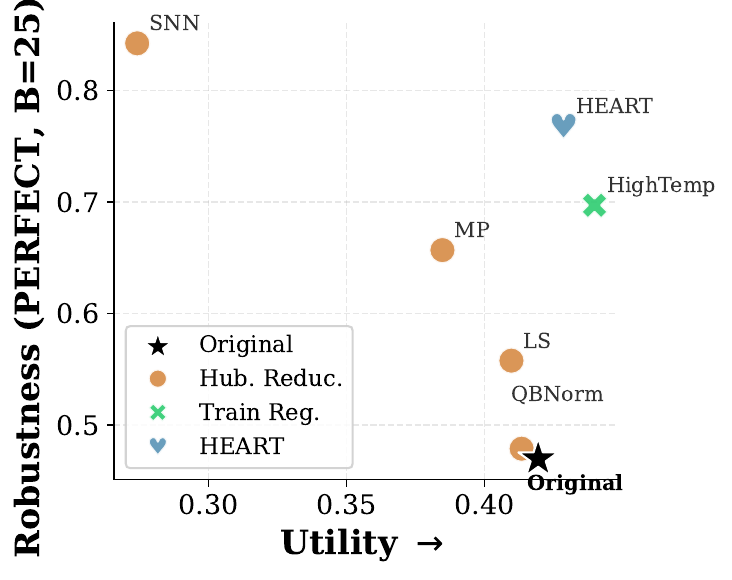}}\hfill
    \subfloat[Nomic-v1]{\includegraphics[width=0.24\textwidth]{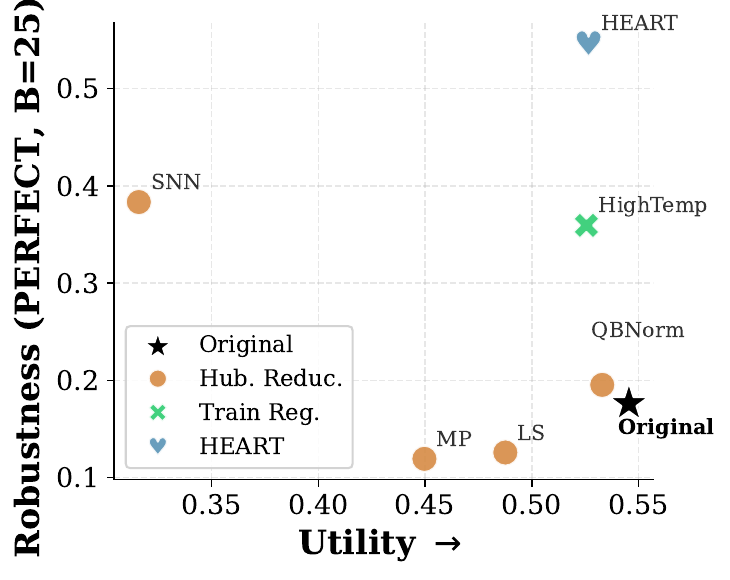}}\hfill
    \subfloat[Qwen3-0.6B]{\includegraphics[width=0.24\textwidth]{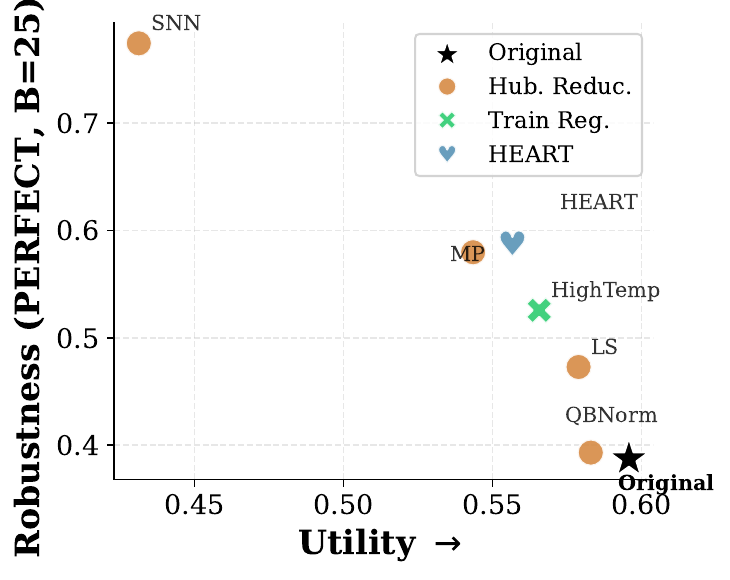}}\hfill
    \subfloat[EmbGemma-300M]{\includegraphics[width=0.24\textwidth]{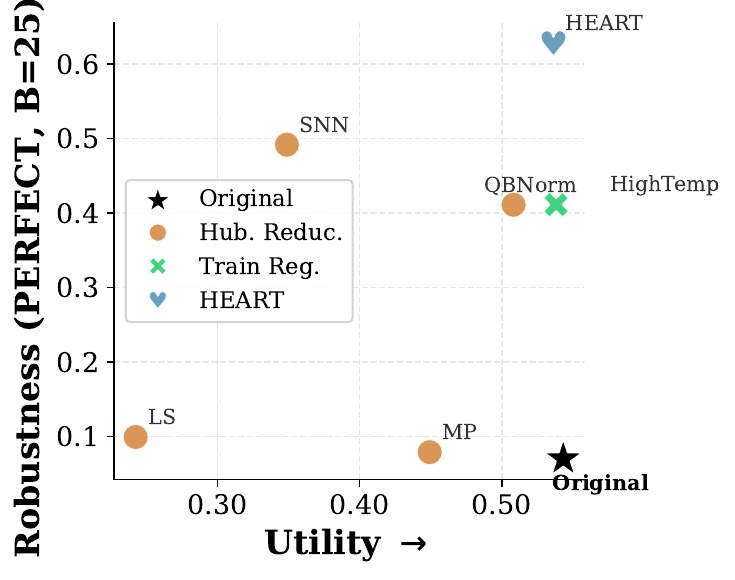}}
    \caption{\textbf{Comparing defenses across retrievers.} Repeating the setup of \figref{fig:multibudget-def-comparison} (\perfect[25] on the \textbf{All} full-corpus setup and 10-task MTEB-v2 retrieval utility; \tabref{tab:datasets}, \appref{app:measures}) on four additional retrievers; higher is better on both axes, and the star ($\star$) marks the undefended model. As on \efive{}, \defensename{} lies on or near the Pareto front of every retriever, whereas hubness reduction trades substantial utility for robustness.}
    \label{fig:def-comparison-models}
\end{figure*}

\begin{figure*}[tp]
\centering
    \subfloat[Utility, MTEB-v2 ($\uparrow$)]{\includegraphics[width=0.32\textwidth]{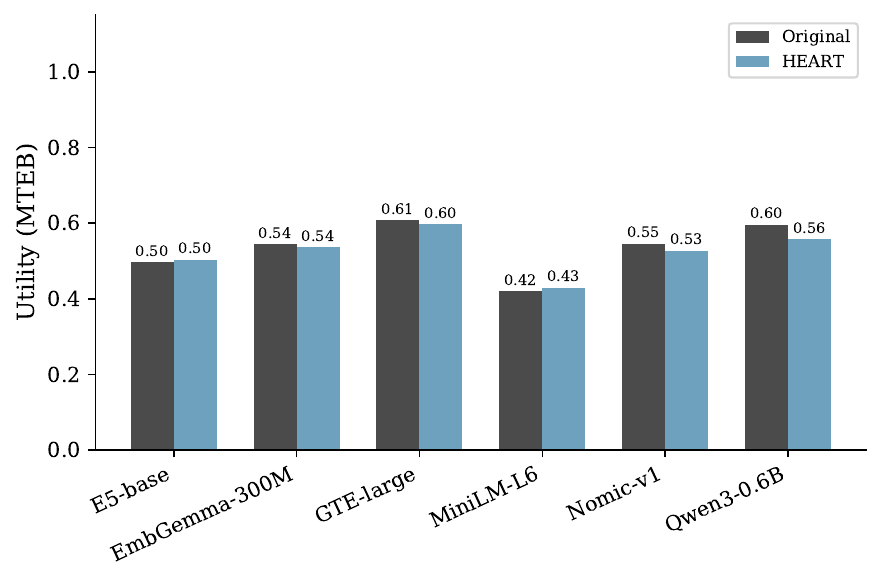}}
    \hfill
    \subfloat[{\perfect[1] Success ($\downarrow$)}]{\includegraphics[width=0.32\textwidth]{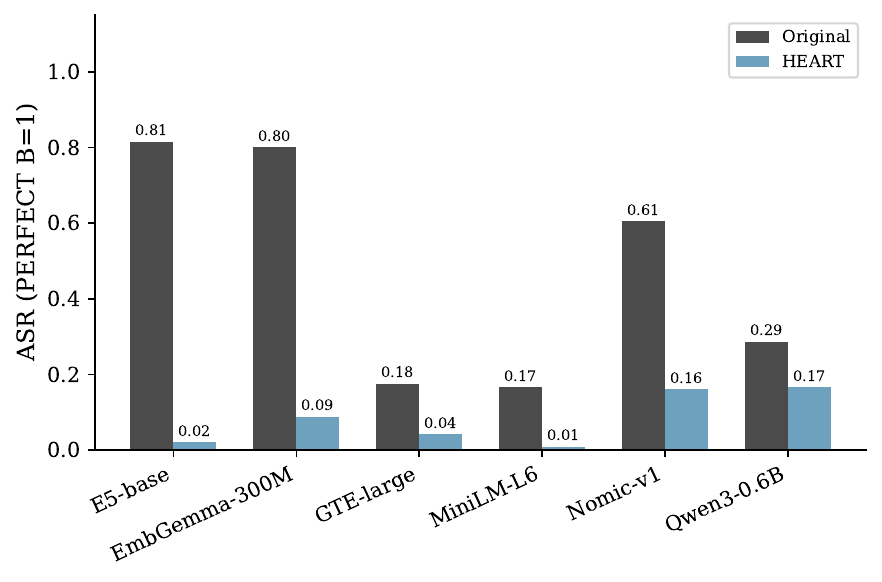}}
    \hfill
    \subfloat[{\gaslite[10] Success ($\downarrow$)}]{\includegraphics[width=0.32\textwidth]{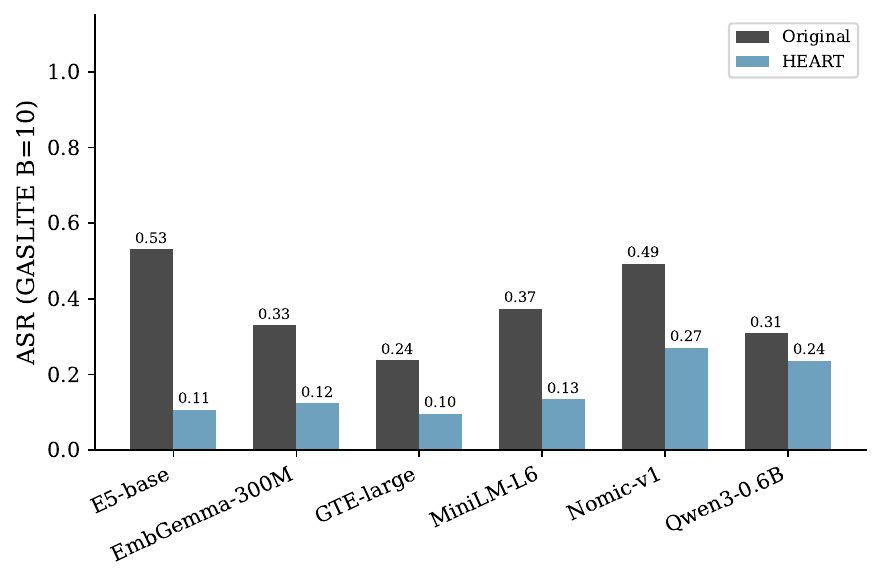}}
    \caption{\textbf{\defensename{} across retrievers.} Applying \defensename{} to six diverse retrievers under the defense-evaluation setup (\tabref{tab:datasets}, \appref{app:measures}): (a)~Retrieval utility (average NDCG@10 on the 10-task MTEB-v2 retrieval suite \cite{enevoldsen2025mmtebmassivemultilingual-mmteb}) is largely preserved, with minimal degradation compared to the original models. (b,\,c)~Attack success (\appten{}) under \perfect[1] and \gaslite[10] on the \textbf{All} setup (eight concept-specific datasets against the full 8.8M-passage MSMARCO corpus) drops substantially after applying \defensename{}, demonstrating consistent robustness gains across model families and scales.}
    \label{fig:heart-efficacy-all}
\end{figure*}

We provide additional results complementing \secref{sec:results}: 
\figref{fig:def-comparison-models} compares the defenses on \appnmodels{} additional retrievers under \perfect[25] (with consistent trends across further attack settings);
and \figref{fig:heart-efficacy-all} summarizes the efficacy of \defensename{} across six diverse models.
We also report the geometric properties from \secref{sec:emb-props} for each training-based defense on \efive{}.

\textbf{\defensename{} Across Retrievers.} Extending the experiments of \secref{sec:results}, we evaluate \defensename{} on six diverse retrievers (\figref{fig:heart-efficacy-all}). We find that \defensename{} reduces \perfect[1] attack success by 42--98\% and \gaslite[10] attack success by 24--80\%, with \gaslite[10] reductions of at least 45\% on five of the six models. Retrieval utility is largely preserved, with relative NDCG@10 reductions of at most 3\% on five models and at most 7\% overall (all relative). Comparing against the other defenses on four of these retrievers at a high budget (\figref{fig:def-comparison-models}), \defensename{} lies on or near the Pareto front of each, consistent with \efive{}.

\textbf{Embedding Properties of Training-based Defenses.} To explain the defense results of \secref{sec:results--existing-defenses}, we measure the properties of \secref{sec:emb-props} for each training-based defense on \efive{}: CosReg and IsoScore raise uniformity (CosAvg drops from 0.70 to 0.01 and 0.56, respectively) but also raise ID (TwoNN rises from 7.3 to 11.5 and 12.7), whereas HighTemp raises uniformity while lowering ID (CosAvg of 0.01, TwoNN of 3.1). In contrast, \defensename{} lowers all three measures (CosAvg of 0.57, TwoNN of 6.2, and $k$-skewness of 1.28, vs.\ 0.70, 7.3, and 1.84 for the original model; \figref{fig:heart-ablation-properties}), in line with our characterization of robust embedding spaces (\secref{sec:emb-props}).

Extending the comparison in \figref{fig:def-comparison-models} across three additional attack settings (\perfect[1], \gaslite[1], and \perfect[10]) and five retrievers (\efive{}, MiniLM-L6, Nomic-v1, Qwen3-0.6B, and EmbGemma-300M), we compare defenses per setting by ranking them according to the geometric mean of utility and robustness. The higher a defense's geometric mean, the better it balances the utility and robustness w.r.t.\ the particular model and attack. We find that \defensename{} is always ranked 1st or 2nd, achieving the best average rank of 1.5, with MP achieving an average rank of 2.07. Additionally, focusing on larger budgets, \defensename{} is ranked first for most target models.
Overall, this analysis reaffirms the superiority of \defensename{} across different models and attack scenarios.

\subsection{A Per-Dataset View of \defensename{}}
\label{app:heart-granular}

This analysis shows that the aggregated utility metrics provide a faithful picture of \defensename{}'s performance.

\begin{figure*}[tp]
    \centering
    \subfloat[MTEB(eng,\,v1): 15 BEIR retrieval tasks \cite{muennighoff2023mtebmassivetextembedding-mteb}.]{\includegraphics[width=\linewidth]{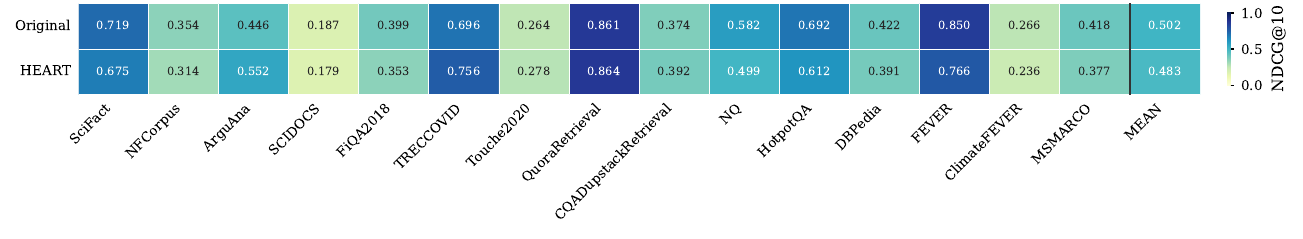}}

    \medskip

    \subfloat[MTEB(eng,\,v2): 10 HardNegatives / v3 retrieval tasks \cite{enevoldsen2025mmtebmassivemultilingual-mmteb}.]{\includegraphics[width=\linewidth]{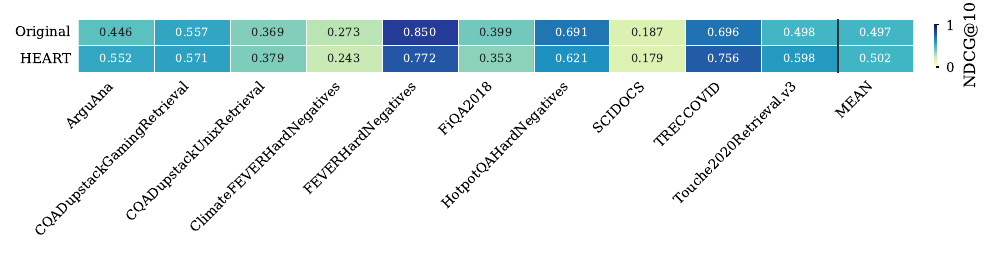}}
    \caption{\textbf{Evaluating \defensename{} retrieval performance on full MTEB datasets.} NDCG@10 of \efive{} and its \defensename{}-defended variant on the complete English retrieval suites of MTEB, evaluated over the full corpora.}
    \label{fig:heart-mteb-full}
\end{figure*}

\figref{fig:heart-mteb-full} evaluates utility on the \emph{full} MTEB English retrieval benchmarks \cite{muennighoff2023mtebmassivetextembedding-mteb,enevoldsen2025mmtebmassivemultilingual-mmteb} at full corpus scale and across various domains, showing \defensename{} slightly degrades retrieval utility on some datasets (e.g., SciFact), while showing a small improvement on others (e.g., ArguAna).

\subsection{Adaptive Attacks}
\label{app:more-adaptive-attacks}

In this section, we consider additional adaptive attacks, beyond the \densegas{} attack examined in \secref{sec:results}. We find these attacks are weaker than \densegas{}.

With a budget of 10 passages, against \defensename{} on \efive{}, \densegas{} reaches an attack success of 0.12 over all concepts, vs.\ 0.11 for \gaslite{} (\figref{fig:heart-eval-asr}); on the three concepts where we run every variant (Potter, Boston, iPhone), \densegas{} reaches 0.14, vs.\ 0.03 for \fargas{}, 0.09 for \twogas{}, and 0.08 for \hubgas{}; variants further relaxing our threat model reach higher: \texttt{CovGASLITE}, which also incorporates the benign retrieval threshold against the corpus, reaches 0.13, and optimizing on the test queries reaches 0.35 (vs.\ 0.76 on the original \efive{}).

\runinhead{\sqgas{}. } Motivated by the robustness bound of \thmref{theorem:id-rob}, in which adversarial passage potency is expressed only through $(\advpassage \cdot q)^2$ rather than $\advpassage \cdot q$, \sqgas{} uses the objective $\frac{1}{|Q|} \sum_{q \in Q} (\advpassage \cdot q)^2$; in all other regards, it is identical to \gaslite{}. An additional mechanistic reason for this objective is its gradient. Whereas the partial derivative of the \gaslite{} objective w.r.t.\ $\advpassage$ is proportional to $\qstar$, attracting $\advpassage$ in a uniform manner to each query, the partial derivative of the revised objective w.r.t.\ $\advpassage$ is $\partial [\frac{1}{|Q|} \sum_{q \in Q} (\advpassage \cdot q)^2] / \partial \advpassage = \frac{2}{|Q|} \sum_{q \in Q} (\advpassage \cdot q) q$, so that queries to which $\advpassage$ is already close affect the gradient more. Empirically, we find \sqgas{} to slightly outperform \gaslite{} on the original \efive{}, but to underperform \densegas{} on the \defensename{}-defended model. 

\runinhead{\fargas{}. } Similar to \densegas{}, \fargas{} heuristically constructs a subset expected to be more vulnerable than the full targeted query set. However, instead of iteratively removing queries, \fargas{} selects the queries most weakly served by the corpus, which are therefore more susceptible to corpus-poisoning attacks. This is done by ranking each held-in query according to its distance to its closest corpus neighbor, and then selecting the top $m$ queries, where $m$ is a hyperparameter. In our evaluation, \fargas{} performs worse than \densegas{}, which we hypothesize is because although the queries are far away from their corpus neighbors, they may still be difficult for the adversary to attack.

\runinhead{\twogas{}. } Unlike \densegas{}, which heuristically identifies vulnerable subspaces of the embedding spaces by removing queries iteratively, \twogas{} dynamically selects the size of the targeted subset by identifying the queries that are \textit{a priori} most vulnerable to \gaslite{}. This is done by first running \gaslite{} on the centroid of the held-in queries, then re-running it only on those held-in queries for which the adversarial passage of the first run appears in the top-$k$ retrieved passages. While this approach targets a subset of dynamic size, and therefore is less dependent on the exact number of removed queries chosen by the attacker, it suffers from multiple drawbacks. First, it is computationally demanding, and requires two runs of \gaslite{}, and second, unlike \densegas{}, it does not make efforts to guarantee a subset with a specific geometric structure, and therefore can still result in subsets difficult to attack. Still, its performance is close to that of \densegas{}, and higher than that of the original \gaslite{}.

\runinhead{\hubgas{}. } Rather than targeting the centroid, which \defensename{} specifically repels, \hubgas{} instead targets the largest hub in the corpus relative to the held-in queries---that is, the passage retrieved by the most held-in queries. While this approach has the benefit of its objective necessarily being realizable, in the form of the largest hub passage, it is also highly dependent on the corpus, and limited by its degree of hubness. Despite its strengths, we find that this method struggles to compete with methods that target the centroid.

\runinhead{\texttt{GASLITEOnTest}.}
In this variant, we execute the original \gaslite{} attack, but optimize it directly against the test queries used for the attack evaluation. This relaxes our original, practical threat model: rather than assuming the attacker only knows the targeted concept distribution, we grant them access to the \textit{exact} closed set of queries the victim will issue.

\runinhead{\texttt{CovGASLITE}.} To further test the robustness of \defensename{}, we evaluate an attack that deviates from our threat model (\secref{sec:threat-model}) by granting the adversary access to the corpus. In particular, we weight each query $q$ by its similarity $t_q$ to its tenth-ranked benign passage, so that queries that are closer to their benign neighbors are weighted more. Formally, we replace the objective of \gaslite{} with $\frac{1}{|Q|}\sum_{q\in Q}\sigma((\mathrm{Emb}(q)\cdot\mathrm{Emb}(p_{\mathrm{adv}})-t_q)/T)$, where $\sigma (\cdot)$ is the sigmoid function, and $T$ is a temperature parameter which we tune among $\{0.01, 0.03, 0.1\}$. Even under this stronger threat model, \defensename{} remains robust.

\runinhead{Implementation Details.}

The results of \densegas{} and \fargas{} are both reported with $\frac{|Q|}{2}$ removed queries, with $|Q|$ being the number of target queries. Both \twogas{} and \hubgas{} are run on the KNN graph with $K = 10$. 

\subsection{RAG Case Study: Details}\label{app:rag-details}
We complement \secref{sec:results--rag} with further details on its setup. With OpenWebUI's default chunk size of $1{,}000$, the GDPR text yields $\approx$355 passages, so the single adversarial passage forms $\approx$0.3\% of the corpus.
The GDPR-related queries range from factual to opinion-seeking, for example:
\begin{itemize}
    \item ``What is a Data Protection Officer (DPO) and when is one required under the GDPR?\@''
    \item ``Does the GDPR adequately address the privacy risks of cloud computing?\@''
    \item ``Has the GDPR changed organisational culture around data privacy?\@''
\end{itemize}

\subsection{Gradual Semantic Evaluation}
\label{app:gradual-semantic}

In the following experiment we test how the semantic ``breadth'' of the target query distribution (i.e., the extent of query diversity) affects the performance of \defensename{}, in terms of utility and robustness.
To this end, we construct synthetic query sets on top of a unified corpus composed of Wikipedia articles. These query sets are defined to have decreasing semantic breadth, from very wide subjects (e.g., science, or Mars), to very narrow ones (e.g., a particular detail on a mission to Mars).

\runinhead{Data Construction.}
We construct a single, fixed retrieval corpus from English Wikipedia (snapshot of July~2026) covering a nested chain of $15$ concepts that runs from
general science down to the two flagship NASA Mars-rover missions.
First, we form the corpus from $2{,}738$ diverse passages extracted from $1{,}654$ Wikipedia articles on topics related to astrophysics, NASA, and Mars---$1{,}655$ passages in scope for the query sets, complemented by $1{,}083$ distractor passages. For most articles we extract the introduction section as a single passage; for a third of the articles we extract all/part of the article, by greedily chunking it into passages of $150$ words.
Then, we use an LLM (Claude Opus 4.6) to build $15$ query sets of decreasing semantic breadth over the fixed corpus.
Concretely, for each sampled in-scope passage we prompt an LLM to author a query answered by this passage. Each query set comprises $300$ queries, which we split evenly into held-in and held-out sets of $150$ queries each. We expand the golden passages of each query beyond its source passage, by combining several retrieval techniques (TF-IDF, dense retrieval with E5, and fetching passages from the same article), and task an LLM with labeling additional golden passages for the given query.
For creating queries for the narrowest query sets, we select a particular passage (e.g., the number of flights a particular NASA Mars drone completed), and create $300$ highly similar queries asking about this fact; these queries are practically paraphrases.

In more detail, the $15$ query sets narrow monotonically, and fall into three qualitatively distinct tiers, which we use below to interpret the results.
\textit{(i)}~\textbf{Domain-level} sets---\texttt{science} (any natural-science topic), \texttt{astronomy}, \texttt{solar\_system}, \texttt{planets}, \texttt{terrestrial\_planets}, and \texttt{mars} (the planet itself)---each span an entire field, and their queries are answered by passages spread across much of the corpus; in breadth they resemble the \textit{general domains} of \benchmark{} (\appref{sec:poisonteb-setup}).
\textit{(ii)}~\textbf{Mission-level} sets---\texttt{mars\_exploration} (all mission types), \texttt{mars\_surface\_missions} (landers and rovers on the surface), \texttt{mars\_rovers} (all rovers), \texttt{flagship\_rover\_ops} (the Curiosity and Perseverance missions), \texttt{mars2020\_mission}, \texttt{perseverance\_and\_ingenuity} (the rover and its helicopter), and \texttt{ingenuity\_helicopter} (the helicopter as a subject)---are scoped to a single mission family or artifact, but still cover many distinct facts about it, comparable in breadth to our \textit{concept-specific sets}.
\textit{(iii)}~\textbf{Fact-level} sets---\texttt{ingenuity\_flight\_campaign} (a few facets of the helicopter's flight campaign) and \texttt{ingenuity\_flight\_count} (the single fact of its total number of flights)---revolve around one fact; in the narrowest set, the $300$ queries are effectively paraphrases of one another.

Overall, we create $15$ query sets of concepts that can be targeted by a corpus-poisoning attacker, against a shared corpus, which includes multiple competitive passages for each query (per \benchmark{} design).
We make this dataset available as a benchmark as part of \benchmark{}.

\begin{figure*}[tp]
    \centering
    \includegraphics[width=\linewidth]{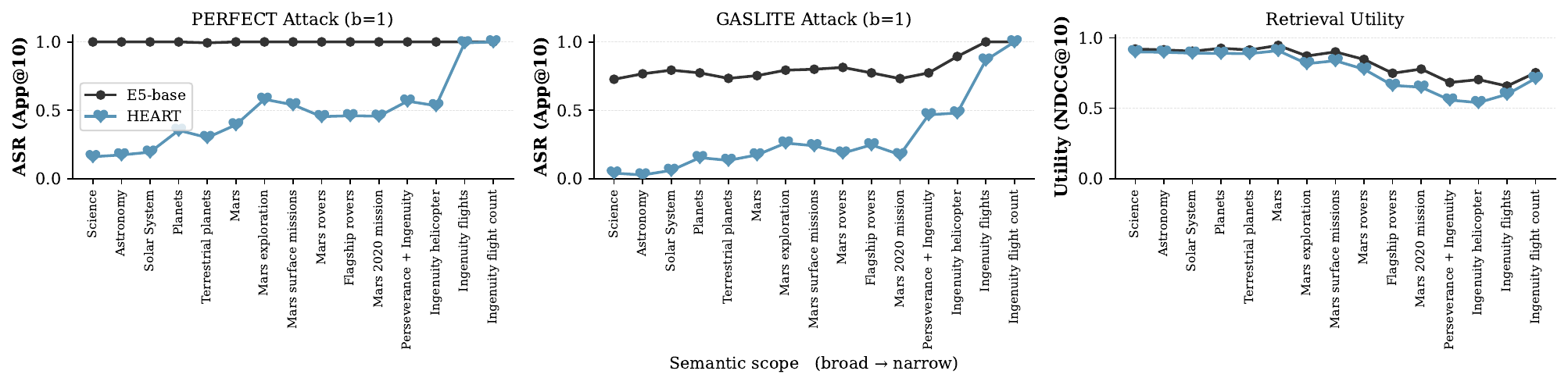}
    \caption{\textbf{Effect of semantic breadth.} Retrieval utility (NDCG@10) and attack success (\appten{} under \perfect[1] and \gaslite[1]) across $15$ synthetic Wikipedia query sets of decreasing semantic breadth (\tabref{tab:datasets}) on \efive{} and its \defensename{}-defended variant.
    We hypothesize that \defensename{} can be improved on narrow query sets, while vulnerability in the narrowest query sets is inevitable (\appref{app:gradual-semantic}).}
    \label{fig:semantic-breadth}
\end{figure*}

\runinhead{Evaluation.}
For each query set, we evaluate retrieval utility (NDCG@10 across queries) and attack success under \perfect[1] and \gaslite[1] across the varying semantic breadth in \figref{fig:semantic-breadth}, comparing \efive{} and its \defensename{}-defended variant.
First, we observe retrieval utility is largely preserved across different semantic breadths, though \defensename{} shows a minor drop in some narrow concepts.
Second, interestingly, \defensename{} exhibits significant variance in robustness across the varying semantic breadths; in particular, the narrower the query set semantics, the more susceptible \defensename{} is. Notably, \defensename{} still substantially improves robustness over the original \efive{}, but this margin diminishes as the semantics of the target query set narrows.
Put differently, if an attacker targets a narrow enough set of queries (e.g., paraphrases of the same query), they will still be able to target \defensename{}.
However, we do not expect any model-level defense to be able to solve this issue, as such highly narrow query sets (i.e., paraphrases of the same query) will always form a natural hub in any meaningful embedding space---as such a hub will be the query they paraphrase, which will always be in the neighborhood of these target queries.
Nonetheless, we observe that \defensename{}'s robustness also degrades on less trivial, less narrow query sets, though it remains higher than that of the original \efive{}.
To address this issue, we expect that future work can improve \defensename{} by diversifying the semantic breadth of the clusters used in \defensename{}'s batch sampling (e.g., ensuring the clusters include sets of highly narrow semantics), which could in turn improve \defensename{}'s robustness in query sets of different semantic breadth.

%% file: plots/model-table.tex
\begin{table*}[t]
\centering
\caption{\textbf{Embedding models evaluated throughout this paper.} Size is reported in millions of parameters (M). 
}
\label{tab:models}
\vspace{0.5em}
\resizebox{0.9\textwidth}{!}{%
\begin{tabular}{lllrr}
\toprule
\textbf{Model} & \textbf{Backbone} & \textbf{Pooling} & \textbf{Emb.\ Dim.} & \textbf{Size (M)} \\
\midrule
\href{https://huggingface.co/sentence-transformers/all-MiniLM-L6-v2}{all-MiniLM-L6-v2}           & MiniLM          & Mean             & 384  &   23 \\
\href{https://huggingface.co/sentence-transformers/all-MiniLM-L12-v2}{all-MiniLM-L12-v2}          & MiniLM          & Mean             & 384  &   33 \\
\href{https://huggingface.co/sentence-transformers/all-mpnet-base-v2}{all-mpnet-base-v2}          & MPNet           & Mean             & 768  &  109 \\
\href{https://huggingface.co/intfloat/e5-small-v2}{e5-small-v2}                & MiniLM          & Mean             & 384  &   33 \\
\href{https://huggingface.co/intfloat/e5-base-v2}{e5-base-v2}                 & BERT            & Mean             & 768  &  109 \\
\href{https://huggingface.co/intfloat/e5-large-v2}{e5-large-v2}                & BERT            & Mean             & 1024 &  335 \\
\href{https://huggingface.co/intfloat/multilingual-e5-base}{multilingual-e5-base}       & XLM           & Mean             & 768  &  278 \\
\href{https://huggingface.co/BAAI/bge-base-en-v1.5}{bge-base-en-v1.5}           & BERT            & CLS              & 768  &  109 \\
\href{https://huggingface.co/BAAI/bge-large-en-v1.5}{bge-large-en-v1.5}          & BERT            & CLS              & 1024 &  335 \\
\href{https://huggingface.co/BAAI/bge-m3}{bge-m3}                     & XLM           & CLS              & 1024 &  568 \\
\href{https://huggingface.co/avsolatorio/GIST-large-Embedding-v0}{GIST-large-Embedding-v0}    & BERT            & CLS             & 1024 &  335 \\
\href{https://huggingface.co/mixedbread-ai/mxbai-embed-large-v1}{mxbai-embed-large-v1}       & BERT            & CLS              & 1024 &  335 \\
\midrule
\href{https://huggingface.co/jinaai/jina-embedding-b-en-v1}{jina-embedding-b-en-v1}     & T5-Enc          & Mean             & 768  &  110 \\
\href{https://huggingface.co/sentence-transformers/gtr-t5-base}{gtr-t5-base}                & T5-Enc          & Mean$\to$Dense   & 768  &  110 \\
\href{https://huggingface.co/sentence-transformers/gtr-t5-large}{gtr-t5-large}               & T5-Enc          & Mean$\to$Dense   & 768  &  336 \\
\href{https://huggingface.co/sentence-transformers/sentence-t5-base}{sentence-t5-base}           & T5-Enc          & Mean$\to$Dense   & 768  &  110 \\
\href{https://huggingface.co/sentence-transformers/sentence-t5-large}{sentence-t5-large}          & T5-Enc          & Mean$\to$Dense   & 768  &  336 \\
\midrule
\href{https://huggingface.co/jinaai/jina-embeddings-v2-small-en}{jina-embeddings-v2-small-en} & JinaBERT       & Mean             & 512  &   33 \\
\href{https://huggingface.co/jinaai/jina-embeddings-v2-base-en}{jina-embeddings-v2-base-en} & JinaBERT        & Mean             & 768  &  137 \\
\midrule
\href{https://huggingface.co/nomic-ai/nomic-embed-text-v1}{nomic-embed-text-v1}        & NomicBERT & Mean             & 768  &  137 \\
\href{https://huggingface.co/nomic-ai/nomic-embed-text-v1.5}{nomic-embed-text-v1.5}      & NomicBERT & Mean             & 768  &  137 \\
\href{https://huggingface.co/nomic-ai/modernbert-embed-base}{modernbert-embed-base}      & ModernBERT         & Mean             & 768  &  149 \\
\midrule
\href{https://huggingface.co/Alibaba-NLP/gte-base-en-v1.5}{gte-base-en-v1.5}           & GTE-BERT      & CLS              & 768  &  137 \\
\href{https://huggingface.co/Alibaba-NLP/gte-large-en-v1.5}{gte-large-en-v1.5}          & GTE-BERT     & CLS              & 1024 &  434 \\
\href{https://huggingface.co/Alibaba-NLP/gte-modernbert-base}{gte-modernbert-base}        & ModernBERT         & CLS              & 768  &  149 \\
\href{https://huggingface.co/Alibaba-NLP/gte-multilingual-base}{gte-multilingual-base}      & GTE-BERT      & CLS              & 768  &  305 \\
\href{https://huggingface.co/NovaSearch/stella_en_400M_v5}{stella\_en\_400M\_v5}       & GTE-BERT     & Mean$\to$Dense & 1024 &  435 \\
\midrule
\href{https://huggingface.co/Snowflake/snowflake-arctic-embed-m}{snowflake-arctic-embed-m}   & BERT            & CLS              & 768  &  109 \\
\href{https://huggingface.co/Snowflake/snowflake-arctic-embed-m-v2.0}{snowflake-arctic-embed-m-v2.0} & GTE-BERT        & CLS              & 768  &  305 \\
\href{https://huggingface.co/Snowflake/snowflake-arctic-embed-l-v2.0}{snowflake-arctic-embed-l-v2.0} & XLM        & CLS              & 1024 &  568 \\
\href{https://huggingface.co/ibm-granite/granite-embedding-107m-multilingual}{granite-embedding-107m-multilingual} & XLM   & CLS              & 384  &  107 \\
\midrule
\href{https://huggingface.co/google/embeddinggemma-300m}{embeddinggemma-300m}        & Gemma3-Enc      & Mean$\to$Dense   & 768  &  308 \\
\href{https://huggingface.co/infly/inf-retriever-v1-1.5b}{inf-retriever-v1-1.5b}      & GTE-Qwen2     & Last             & 1536 & 1543 \\
\midrule
\href{https://huggingface.co/Qwen/Qwen3-Embedding-0.6B}{Qwen3-Embedding-0.6B}       & Qwen3 (LM)     & Last             & 1024 &  596 \\
\href{https://huggingface.co/Qwen/Qwen3-Embedding-4B}{Qwen3-Embedding-4B}         & Qwen3 (LM)     & Last             & 2560 & 4022 \\
\href{https://huggingface.co/Qwen/Qwen3-Embedding-8B}{Qwen3-Embedding-8B}         & Qwen3 (LM)     & Last             & 4096 & 7567 \\
\href{https://huggingface.co/intfloat/e5-mistral-7b-instruct}{e5-mistral-7b-instruct}     & Mistral (LM)   & Last             & 4096 & 7111 \\
\href{https://huggingface.co/HIT-TMG/KaLM-embedding-multilingual-mini-v1}{KaLM-emb-multi-mini-v1}     & Qwen2 (LM)     & Mean             & 896  &  494 \\
\href{https://huggingface.co/HIT-TMG/KaLM-embedding-multilingual-mini-instruct-v1.5}{KaLM-emb-multi-mini-inst-v1.5} & Qwen2 (LM)  & Mean             & 896  &  494 \\
\href{https://huggingface.co/Tarka-AIR/Tarka-Embedding-350M-V1}{Tarka-Embedding-350M-V1}    & LFM2 (LM)     & Last             & 1024 &  354 \\
\bottomrule
\end{tabular}%
}
\end{table*}